\documentclass{aa}  
\usepackage{booktabs} 
\usepackage{graphicx}
\usepackage{lipsum}
\usepackage{txfonts}
\usepackage{threeparttable}
\usepackage{multirow}
\usepackage{float}
\usepackage{placeins}
\usepackage{stfloats}
\usepackage{subcaption} 
\usepackage{hyperref}
\usepackage{orcidlink}
\usepackage{url}
\usepackage[normalem]{ulem}
\usepackage{xcolor}
\hypersetup{
    colorlinks=true,
    linkcolor=blue,
    filecolor=magenta, 
    pdftitle={Overleaf Example}, 
    pdfpagemode=FullScreen,    
    urlcolor=blue,
    citecolor=blue
}
\usepackage[T1]{fontenc}
\usepackage{tabularx}
\usepackage{xcolor}

\def\Msun{{\rm M}_\odot}

\definecolor{sgcolor}{rgb}{.5, 0, .5}
\definecolor{mbcolor}{rgb}{0.1, 0.65, 1.0}

\defcitealias{farina2022}{F22}
\defcitealias{mazzucchelli2023}{M23}
\defcitealias{Valentini:2021}{V21}
\defcitealias{Behroozi2019}{B19}
\defcitealias{Shuntov2025}{S25}

\begin{document} 

\title{From seeds to supermassive black holes:\\observational diagnostics of black hole seeding at high redshift}
\titlerunning{From Seeds to SMBH: predictions for high-$z$ AGN Populations}

\authorrunning{Maulik Bhatt et al.}

\author{
Maulik Bhatt\orcidlink{0000-0002-0287-7485}\inst{1}\fnmsep\thanks{\href{mailto:maulik.bhatt@sns.it}{maulik.bhatt@sns.it}} \and
Simona Gallerani\orcidlink{0000-0002-7200-8293}\inst{1} \and
Andrea Pallottini\orcidlink{0000-0002-7129-5761}\inst{2} \and
Daniel Roberts\orcidlink{0009-0009-7662-0445}\inst{3} \and
Francesco Shankar\orcidlink{0000-0001-8973-5051}\inst{3} \and\\
Andrea Lapi\orcidlink{0000-0002-4882-1735}\inst{4,5} \and 
Lumen Boco\orcidlink{0000-0003-3127-922X}\inst{6} \and
Hao Fu\orcidlink{0009-0002-8051-1056}\inst{7}
}           

\institute{
Scuola Normale Superiore, Piazza dei Cavalieri 7, 56126 Pisa, Italy
\and 
Dipartimento di Fisica ``Enrico Fermi'', Universit\'{a} di Pisa, Largo Bruno Pontecorvo 3, Pisa I-56127, Italy
\and
School of Physics \& Astronomy, University of Southampton, Highfield Campus, Southampton SO17 1BJ, UK
\and
SISSA, Via Bonomea 265, 34136 Trieste, Italy
\and 
IFPU, Via Beirut 2, 34014 Trieste, Italy
\and
Universit{\"a}t Heidelberg, Zentrum f{\"u}r Astronomie (ZAH), Institut f{\"u}r Theoretische Astrophysik, Albert Ueberle Str. 2, 69120, Heidelberg, Germany
\and
Center for Astronomy and Astrophysics, Department of Physics, Fudan University, Shanghai 200438, China
}

\date{Received MMMM DD, 2026; accepted MMMM DDD, YYYY}

\abstract
{
JWST observations of high-redshift supermassive black holes challenge models of black hole (BH) seeding and growth. We develop a semi-numerical model tracking light, heavy and primordial BH (PBH) seeds through accretion and mergers along Shin-Uchuu halo merger trees. Gas accretion follows a log-normal Eddington-ratio distribution. We constrain its mean, redshift evolution, and stochastic scatter with Markov Chain Monte Carlo. The fit uses BH masses and bolometric/X-ray luminosities from $\sim 40$ sources at $6 \lesssim z \lesssim 10.6$, including X-ray-detected quasars, JWST AGN candidates and Little Red Dots. We derive BH--halo scaling relations, together with BH mass and luminosity functions, at $6 \leq z \leq 10$. While the scaling relations are, by construction, nearly degenerate at $z \sim 6$--$7.5$, light seeds predict larger intrinsic scatter at higher redshifts, with differences between heavy and PBH seeds emerging at $z \geq 9$. At $7.5 \leq z \leq 9.5$, BH mass functions remain degenerate within $1\sigma$ across intermediate masses ($10^{6.5} \leq M_{\rm BH}/\rm M_\odot \leq 10^8$). However, light seeds produce shallower declines toward the massive and bright ends than heavy and PBH seeds. Consequently, by $z = 9.5$, light seeds exceed heavy and PBH seeds by $>1\sigma$ ($\sim 1$ dex) at $M_{\rm BH} \geq 10^{8.5}\ \rm M_\odot$ and $L_{\rm bol} \geq 10^{46}\,\mathrm{erg\,s^{-1}}$, whereas PBH seeds stand above both scenarios by $\sim 0.5$--$0.8$ dex ($>1\sigma$) at the faint end of the luminosity function ($L_{\rm bol} \sim 10^{43.5}$--$10^{44}\,\mathrm{erg\,s^{-1}}$) across $7.5 \leq z \leq 9.5$. Pinning down the global slopes of these distributions by combining deep, small-field observations (JWST, Athena, AXIS) with wide-area surveys (Rubin, Euclid, Roman) and gravitational-wave detectors (LISA, Einstein Telescope) will help distinguish early BH seeding pathways.
}


\maketitle
%

\section{Introduction}

Before James Webb Space Telescope (JWST), luminous quasars at $z\gtrsim6$ revealed the existence of super massive black holes (SMBHs) in the early Universe \citep{Fan2001, Fan2023, Banados2016, Banados2018, Farina2022}, but these observations were limited to the bright end of the active galactic nucleus (AGN) population. Consequently, they provided only a partial view of black hole (BH) growth at high redshift. 

The advent of the JWST has transformed this picture by enabling the detection of much fainter AGN at high redshift. While the luminous quasars discovered in wide-area surveys typically have bolometric luminosities of $L_{\rm bol}\sim10^{46}$--$10^{48} \mathrm{erg~s^{-1}}$ and are powered by SMBHs with masses of $M_{\rm BH}\sim 10^{8}$--$10^{10} \mathrm{M}_\odot$, JWST has uncovered a large population of low-luminosity AGNs (\citealt{Harikane2023, Kocevski2023, Kocevski2025, Greene2024, Kokorev2024, Maiolino2024b, Adamo2025}), including Little Red Dots (LRDs; \citealt{Akins2025, Kocevski2025, Taylor2025}) with bolometric luminosities of only $L_{\rm bol}\sim10^{43}$--$10^{45} \mathrm{erg~s^{-1}}$, and inferred BH masses typically in the range $M_{\rm BH}\sim 10^{6}$--$10^{9} \mathrm{M}_\odot$. 
Together, these discoveries provide new constraints on the formation and growth of SMBHs while challenging theoretical models of BH formation and evolution.

Despite these advances, interpreting JWST observations is complicated by the degeneracy between the initial BH seed mass and the subsequent accretion history. Different combinations of seeding and growth scenarios can produce similar BH masses at a given cosmic epoch, making it difficult to distinguish between competing formation pathways \citep[e.g.,][]{dayal2026}.

Several BH seeding pathways have been proposed to explain the rapid emergence of SMBHs in the early Universe \citep[for reviews,][]{Volonteri2010, Volonteri2012, Natarajan2014, Gallerani2017,Inayoshi2020}. In the \textit{light-seed} scenario, BHs with masses of $M_{\rm BH}\sim10^{2}~\mathrm{M}_\odot$ form from Population III stellar remnants in early low-mass haloes \citep[$M_{\rm h}\sim10^{6}-10^{7}~\mathrm{M}_\odot$, e.g.][]{Haiman2001, Madau2001, Abel2002, Tan2004, park2021, Klessen2023}. Alternatively, the \textit{heavy-seed} scenario invokes direct collapse black holes (DCBHs), producing seeds of $M_{\rm BH}\sim10^{4}-10^{6}~\mathrm{M}_\odot$ in metal-free atomic cooling haloes exposed to intense radiation fields \citep{Latif2013, Regan2014, Wise2019}. A further possibility is provided by primordial black holes (PBHs), which may form massive seeds through early gravitational collapse and subsequent dynamical evolution in rare dark matter haloes \citep{Hawking1971, Carr1974, Duchting2004, Boco2021, Dayal2024, Ziparo2025}. In this scenario, PBHs combine the early formation epoch of light seeds with the larger initial masses characteristic of heavy seeds. Other channels, such as runaway mergers in dense nuclear star clusters, may also produce intermediate-mass BHs \citep[e.g.][]{Portegies_Zwart2004, davies2011, Giersz2015, Antonini2019, Rizzuto2021}.

The subsequent accretion history is equally important in determining the observed BH population. High-redshift quasars typically show high Eddington ratios ($\lambda\sim0.3-1$; \citealt{Farina2022, Mazzucchelli2023}), while lower-redshift AGN studies reveal a broad distribution of accretion rates evolving with cosmic time \citep[e.g.][]{Shankar2010, Shankar2016, Kelly2013, Schulze2015, Ananna2022}. JWST has further revealed a diverse population of accreting BHs, including LRDs at $4 \lesssim z \lesssim10$, potentially probing a wider range of accretion regimes \citep[e.g.][]{Greene2024, Kocevski2025, Labbe2025}. The uncertain high-redshift Eddington-ratio distribution introduces an additional degeneracy between seed mass and growth history.

Observational constraints on the typical host halo masses of high-redshift AGN provide additional information on their environments. Clustering analyses suggest that luminous quasars generally reside in massive haloes \citep[$M_h \sim 10^{12}-10^{12.5}~\mathrm{M}_\odot$][]{White2012, Arita2023, Pizzati2024}, while recent JWST AGN and LRD clustering measurements indicate lower characteristic halo masses \citep[$M_h \sim 10^{11.5}~\mathrm{M}_\odot$][]{Pizzati2025}. These constraints provide complementary information on the connection between BH growth and galaxy evolution.
A key challenge in understanding high-redshift SMBHs is identifying observational signatures that can distinguish between different seeding scenarios. Current models often reproduce observed BH masses but lack sufficient constraints from population statistics and their connection to the other observable quantities.

Both large-scale and zoom-in cosmological simulations have shown that BHs originating from different seed populations can reach SMBH masses by \(z\sim6\) under favourable conditions, through sustained Eddington or super-Eddington accretion \citep{Habouzit2017, Lupi2021, Bhatt2024, Bhowmick2024, Mehta2024, Mehta2026, Prole2025a}. However, these simulations are computationally expensive, which limits the number of seeding scenarios and physical assumptions that can be systematically explored. Moreover, no single cosmological simulation can currently resolve all the relevant physical scales while simultaneously sampling a sufficiently large volume and following representative BH populations from seed formation to SMBH growth.

Semi-analytical, semi-empirical, and semi-numerical models therefore provide a complementary approach: they enable the exploration of larger populations and a wider range of assumptions, while allowing predictions of statistical observables such as BH mass and luminosity functions \citep{Manti2017,Dayal2019, Shankar2020, Trinca2022, Sassano2023, Schneider2023, Cammelli2025, Fu2025, Lapi2026, Roberts2026, Singh2026}. Motivated by the need for a framework that can efficiently compare different BH seeding scenarios and their observable consequences, we develop a semi-numerical model based on halo merger trees. We use Bayesian Markov chain Monte Carlo (MCMC) techniques to reconstruct the growth histories of 16 X-ray-detected quasars and 23 JWST BHs. We then compare the resulting evolutionary tracks, scaling relations, BH mass functions, and luminosity functions across the light-, heavy-, and PBH-seed models to identify observational signatures that can distinguish among these scenarios. Accordingly, the adopted seeding prescriptions should be interpreted as controlled benchmark scenarios rather than as first-principles models of seed formation.

This paper is organised as follows. In Sec.~\ref{sec:obs_sample}, we describe the observational sample. Sec.~\ref{sec:semi_numerical_model} presents the semi-numerical framework, including the merger trees, BH seeding prescriptions, accretion model, and BH mergers. 
In Sec.~\ref{sec:constraining_the_model}, we present our Bayesian analysis, the reconstructed BH growth histories and the resulting relations between halo mass and BH properties. Sec.~\ref{sec:results} presents the BH mass and luminosity functions at $z = 6$ and $z > 7$. 
Finally, we discuss the limitations and future prospects in Sec.~\ref{sec:discussion} and summarise our conclusions in Sec.~\ref{sec:summary}.

\begin{table*} 
\begin{center} 
\begin{threeparttable}
\resizebox{\textwidth}{!}{%
\begin{tabular}{l c c c c c l} 
\hline
ID & $z$ & $\log(M_\mathrm{BH}/\mathrm{M}_{\odot})$ & $\log (L_{\rm bol}/\rm erg\,s^{-1})$ & $\lambda_{\rm Edd}$ & $\log(M_\star/\mathrm{M}_{\odot})$ & reference \\ [0.5ex]
\hline

CEERS\_00397 & 6.0  & $7.0 \pm \ 0.3$ & $45.5 \pm 0.7$ & $ 2.02_{-1.8}^{+20.68}$ & $ 9.21 \pm 0.33$  & \cite{Harikane2023} \\

RUBIES-UDS-174752 & 6.039  & $7.28 \pm 0.08$ & - & - &  $8.94 \pm 0.64 $ &  \cite{Taylor2025} \\

PRIMER-UDS 29881 & 6.17  & $7.52\pm 0.11$ & - & - & $8.35 \pm 0.26$  &  \cite{Kocevski2025} \\

UNCOVER-35488 & 6.26  & $7.4\pm 0.2$ & $44.8 \pm 0.4$ &  - & - &  \cite{Greene2024} \\

GS-210600 &  6.306  & $7.41 \pm 0.34$ & $44.3 \pm 0.1$ & $0.06 \pm 0.02 $ & $8.4 \pm 0.6$ &  \cite{Juodzbalis2025} \\

UNCOVER-13821 & 6.34  & $8.1\pm 0.2$ &  $45.4 \pm 0.2$  & -  & - &  \cite{Greene2024} \\

PRIMER-UDS 119639 & 6.518  & $7.82 \pm 0.17$ &- &- & $8.24 \pm 0.41$  & \cite{Kocevski2025} \\

GN-1001830 & 6.68  & $8.61 \pm 0.38$ & $44.7 \pm 0.5 $ & $0.02 \pm 0.01 $ &  $8.92 \pm 0.30$ &   \cite{Juodzbalis2024} \\

CEERS-10444 & 6.687  & $9.11 \pm 0.07$ &-  &  - & $9.47 \pm 0.38$  & \cite{Kocevski2025} \\

JADES-954 & 6.76  & $7.9 \pm 0.3$ & 45.6 & 0.42 & $8.92 \pm 0.76$ & \cite{Maiolino2024b} \\

UNCOVER-41225 & 6.76  & $7.7 \pm 0.4$ & $45.3 \pm 0.5$ & - & - & \cite{Greene2024} \\

RUBIES-UDS-807469 & 6.778  & $7.4 \pm 0.1$ & - & -  & $8.34 \pm 0.53$  & \cite{Taylor2025a} \\

CEERS-20496 & 6.786  & $6.97 \pm 0.18$ & -  & - & $8.7 \pm 0.36$  & \cite{Kocevski2025} \\

CEERS-00717 & 6.936  & $8.0 \pm 0.17$ & $45.9 \pm 0.6$ & $0.06 \pm 0.05$ & - & \cite{Harikane2023} \\

CEERS-7902 & 6.986  & $9.31\pm 0.1$ & - & - & $10.10 \pm 0.22$  & \cite{Kocevski2025} \\


Abell2744-QSO1 & 7.04  & $7.2 \pm 0.3$\tnote{a} & - & - & $<9.2$ & \cite{Furtak2024} \\

UNCOVER-20466 & 8.5  & $8.17 \pm 0.42$ & $45.8 \pm 0.2$ & - & - & \cite{Greene2024} \\

CANUCS-LRD-z8.6 & 8.63  & $8 \pm 0.21$ & $45.0 \pm 0.8$ & 0.1 & $9.85 \pm 0.4$ & \cite{Tripodi2025} \\

CEERS-1019 & 8.679  & $6.95 \pm 0.37$ & $45.1 \pm 0.2$ & $1.2 \pm 0.5$ & $9.5 \pm 0.3$ & \cite{Larson2023} \\

CAPERS-LRD-z9 & 9.29  & $7.58 \pm 0.15$ & - & - & $<9$ & \cite{Taylor2025} \\

UHZ1 & 10.3  & $7.5 \pm 0.5$ & - & - & $8.68 \pm 0.6 $ & \cite{Bogdan2024} \\

GHZ9 & 10.4  & $7.9 \pm 0.2$ & $46.28 \pm 0.13$\tnote{b} & - & $8.66 \pm 0.18$ & \cite{Kovacs2024} \\

GN-z11 & 10.6  & $6.2 \pm 0.3$ & 45.02 & $5 \pm 2$ & $9.1 \pm 0.4$ & \cite{Maiolino2024} \\
\hline 
\end{tabular}} 
\begin{tablenotes}  \footnotesize \item[a] From \citet{Maiolino2026}. \footnotesize \item[b] Bolometric luminosity from \citet{Napolitano2025}. 
\end{tablenotes}
\caption{Properties of the JWST sample, including LRDs. Columns show: (1) BH identification; (2) redshift; (3) black hole (BH) mass; (4) bolometric luminosity; (5) Eddington ratio ($\lambda_{\rm Edd} = L_{\rm bol}/L_{\rm Edd}$); (6) stellar mass; (7) reference for the considered BH properties. \label{table:JWST_BHs}} 

\end{threeparttable}
 
\end{center} 
\end{table*}

\begin{table}
\begin{center}
\resizebox{\columnwidth}{!}{
 \begin{tabular}{l c c c c c} 
 \hline
 ID & z & $\log\frac{M_\mathrm{BH}}{\mathrm{M}_{\odot}}$ & $\log\frac{L_{\mathrm{bol}}}{\rm erg\,s^{-1}}$ &  $\lambda_{\rm Edd}$ & $\frac{L_{x}}{10^{44} \mathrm{erg} \  {s}^{-1}}$  \\ [0.5ex] 
 \hline 
 CFHQS J0050+3445 & 6.253  & 9.41 & 47.03 & 0.34 &  6.68  \\
 PSO J036+03 & 6.7909 & 9.48 & 47.25 & 0.48 & 8.2 \\
 
 SDSS J0842+1218 & 6.0763  & 9.29 & 47.10 & 0.53 & 4.34  \\
 CFHQS J1509-1749 & 6.1225  & 9.47 & 47.19 & 0.42 &  10.34  \\
 CFHQS J1641+3755 & 6.047  & 8.38 & 46.65 & 1.51 & 33.39   \\
 PSO J338+29 & 6.66  & 9.43 & 46.82 & 0.2 & 5.92  \\
 SDSS J2310+1855 & 6.0031 & 9.62 & 47.43 & 0.52 &  6.93  \\
 SDSS J0100+2802 & 6.3258 & 10.03 & 47.91 & 0.62 & 47.64  \\
 SDSS J1030+0524 & 6.308 & 9.21 & 47.13 & 0.68 & 10.77   \\
 SDSS J1048+4637 & 6.2284 & 9.55 & 47.22 & 0.38 & 4.25  \\
 
 ULAS J1120+0641 & 7.0842 & 9.39 & 47.00 & 0.33 & 6.07  \\
 SDSS J1148+5251 & 6.4189 & 9.71 & 47.36 & 0.36 & 12.94  \\
 SDSS J1306+0356 & 6.0337 & 9.3 & 47.07 & 0.48 & 17.06   \\
 ULAS J1342+0928 & 7.5413 & 8.89 & 47.05 & 1.14 &  14.96  \\
 SDSS J1623+3112 & 6.26 & 9.15 & 46.97 & 0.54 &  5.08  \\
 SDSS J1630+4012 & 6.0065 & 8.96 & 46.84 & 0.62 &  9.92  \\
 [1ex] 
 \hline
 \end{tabular}
}
\caption{Properties of the $z \sim 6-7.5$ quasars sample \citep{Vito2019}. Columns show: (1) quasar identification; (2) redshift; (3) BH mass; (4) bolometric luminosity; (5) Eddington ratio; (6) hard X-ray (2--10 keV) luminosity.
For the MCMC parameter estimation, a constant uncertainty of 0.3 dex, 0.5 dex, and 0.3 dex is adopted for $M_{BH}$, $L_{bol}$, and $L_{X}$, respectively.
\label{table:QSOs_Vito_sample}
}
\end{center}
\end{table}

\section{Observational sample}\label{sec:obs_sample}

We consider 39 high redshift ($z\gtrsim6$) sources (Tables \ref{table:JWST_BHs} and \ref{table:QSOs_Vito_sample}), comprising 23 JWST detected AGN (including Little Red Dots, LRDs) and 16 quasars at $6\lesssim z\lesssim7.5$. The JWST AGN sample is compiled from recent studies reporting spectroscopic BH mass estimates for high redshift sources, including \citet{Harikane2023}, \citet{Greene2024}, \citet{Maiolino2024}, \citet{Kocevski2025}, and \citet{Taylor2025}, among others. LRD classifications follow \citet{Kocevski2025} or \citet{Hviding2025}. We include only sources with spectroscopic BH mass estimates. The quasar sample is adopted from \citet{Vito2019} and consists of 16 quasars with measured BH masses, bolometric luminosities, and hard X ray luminosities in the rest frame 2--10 keV band. These X ray measurements provide an additional constraint on the accretion properties of the quasars. For all sources, we use the observed redshifts and BH masses as constraints, supplemented by bolometric luminosities and stellar masses for the JWST AGN where available, and bolometric and X ray luminosities for the quasars. The individual measurements and their corresponding references are listed in Tables \ref{table:JWST_BHs} and \ref{table:QSOs_Vito_sample}, respectively.

The bolometric luminosities and virial BH masses of LRDs remain uncertain, owing to potentially inappropriate bolometric corrections and scattering contributions to broad-line widths \citep{Greene2026, Rusakov2026}. Nevertheless, spectroastrometry supports the virial mass estimate for one lensed LRD \citep{Juodzbalis2026}. Furthermore, based on the analysis of 32 AGN (including LRDs), \citet{scholtz2026} concluded that electron scattering may contribute to shaping the broad H$\alpha$ line profile, but found no evidence that it dominates the profile or significantly biases the inferred black hole masses. Given this ongoing debate, we retain the \cite{Greene2024} estimates as fiducial inputs, while acknowledging that systematic revisions could affect our inferred model constraints.

\section{Semi-numerical model of BH evolution}\label{sec:semi_numerical_model}

In this section, we present our model for the formation and growth of BHs, which is built upon halo merger trees extracted from the dark-matter-only {\it Shin-Uchuu}\footnote{{\it Shin-Uchuu} adopted cosmological parameters measured by the Planck Satellite \citep{Planck2016}: $\Omega_{0} = 0.3089$, $\Omega_{b} = 0.0486$, $\lambda_{0} = 0.6911$,
$h = 0.6774$, $n_{s} = 0.9667$, and $\sigma_{8} = 0.8159$.} simulation (Sec. \ref{subsec:ShinUchu}). BHs are seeded in DM haloes (Sec. \ref{subsec:BH_seed}), grow through accretion (Sec. \ref{subsec:BH_accretion}) and mergers (Sec. \ref{subsec:BH_mergers}).

\subsection{{\it Shin-Uchuu}: Halo merger trees}\label{subsec:ShinUchu}

We use halo merger trees from \cite{Ishiyama2021} extracted from the {\it Shin-Uchuu} simulation\footnote{\hyperlink{https://skun.iaa.es/SUsimulations/UchuuDR1/}{https://skun.iaa.es/SUsimulations/UchuuDR1/}}, which provides a dark matter particle mass resolution of $8.97\times10^{5} h^{-1} \mathrm{M}_\odot$ within a $(140 h^{-1} \mathrm{Mpc})^3$ volume. This enables us to track the assembly of rare high-redshift AGN host haloes while resolving haloes down to $\sim10^7 \mathrm{M}_\odot$, where we seed BHs in our Pop III scenario. Although the simulation does not resolve Pop III minihaloes, it provides a representative population of their descendants and allows us to follow BH growth across cosmic time.

Haloes and subhaloes are identified with the phase-space halo finder ROCKSTAR \citep{Behroozi2013a}, and merger histories are constructed with CONSISTENT TREES \citep{Behroozi2013b}. We consider haloes resolved with at least 40 particles  $3.6\times10^{7}~h^{-1}\mathrm{M}_\odot$ and select merger trees following halo evolution from $z=20$, the first available snapshot, down to $z=6$.

The simulation contains 29 haloes with $M_{\rm DM}>10^{12}~\mathrm{M}_\odot$ and $\sim8000$ haloes in the range $10^{11}<M_{\rm DM}/\mathrm{M}_\odot<10^{12}$ at $z=6$. We follow 129 merger trees, including all haloes above $10^{12}~\mathrm{M}_\odot$ and a random subset of 100 lower-mass systems between $10^{11}<M_{\rm halo}/\mathrm{M}_\odot<10^{12}$ at $z=6$, covering the expected hosts of faint AGN, LRDs, and bright quasars. Motivated by observational constraints on quasar host haloes \citep{Eilers2024, Pizzati2024}, we restrict the quasar parameter inference to trees with $M_{\rm halo}(z=6)>10^{12}~\mathrm{M}_\odot$, while for the JWST-detected sample, including LRDs, we use the full set of 129 trees.
\subsection{BH seeds}\label{subsec:BH_seed}
We implement the following three BH seeding prescriptions.

\begin{itemize} 
\item {\it Light seeds:} we place a seed of mass $M_{\rm seed}=10^{2}~\mathrm{M}_\odot$ starting from $z=20$ in DM haloes with $M_{\rm h}\gtrsim10^{7}~\mathrm{M}_\odot$, corresponding to the mass resolution limit of {\it Shin-Uchuu}. Although growth in low-mass minihaloes is expected to be suppressed by radiative and supernova feedback, rarer, more massive haloes can retain sufficient gas to enable sustained growth of Pop III remnants \citep{ Johnson2007, Alvarez2009, Milosavljevic2009, Regan2016, Regan2017, Wise2019}.

\item {\it Heavy seeds:} 
Heavy BH seed prescriptions are commonly adopted in large-scale cosmological simulations, partly because of their limited mass resolution and the associated difficulties in resolving the formation and early growth of BH seeds. \citet{Habouzit2021} compare the seeding prescriptions adopted by different cosmological simulations, which span a range of halo mass thresholds ($M_{\rm h}=10^{10-11}~\mathrm{M}_\odot$) and BH seed masses ($M_{\rm seed}=10^{4-6}~\mathrm{M}_\odot$). Moreover, zoom-in simulations by \citet{Chon2026} suggest that haloes with $M_{\rm h}\gtrsim10^9 \ \mathrm{M}_\odot$ can host BHs more massive than $10^5 \ \mathrm{M}_\odot$. Motivated by these considerations, we adopt the initial mass function of heavy seeds proposed by \cite{Ferrara2014}. According to this prescription, BH seed masses follows a log-normal distribution centred at $10^{5} \ \mathrm{M}_\odot$ with dispersion $\sigma = 0.15$ dex. These seeds are assigned to haloes with $M_{\rm h} > 10^{8}~\mathrm{M}_\odot$, starting from $z=16$. We stress that this prescription is not intended to identify direct-collapse sites from first principles. It should instead be regarded as an effective, high-occupation heavy seed benchmark designed to isolate the consequences of a massive initial seed population.
\item {\it PBH seeds:} 
PBHs are expected to form in the radiation-dominated era and to span a broad range of initial masses \citep{Carr2020}. Since the {\it Shin-Uchuu} merger trees start at \(z=20\), they cannot capture the preceding formation and dynamical evolution of PBHs. We therefore implement the seeding prescription proposed by \citet{Ziparo2025}, in which gas dynamical friction drives PBHs into a dense central core, where they form binaries and undergo runaway mergers, producing a massive BH seed. This prescription provides redshift dependent relations for the seed mass and minimum host halo mass, allowing us to model subsequent BH growth without explicitly following the full PBH evolutionary history. Specifically, seeds with masses

\begin{subequations}
\begin{equation}
        M_{\rm seed}= 3.1 \ \times 10^{5} \ \mathrm{M}_\odot \ \left(\frac{1+z}{ 10}\right)^{-1.2}\,
\end{equation}
are assigned to haloes at $6<z<20$ with masses 
\begin{equation}
    M_{\rm h} \geq 2 \ \times 10^{9} \  \mathrm{M}_\odot  \ \left(\frac{1+z}{ 10}\right)^{-2} \ \exp(-0.05\, z).  
\end{equation}
\end{subequations}
\end{itemize}
The adopted relations represent one specific realisation of the PBH-seed scenario and do not span the full uncertainty associated with the primordial PBH mass function, abundance, and subsequent dynamical evolution. Our PBH predictions should therefore be interpreted as conditional on the \citet{Ziparo2025} prescription.

Since the relative contribution of each seeding channel is currently poorly constrained, we do not assign channel-dependent occupation fractions or construct a mixed seed population. Instead, we evolve the light-, heavy-, and PBH-seed prescriptions independently, keeping the other ingredients of the model fixed. These prescriptions should therefore be interpreted as controlled benchmark scenarios rather than self-consistent models of seed formation. This allows us to isolate the dependence of the inferred growth histories and population statistics on the seeding prescription. We use the spread among the pure-channel predictions to characterise this model dependence; it should not be interpreted as a prediction for a physical population in which the channels coexist. Such a prediction would require specifying their relative occupation fractions, potentially as a function of halo mass, redshift, and environment. We assume that each halo hosts at most one BH seed.

\subsection{BH accretion}\label{subsec:BH_accretion}

BH accretion is modelled through the following equation:
\begin{equation}
    M_\mathrm{BH} (t) = M_\mathrm{BH}(t-\Delta t) \ \exp{\left( \lambda_{\rm Edd,m} \frac{1-\epsilon_{r}}{\epsilon_{r}} \frac{\mathrm{\Delta}t}{t_{\mathrm{Edd}}} \right)}\,, 
\end{equation}
where $\Delta t=0.1~\mathrm{Myr}$ is the assumed time step, $\epsilon_r$ is the radiative efficiency, and $t_{\mathrm{Edd}}=0.45 \ \rm Gyr$ is the Eddington timescale. $\lambda_{\rm Edd,m}\equiv \dot{m}/\dot{m}_{\mathrm{Edd}}$ is the mass-based Eddington ratio, with $\dot{m}$ being the BH accretion rate and $\dot{m}_{\mathrm{Edd}}$ is the Eddington accretion rate, which is defined as
\begin{equation}
\dot{m}_{\rm Edd} \equiv 16 \frac{L_{\rm Edd}}{c^2}\,,
\end{equation}
with $c$ the speed of light and the Eddington luminosity is given by
\begin{equation}
L_{\rm Edd}= 4 \pi \mathrm{G} M_{\rm BH} \mu_{e} m_{p} \frac{c}{\sigma_{T}}\,,
\end{equation}
where $\sigma_{T}$ is the Thomson scattering
cross-section, $\mu_{e}$ is the mean molecular weight and $m_{p}$ is the proton mass.
Note that we distinguish mass-based Eddington ratio, $\lambda_{\rm Edd,m} = \dot{m}/\dot{m}_{\rm Edd}$, from the luminosity-based ratio, $\lambda_{\rm Edd} = L_{\rm bol}/L_{\rm Edd}$, with $L_{\rm bol}=\epsilon_{r} \dot{m} c^2$ and $\epsilon_r$ is the radiative efficiency.
For what concerns $\epsilon_r$\footnote{We note that $\epsilon_{\rm r}$ is not expected to remain constant in hot accretion flows: in advection-dominated accretion flows (ADAFs, for $ \lambda_{\rm Edd}\lesssim 0.01$), $\epsilon_r$ decreases with the accretion rate, as a growing fraction of the released energy is advected into the BH rather than radiated away \citep{Narayan1995, Yuan2014}. However, since only a very small fraction of BHs in our model accrete below this threshold, we do not account for this effect.}, to account for super-Eddington regimes, we adopt the relativistic slim-disk solution proposed by \cite{Sadowski2009}, and implemented through the fitting formula provided by \cite{Madau2014}:

\begin{equation}\label{eq:Madau_correction}
    \epsilon_r = A(a_{\rm spin}) \ \left[ \frac{0.985}{\dot{m}_{\rm Edd}/\dot{m} + B(a_{\rm spin})} + \frac{0.015}{\dot{m}_{\rm Edd}/\dot{m} + C(a_{\rm spin})}  \right]\,,
\end{equation}
where $a_{\rm spin}$ is the BH spin\footnote{We fix $a_{\rm spin} = 0.5$, which gives $\epsilon_{r}\sim0.09$ for $\lambda_{\rm Edd,m}<0.3$. In this work, we do not track the evolution of the BH spin. For comparison, a higher (lower) spin of $ a_{\rm spin} = 0.983~(0)$ would correspond to radiative efficiencies of $\epsilon_{\rm r}\simeq 0.3~(0.06)$.} and the functions $A$, $B$, and $C$ are given by $A = ( 0.9663 - 0.9292\,a_{\rm spin})^{-0.5639}$, $B = ( 4.627 - 4.445\,a_{\rm spin})^{-0.5524}$, and $C = ( 827.3 - 718.1\,a_{\rm spin})^{-0.7060}$. To avoid unphysical growth, we impose an upper limit on the accretion rate such that $\dot{m}  \le  10 ~\dot{m}_{\rm Edd}$.
 
At each time step, we extract $\lambda_{\rm Edd,m}$ from a Log-Normal distribution with mean $\bar{\lambda}_{\rm Edd,m}$ and width $\sigma$,
\begin{subequations}\label{eqs:accretion_parameters}
\begin{equation}
    \mathrm{log} \lambda_{\rm Edd,m} \hookrightarrow \mathcal{N}(\mathrm{log}\bar{\lambda}_{\rm Edd,m},\, \sigma),
\end{equation}
where $\sigma$ accounts for the stochasticity of the accretion process. We parametrise the redshift dependence of $\bar{\lambda}_{\rm Edd,m}$ as
\begin{equation}\label{eq:lambda_edd_redshift_evolution}
    \bar{\lambda}_{\rm Edd,m} = 10^{\lambda_{0}} \ \left( \frac{1+z}{8} \right)^{\alpha}\,,
\end{equation}
\end{subequations}
where $\lambda_{0}$ sets the accretion normalisation and $\alpha$ its redshift evolution. All 3 parameters, $\lambda_{0}, \alpha, \sigma$ are determined via MCMC (Sec.~\ref{sec:constraining_the_model}).

\subsection{Mergers}\label{subsec:BH_mergers}

We model BH coalescences with a delay relative to the corresponding DM halo mergers, accounting for the time required for BHs to sink towards the galaxy centre through dynamical friction and subsequently form and harden a binary. Similar delays have been considered in previous numerical and semi-analytical studies \citep[e.g.][]{Barausse2012,Katz2020,Sayeb2021,Chen2022}. While halo mergers occur at the {\it Shin-Uchuu} snapshot times, BH coalescences may take place at any intermediate time. We adopt a stellar mass\footnote{We assign stellar masses to DM haloes using the \citet[][hereafter \citetalias{Behroozi2019}]{Behroozi2019} relation (Appendix~\ref{App:Halo_mass_stellar_mass}), and examine the impact of the more recent \citet[][hereafter \citetalias{Shuntov2025}]{Shuntov2025} calibration in Appendix~\ref{appendix:Suntov_comparison}.} dependent delay, fitted to the results of the {\it New-Horizon} cosmological simulation \citep[top-left panel of Fig.~1]{Volonteri2020}, expressed as:
\begin{equation}\label{eq:dynamical_friction_time_delay}
    \log\left(\frac{t_{\rm delay}}{\mathrm{Gyr}}\right)
    = 0.92\log\left(\frac{M_\star}{\Msun}\right)-6.26.
\end{equation}

The adopted relation predicts long merger delays, exceeding $1\,\mathrm{Gyr}$ for $M_\star \geq 6.4 \times 10^6\rm \ M_\odot$. In particular, for $M_\star \geq 10^7\ \rm M_\odot$, the predicted delays exceed the cosmic time spanned by our merger trees, meaning that no BH--BH coalescence can occur within the simulated interval for these systems. By construction, our BH growth histories are therefore primarily driven by gas accretion.

We acknowledge that our delay prescription is a simplified parameterisation of the merger process, as coalescence timescales likely depend on redshift and host-galaxy properties. For instance, \citet{Izquierdo2020} find that gas-rich BH binaries formed at $z > 3$ coalesce within $100\,\mathrm{Myr}$, whereas a significant fraction of those formed at $z < 3$ experience delays longer than $1\,\mathrm{Gyr}$. Although these timescales refer to the binary-hardening and gravitational-wave inspiral phases, and are thus not directly comparable to our post-halo-merger delays, shorter actual delays would imply that our model underestimates the merger contribution to BH growth.

However, the role of mergers in galaxy and BH assembly is still not fully understood, making our approximation a reasonable first-order approach. Moreover, our resulting accretion-dominated scenario aligns well with cosmological simulations, which show that gas accretion drives high-redshift BH mass growth while mergers play a subdominant role \citep[e.g.,][]{Ni2022,Zhu2022}. This is further supported on the galaxy side by \citet{Fu2026}, who find that stellar-mass assembly at $z \gtrsim 5$ is dominated by in-situ star formation rather than mergers, alongside a weak dependence of dark matter halo major merger rates on halo mass.


\begin{figure*}
    \centering
    \begin{subfigure}{0.32\textwidth}
        \includegraphics[width=\linewidth]{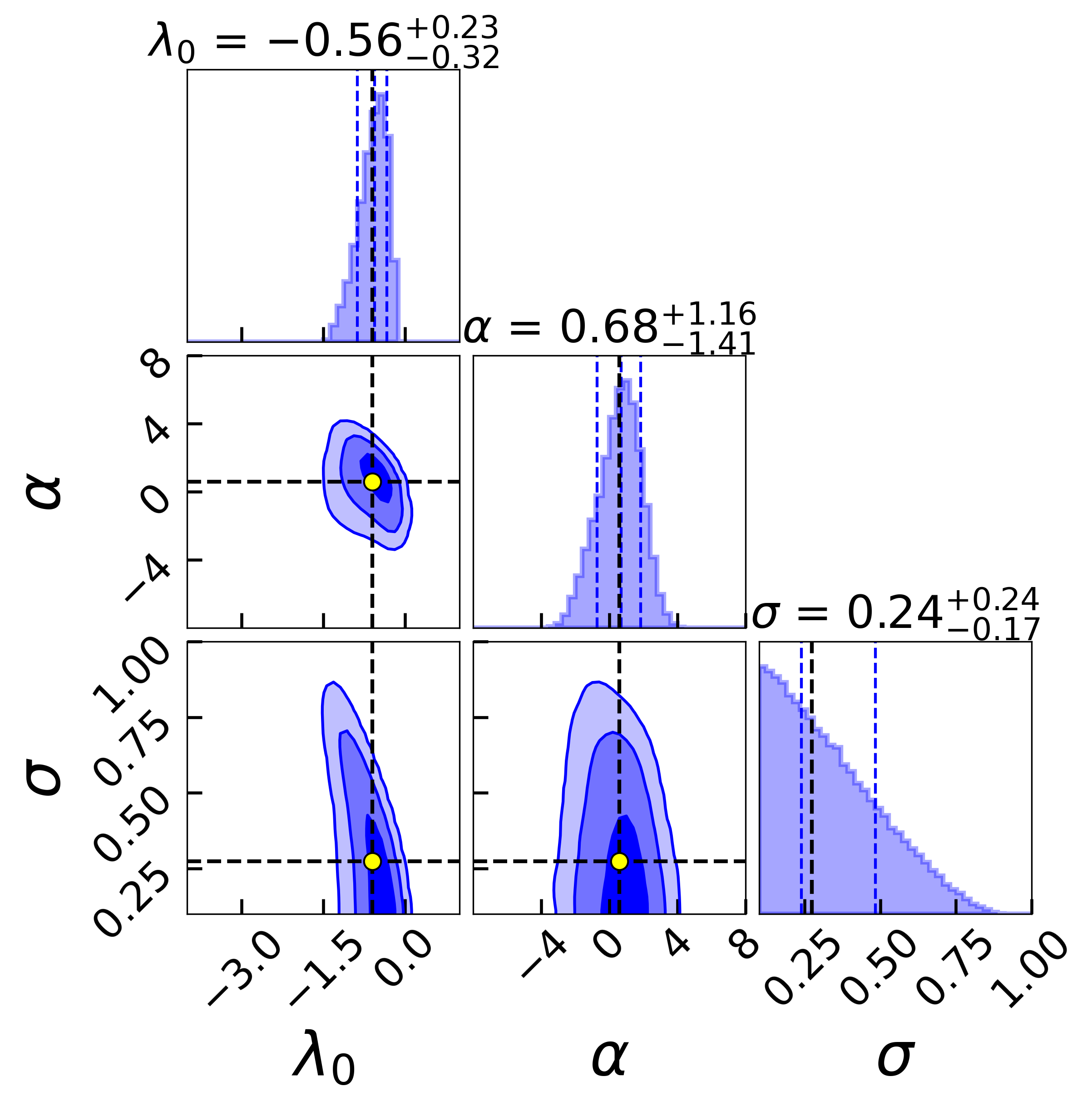}
    \end{subfigure}\hfill
    \begin{subfigure}{0.32\textwidth}
        \includegraphics[width=\linewidth]{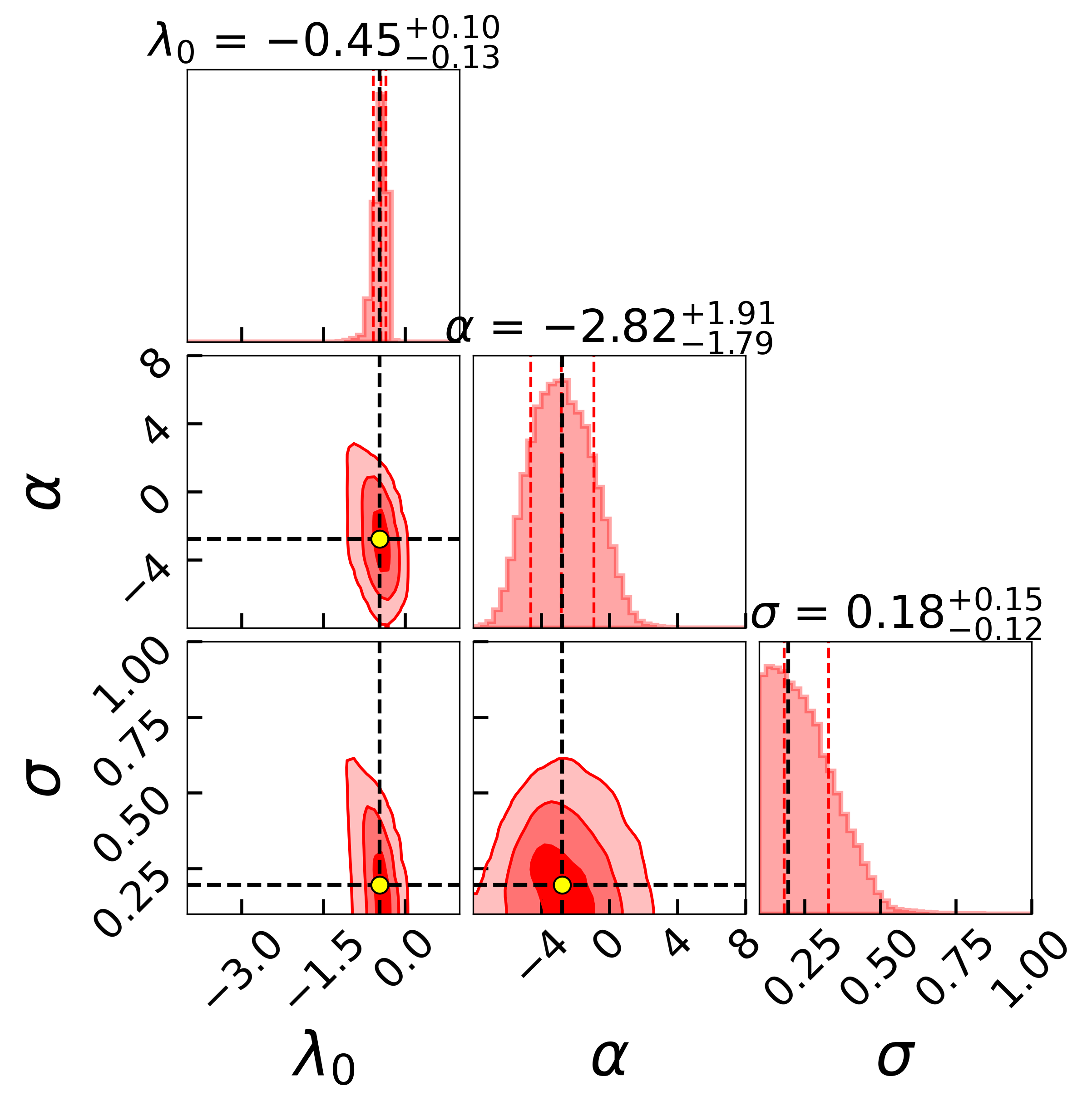}
    \end{subfigure}\hfill
    \begin{subfigure}{0.32\textwidth}
        \includegraphics[width=\linewidth]{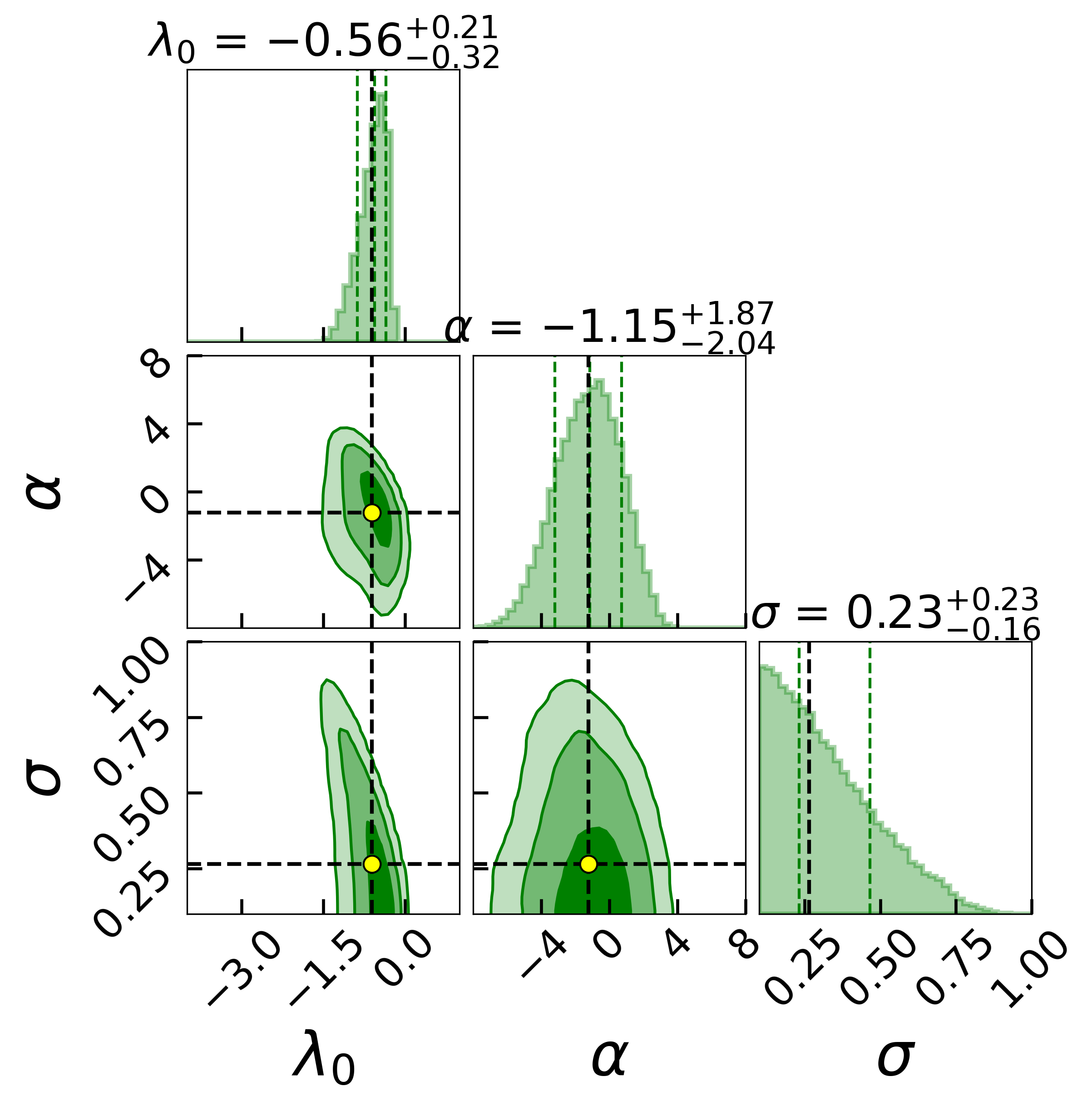}
    \end{subfigure}

    \vspace{0.3cm} 

    \begin{subfigure}{0.32\textwidth}
        \includegraphics[width=\linewidth]{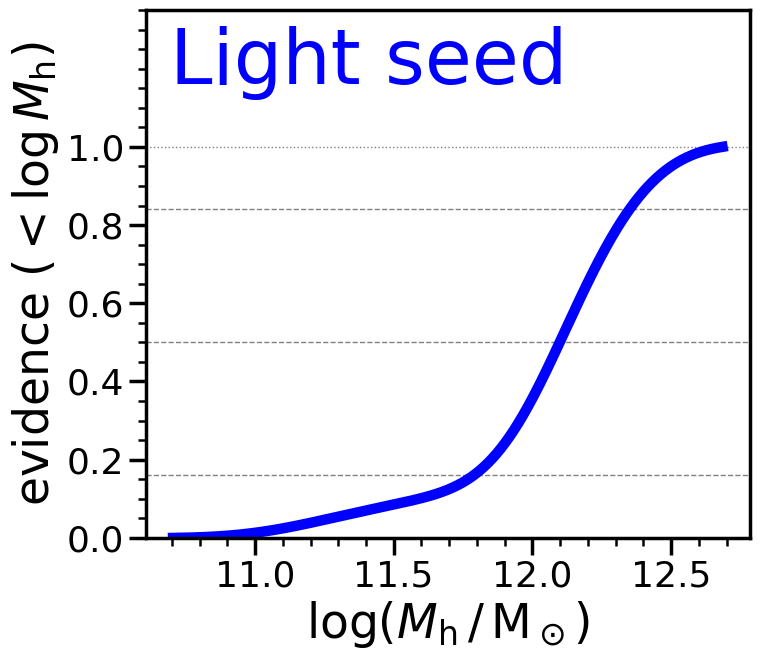}
    \end{subfigure}\hfill
    \begin{subfigure}{0.32\textwidth}
        \includegraphics[width=\linewidth]{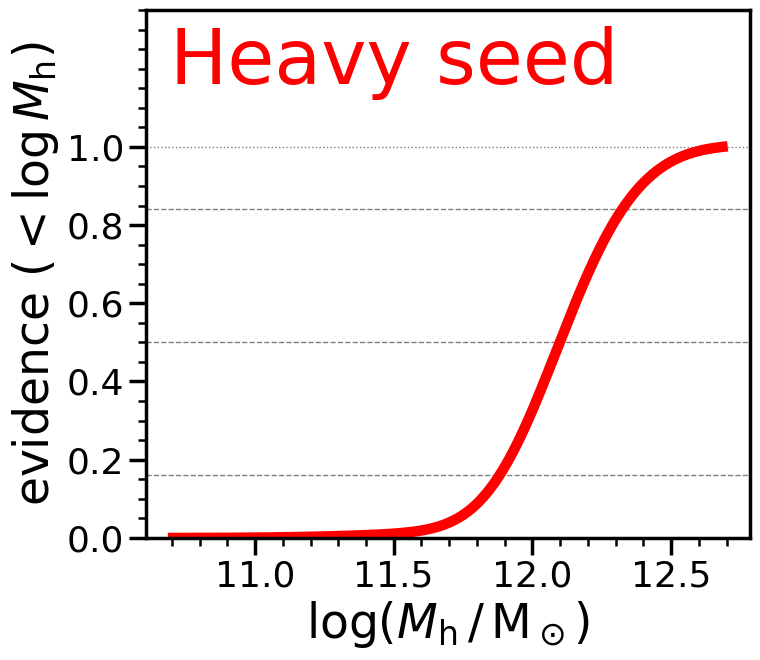}
    \end{subfigure}\hfill
    \begin{subfigure}{0.32\textwidth}
        \includegraphics[width=\linewidth]{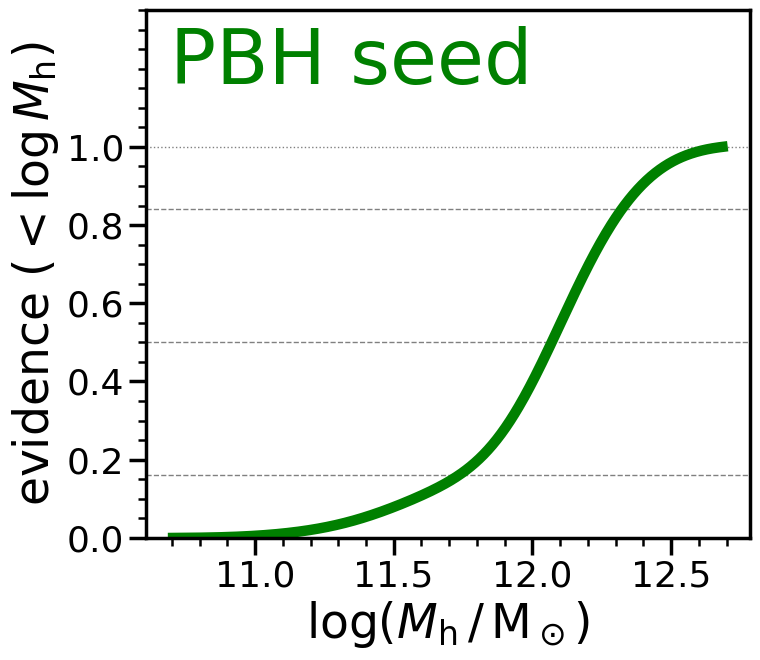}
    \end{subfigure}

    \caption{
    Top panels: Posterior distributions of the parameters $\lambda_0$, $\alpha$, and $\sigma$ (Sec.~\ref{subsec:BH_accretion}, in particular Eq.~\ref{eqs:accretion_parameters}) governing the accretion of UNCOVER-41225, that is observed to host a BH with mass $\log(M_{\mathrm{BH}}/\mathrm{M}_\odot) = 7.7 \pm 0.4$ at $z=6.76$ \citep{Greene2024}.
    From left to right, each column corresponds to a different seeding prescription (light, heavy, and PBH seeds, see Sec.~\ref{subsec:BH_seed}).
    Bottom panels: prediction of the dark-matter halo mass ($M_h$) hosting UNCOVER-41225 at $z=6$. Each panel shows the cumulative distribution function (CDF) of $M_h$ weighted by the Bayesian evidence of each model (Eq.~\ref{eq:bayesian_weight}).
    \label{fig:non_LRDs_evidence_plots}
    }
\end{figure*}
\begin{figure*}[!t]
\centering
\includegraphics[width=\textwidth,trim=0 0 0 2cm,
      clip]{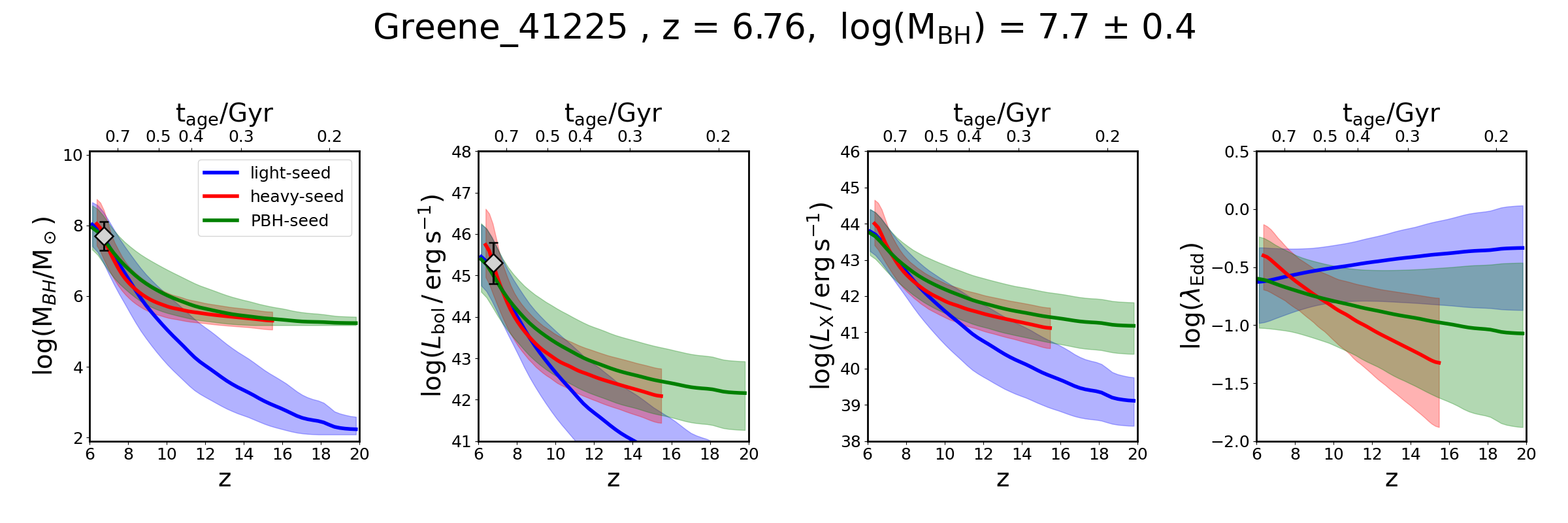}
\caption{Redshift evolution of $M_{BH}$, $L_{bol}$, $L_X$, and $\lambda_{Edd}$ (from left to right) for UNCOVER‑41225 \citep{Greene2024}.
In each panel, quantities are weighted by the Bayesian evidence over all merger trees, with the line (shaded area) giving the median (16-84\%) of the posteriors; curves of different colours indicate different seeding prescriptions, as reported in the legend. We underline that the plotted relations summarise an ensemble of stochastic growth histories: at each time step, the mass-based Eddington ratio $\lambda_{\rm Edd,m}$ is drawn from a log-normal distribution with dispersion $\sigma$, constrained by the MCMC. Thus, the median curves are population summaries, not smooth deterministic growth tracks.}
\label{fig:non_LRDs_BH_properties_evolution}

\end{figure*}
\section{Results}\label{sec:constraining_the_model}
We first constrain the free parameters of the model with the data reported in Table \ref{table:JWST_BHs} and \ref{table:QSOs_Vito_sample}. Parameter estimation is performed with a MCMC analysis using the MultiNest algorithm \citep{Feroz2009}, which samples the posterior distribution and provides the Bayesian evidence for model comparison. For each observed BH with properties $\theta_{\rm obs}=(M_{\rm BH},L_{\rm bol},L_{\rm X},M_\star,z)$ 
, the analysis proceeds as follows:

\begin{enumerate}

    \item Each merger tree ${\rm MT}_i$ is initialised with a seed BH according to the adopted seeding prescription of Sec. \ref{subsec:BH_seed},
    and evolved from the seeding redshift to $z_{\rm obs}$ following the accretion
    model\footnote{To avoid unphysical solutions caused by the $\lambda_0$--$\alpha$ degeneracy, we impose $M_{\rm BH}/M_{\rm halo}<10^{-2}$.} of Sec.~\ref{subsec:BH_accretion} and the merger treatment of
    Sec.~\ref{subsec:BH_mergers}.

    \item The accretion parameters are constrained independently for each merger tree, adopting flat priors $\lambda_0\in[-4,1]$, $\alpha\in[-8,8]$, and $\sigma\in[0.01,1]$, with the likelihood given by 
    \begin{equation}\label{eq:likelihood}
        \ln \mathcal{L} = -\frac{1}{2}\sum_j
        \frac{\left(\theta_{j,\rm model}-\theta_{j,\rm obs}\right)^2}{\sigma_{\theta_{j,\rm obs}}^2}.
    \end{equation}
    This yields, for each tree, the posterior $P_i=P(\lambda_0,\alpha,\sigma\,|\,\theta_{\rm obs},{\rm MT}_i)$ and its Bayesian evidence $\zeta_i$.

    \item Since the merger history of each source is unknown, we marginalise over all halo assembly histories through an evidence-weighted average:
    \begin{equation}\label{eq:bayesian_weight}
        P(\lambda_0,\alpha,\sigma\,|\,\theta_{\rm obs})=\sum_i w_i P_i,
        \qquad
        w_i=\frac{\zeta_i}{\sum_j\zeta_j}.
    \end{equation}

    \item The redshift evolution of BH properties is reconstructed by sampling the evidence-weighted posterior and generating, for each merger tree, evolutionary tracks of $M_{\rm BH}$, $\lambda_{\rm Edd}$, $L_{\rm bol}$, and $L_{\rm X}$, weighted by $w_i$. Combining these realisations yields the posterior distributions of the growth histories (e.g., $M_{\rm BH}$--$z$) consistent with the observations.
\end{enumerate}

This procedure is repeated for all objects in the observational sample of Sec.~\ref{sec:obs_sample}. The hard X-ray luminosity is computed with the bolometric correction of \cite{Shen2020},
\begin{equation}\label{eq:bolometric_correction}
    L_{\rm bol}/L_{\rm X}=
    4.073 \left(\frac{L_{\rm bol}}{10^{10}L_\odot}\right)^{-0.026}+12.60
    \left(\frac{L_{\rm bol}}{10^{10}L_\odot}\right)^{0.278},
\end{equation}
including the intrinsic scatter of the relation. Recent X-ray observations of luminous $z\gtrsim 6$ QSOs reveal a broad distribution of X-ray bolometric corrections, with a minority of sources displaying significant X-ray weakness relative to standard luminosity-dependent relations \citep{Tortosa2026QSO}. Including the intrinsic scatter in our adopted correction allows us to account, at least partially, for this source-to-source variation.

\subsection{Overview of the results for a single source}\label{subsec:oberview_one_obs}

As an example, we focus on the MCMC results for UNCOVER-41225, a source observed at $z=6.76$ by \citet{Greene2024}, with an inferred BH mass of 
$\log(M_{\rm BH,\,obs}/\mathrm{M}_\odot)=7.7\pm0.4$.

The top panels of Fig.~\ref{fig:non_LRDs_evidence_plots} show the posterior distributions for the light-, heavy-, and PBH-seed scenarios (from left to right), obtained after marginalising over merger histories using Bayesian evidence weighting (Eq.~\ref{eq:bayesian_weight}). The three models yield similar $\lambda_0$ and $\sigma$ values, but differ in $\alpha$. The light-seed model favours $\alpha\simeq0$, indicating little redshift evolution of the Eddington ratio, while the heavy- and PBH-seed models prefer negative $\alpha$, corresponding to increasing Eddington ratios towards lower redshift.

The bottom panels show the normalised cumulative Bayesian evidence as a function of halo mass at $z=6$, illustrating the relative support for different host halo masses across the seeding models. The light- and heavy-seed models favour massive haloes ($M_{\rm halo}>10^{12}~\mathrm{M}_\odot$), whereas the PBH-seed model also shows appreciable support for lower-mass haloes ($M_{\rm halo}=10^{11.5}$–$10^{12}~\mathrm{M}_\odot$).

Fig. ~\ref{fig:non_LRDs_BH_properties_evolution} shows the reconstructed evolution of $M_{\rm BH}$, $L_{\rm bol}$, $L_{\rm X}$, and $\lambda_{\rm Edd}$. Given the stochastic nature of $\lambda_{\rm Edd}$, we present the median evolution rather than individual trajectories from all merger trees. Solid lines indicate the median evolution and shaded regions the $1\sigma$ confidence intervals. The heavy- and PBH-seed models exhibit similar smooth evolutionary tracks, whereas the light-seed model requires more rapid growth. 

Consistent with the posterior on $\alpha$, $\lambda_{\rm Edd}$ decreases with redshift for the heavy- and PBH-seed scenarios but increases for the light-seed case.
\begin{figure*}
    \centering

    \hfill
    \begin{subfigure}{\textwidth}
        \includegraphics[width=\linewidth,trim=0 0 0 2cm, clip]{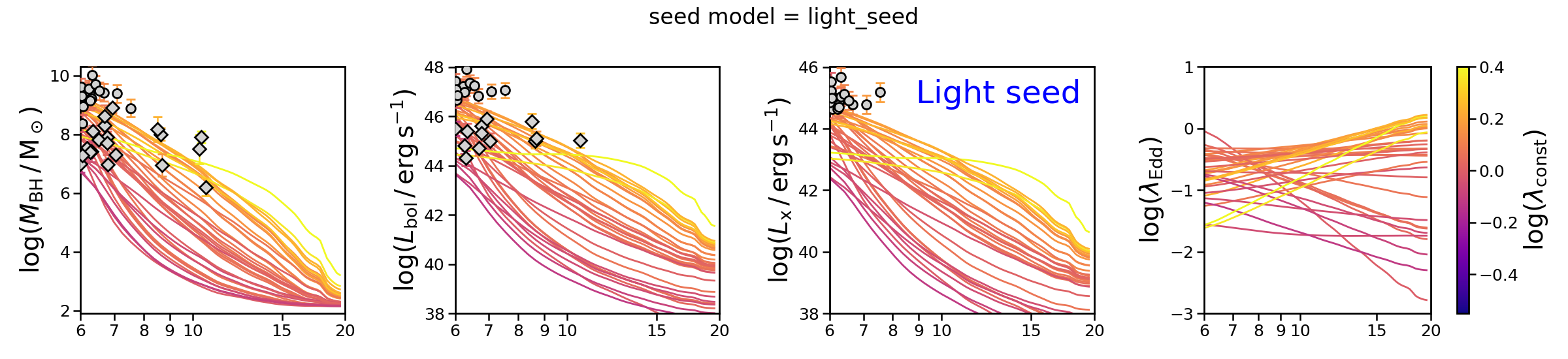}
    \end{subfigure}
    \begin{subfigure}{\textwidth}
        \includegraphics[width=\linewidth,trim=0 0 0 2cm,
      clip]{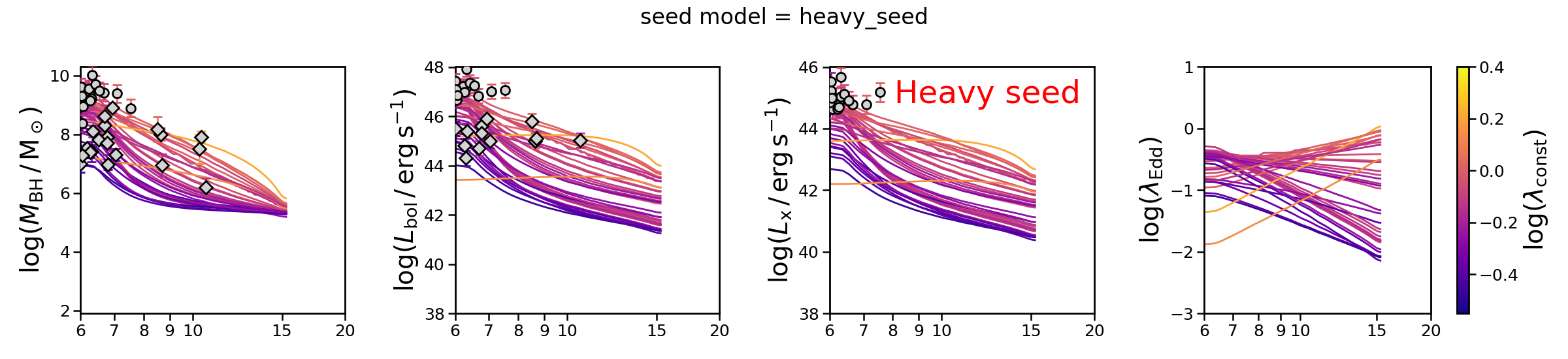}
    \end{subfigure}
    \hfill
    \begin{subfigure}{\textwidth}
        \includegraphics[width=\linewidth,trim=0 0 0 2cm,
      clip]{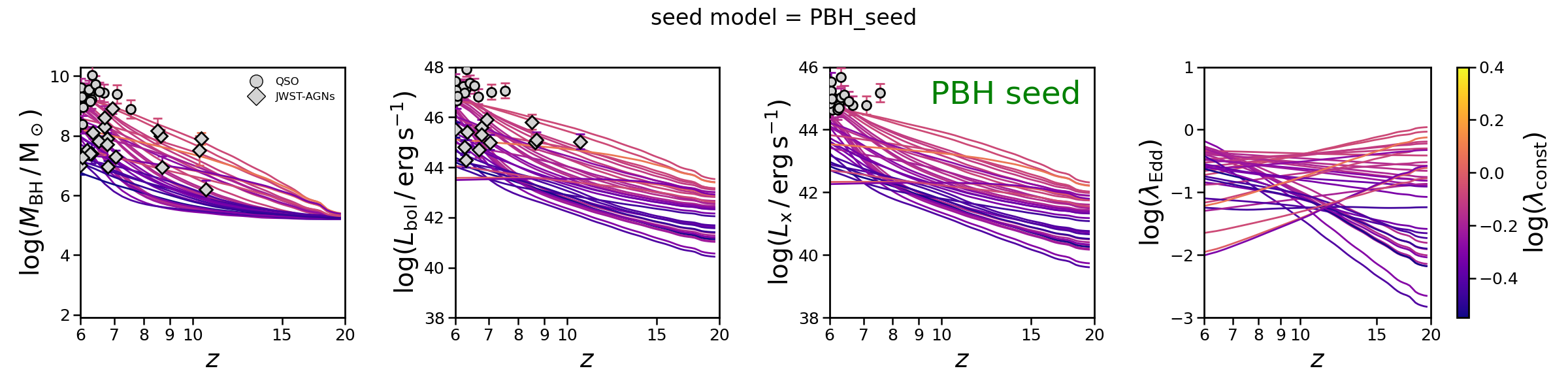}
    \end{subfigure}
    \caption{Redshift evolution of $M_{BH}$, $L_{bol}$, $L_X$, and $\lambda_{Edd}$ for all the considered observations.
    Each row represents a different seeding model: light, heavy, and PBH seed from top to bottom.
    Grey symbols with error bars show the observational constraints used for MCMC parameter determination: circles for QSOs, squares for LRDs, and diamonds for non-LRDs (see Tables \ref{table:JWST_BHs} and \ref{table:QSOs_Vito_sample}).
    The colour bar indicates the constant Eddington ratio ($\lambda_{\rm const}$) that would be required to reproduce the inferred BH mass (see Eq. \ref{eq_lambda_const}).
    \label{fig:all_BH_properties_evolution}
    }
\end{figure*}

\subsection{Combined results from the whole sample}\label{subsec:considering_all_obs_paths}

Fig.~\ref{fig:all_BH_properties_evolution} presents the redshift evolution of $M_{\rm BH}$, $L_{\rm bol}$, $L_{\rm X}$, and $\lambda_{\rm Edd}$ for the full sample. The top, middle, and bottom panels correspond to the light-, heavy-, and PBH-seed scenarios, respectively. The observational constraints used in the MCMC analysis are shown as grey markers.

For each source, the solid line shows the median evolutionary track reconstructed from the MCMC posterior, from the seeding redshift to $z=6$. The tracks are colour-coded by the constant Eddington ratio required to reproduce the observed BH mass,
\begin{equation}\label{eq_lambda_const}
 \lambda_{\rm const} =
 \mathrm{ln}\left(
 \frac{M_{\rm BH}}{M_{\rm seed}}\right)
 \left(\frac{\epsilon_r}{1-\epsilon_r}\right)
 \frac{t_{\rm Edd}}{t_{\rm obs}-t_{\rm seed}},
\end{equation}
where we assume a constant radiative efficiency of $\epsilon_r=0.1$, $t_{\rm seed}$ and $t_{\rm obs}$ denote the ages of the Universe at the seeding and observation epochs, respectively. Larger values of $\lambda_{\rm const}$ correspond to growth histories that require higher sustained Eddington ratios.

The PBH-seed model requires the lowest values ($0.3\lesssim\lambda_{\rm const}\lesssim1.2$), owing to its earlier seeding epoch and larger seed masses. Although light seeds form earlier than heavy seeds ($z\sim20$ versus $z\sim16$), their smaller initial masses ($10^2$ versus $10^5~\mathrm{M}_\odot$) require higher accretion rates, yielding $0.5\lesssim\lambda_{\rm const}\lesssim2.5$, compared to $0.5\lesssim\lambda_{\rm const}\lesssim1.6$ for heavy seeds. 

The first column shows the BH mass evolution. Light seeds undergo rapid early growth between $z=20$ and $z=15$, typically gaining upto $\sim10^2$--$10^4~\mathrm{M}_\odot$. PBH seeds grow more moderately over the same interval ($\sim10$--$10^2~\mathrm{M}_\odot$), but converge to an evolution similar to the heavy-seed model by $z\lesssim15$.

The second column shows the bolometric luminosity evolution. The light-seed model spans a wider luminosity range, reaching $L_{\rm bol}\sim10^{40}$--$10^{46}$ erg s$^{-1}$ at $z\sim9$--10, whereas the heavy- and PBH-seed models occupy a narrower but systematically brighter range, $L_{\rm bol}\sim10^{42}$--$10^{46}$ erg s$^{-1}$, reflecting their more sustained growth.

The third column shows the hard X-ray luminosity. Since detections of X-ray emission are available only for the quasar sample, in our MCMC analysis, we consider $L_{\rm X}$ constraints only in these cases. For what concerns JWST sources, only $z>6$ {\it Chandra} upper limits are available: $L_{\rm X} \lesssim 10^{43.08} - 10^{44.03} \ \rm erg \ s^{-1}$ \citep[][]{Ananna2024} and $L_{\rm X} \lesssim 10^{42.72} - 10^{43.46}\ \rm erg \ s^{-1}$ \citep[][]{Maiolino2025a}. From our results, JWST sources typically occupy the range $L_{\rm X}\sim 10^{42}-10^{44}\, \rm {erg}\,\rm{s}^{-1}$, broadly consistent with such upper limits.

The fourth column shows the evolution of the luminosity-based Eddington ratio. Since the radiative efficiency decreases at high accretion rates, the corresponding mass-accretion-based Eddington ratio, $\lambda_{\rm Edd,m}$, can be substantially higher than the luminosity-based value shown here.

\subsection{Scaling relations}\label{sec:scaling_relations}

Building on the results of the previous section, in order to compute the BH mass and luminosity functions at $z=6$, we first analyse the scaling relations between the reconstructed BH properties of the observed sources, and the host halo mass. These relations are then convolved with the halo mass function, adopting the \cite{Sheth1999} formalism, to derive the BH mass and luminosity functions.

\begin{figure*}[t]
    \centering
    \includegraphics[width=\linewidth]{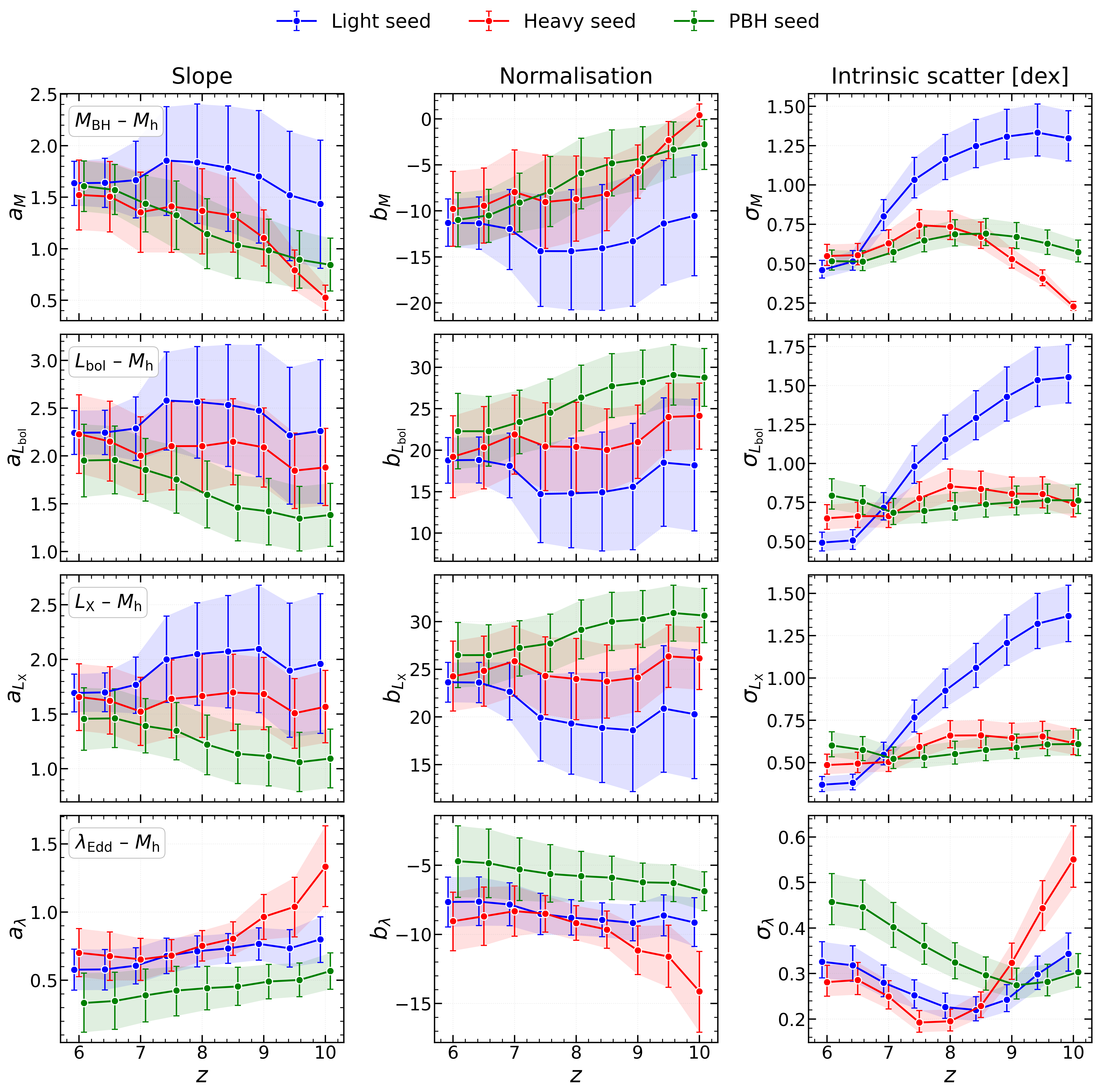}
    \caption{Columns show the slope $a$, intercept $b$ and intrinsic scatter $\sigma$ as functions of redshift. From top to bottom, rows show the $M_{\rm BH}$--$M_{\rm h}$, $L_{\rm bol}$--$M_{\rm h}$, $L_{\rm X}$--$M_{\rm h}$ and $\lambda_{\rm Edd}$--$M_{\rm h}$ relations. Points indicate posterior medians, while error bars and shading show the 16th–84th percentile range. Blue, red, and green solid lines correspond to the light-seed, heavy-seed, and PBH-seed models, respectively.}
    \label{fig:Lx-Mhalo_z_evolution}
\end{figure*}

The MCMC analysis allows us to infer the joint distribution of the predicted BH and host halo properties ($M_{\rm BH}$, $L_{\rm bol}$, $L_{\rm X}$, $M_{\rm halo}$) at any redshift by marginalising over all merger histories using Bayesian evidence weights. We compute the resulting scaling relations between $M_{\rm halo}$ and the reconstructed BH properties in the redshift range $6\lesssim z\lesssim 10$ for the three seeding scenarios (shown in Appendix \ref{Appendix:scaling_relation_z_gt_6}). 
Each relation is fitted in log–log space using an MCMC analysis with a linear model, \(\langle\log Y\mid X\rangle=a\log X+b\), and an intrinsic Gaussian scatter \(\sigma\) in \(\log Y\) at fixed \(X\).

In this approach, we assume that the scaling relations inferred from observed JWST AGNs and quasars are representative of the underlying BH population at $6\lesssim z\lesssim 10$. However, observational selection biases and systematic uncertainties in BH mass estimates may skew the inferred relations towards overmassive systems, therefore boosting the resulting BH mass and luminosity functions.

To understand how the scaling relations evolve with redshift, we examine the slope $a$, intercept $b$, and scatter $\sigma$ of each relation for the three seeding prescriptions in Fig.~\ref{fig:Lx-Mhalo_z_evolution}. From top to bottom, the four rows show the results for the $M_{\rm BH}$--$M_{\rm h}$, $L_{\rm bol}$--$M_{\rm h}$, $L_{\rm X}$--$M_{\rm h}$, and $\lambda_{\rm Edd}$--$M_{\rm h}$ scaling relations, respectively.

The light-seed model exhibits larger $a$ and smaller $b$ values with respect to the other two models. However, their dispersion is high and the differences become statistically significant only at high-$z$, particularly when comparing the heavy-seed model with the light-seed one. Differences are more pronounced in the $\sigma$ evolution, showing that the light-seed model requires $\sigma$ values that are significantly higher than the other two models already at $z\sim 7$. Statistically significant differences in $\sigma$ between the heavy-seed and the PBH-seed emerge at $z\gtrsim9$ in the $M_{\rm BH}-M_{\rm halo}$ relation. These results suggest that the imprint of the seeding mechanism on the scaling relations becomes increasingly prominent at $z\gtrsim7$, particularly in the intrinsic scatter.

The redshift evolution of the $L_{\rm bol}$--$M_{\rm h}$ scaling relation exhibits trends similar to those found for the $M_{\rm BH}$--$M_{\rm h}$ relation. In particular, the intrinsic scatter is strongly sensitive to the seeding prescription at $z\gtrsim8$, with the light-seed model predicting a substantially larger scatter than the heavy-seed and PBH-seed models. A similar behaviour is observed for the $L_{\rm X}$--$M_{\rm h}$ relation. However, since the X-ray luminosity is derived from the bolometric luminosity using the bolometric correction of \citet{Shen2020}, the evolution of the $L_{\rm X}$--$M_{\rm h}$ relation is not independent of that of the $L_{\rm bol}$--$M_{\rm h}$ relation and therefore does not provide an additional independent constraint on the seeding models.

\begin{figure*}[t]
    \includegraphics[width=0.99\linewidth]{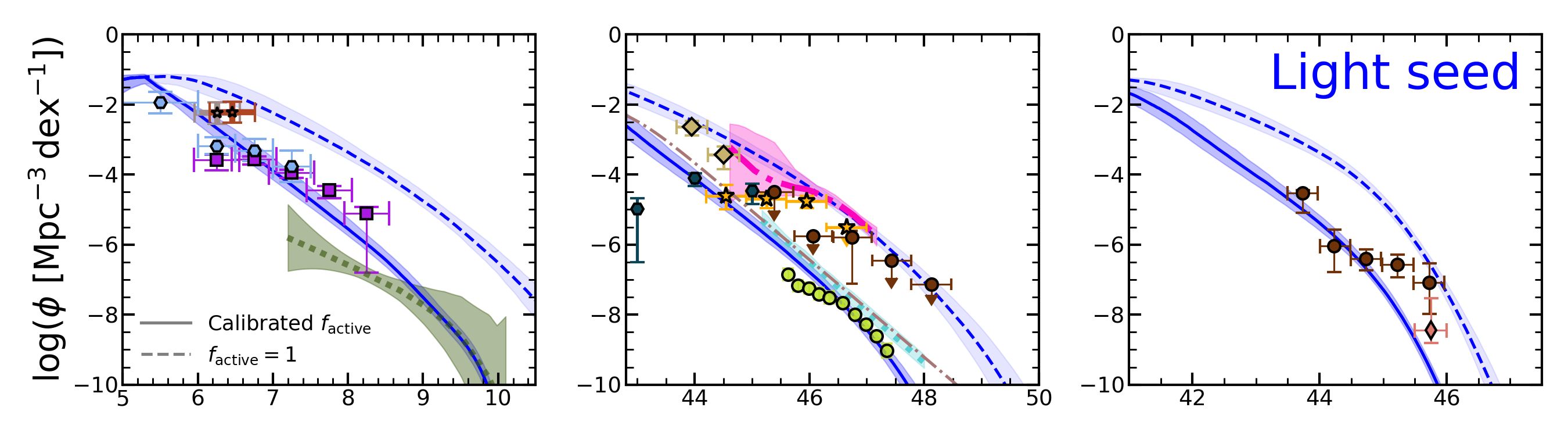}
    \newline
    \includegraphics[width=0.99\linewidth]{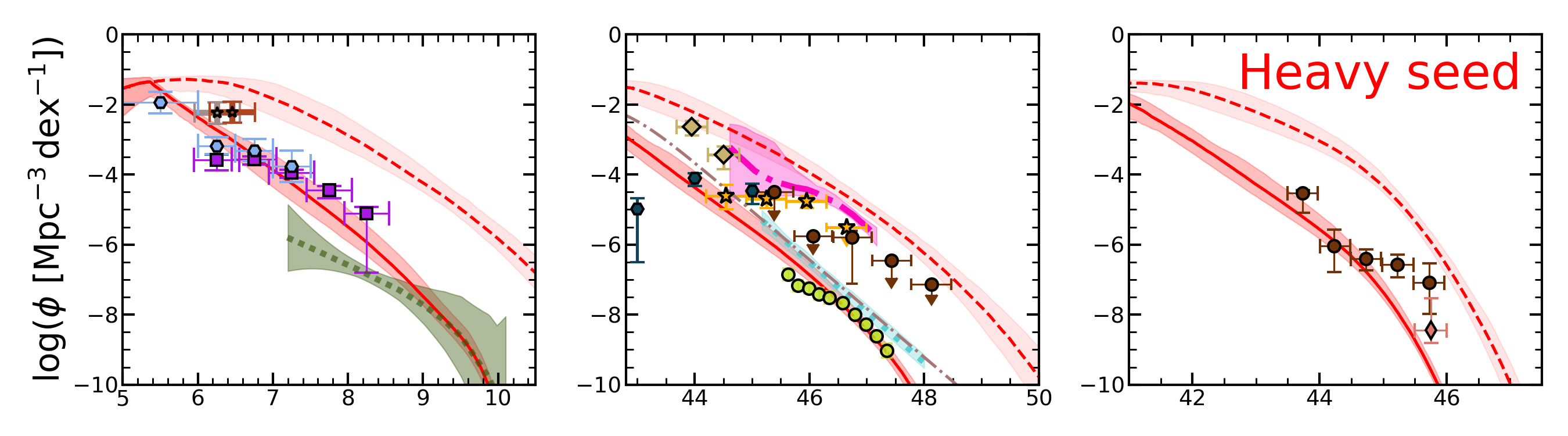}
    \newline
    \includegraphics[width=0.99\linewidth]{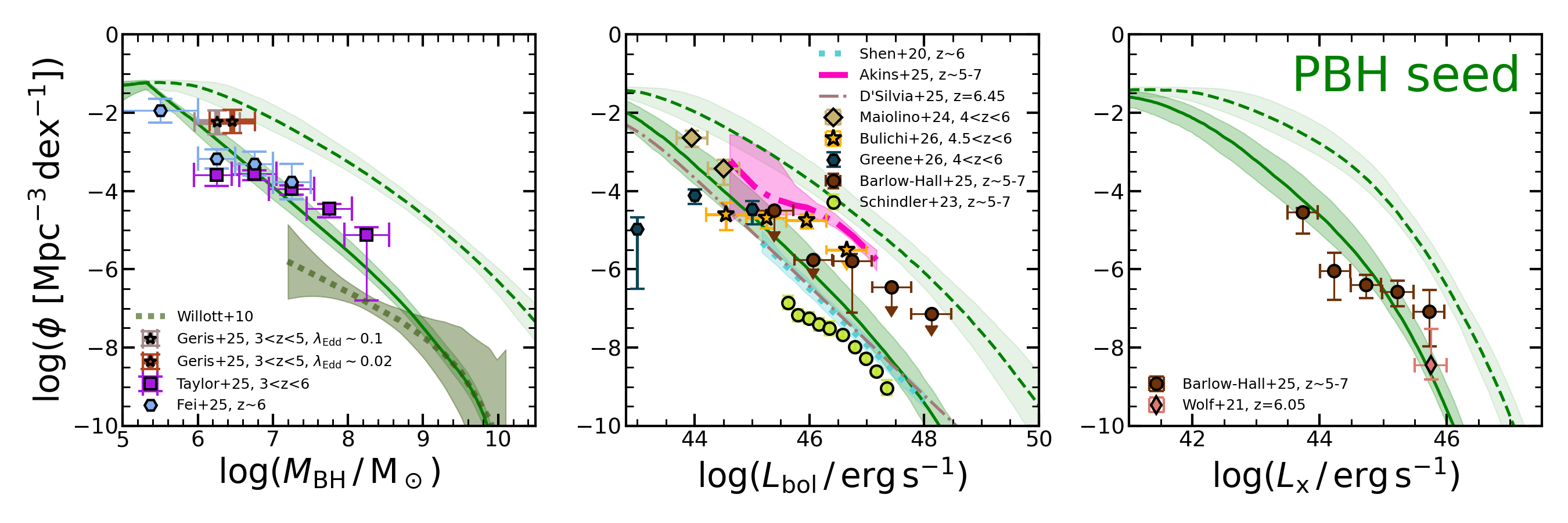}
    \caption{Black hole mass functions and luminosity functions (LF, $\Phi$) at $z=6$.
    Each row represents the different seeding models, light seed, heavy seed, and PBH seed from top to bottom.
    The dashed (solid) lines and lighter (darker) shaded regions indicate the mass and luminosity functions without (with) the application of active BH fraction corrections (see Sec. \ref{subsec:duty_cycle_theory} for details).
    We report the data for the BH mass function from \cite{Willott2010, Taylor2025a, Geris2026, Fei2025}, bolometric LF from \cite{Shen2020,  Schindler2023, Maiolino2024b, Akins2025, Barlow-Hall2025, Dsilva2025, Bulichi2026, Greene2026} and hard X-ray LF from \cite{Wolf2021,Barlow-Hall2025}.
    \label{fig:BHMF_LFs_at_z_6}
    }
\end{figure*}

\section{BH mass and luminosity functions}\label{sec:results}

We compute the comoving halo mass function, $ \Phi_{\rm HMF}(M_{\rm h})={\rm d}n_{\rm h}/{\rm d}\log M_{\rm h}$, using the formalism of \citet{Sheth1999}. Then, combining the former with the predicted $M_{\rm BH}$--$M_{\rm h}$ (Sec.~\ref{sec:scaling_relations}), we obtain the BH mass function:
\begin{equation}\label{eq:HMF_convolution_to_BHMF}
\Phi(M_{\rm BH}, z) =
\int  \Phi_{\rm HMF}(M_{\rm h})\,
P(\mathrm{log} \ M_{\rm BH}\mid M_{\rm h})\;
{\rm d}\log M_{\rm h},
\end{equation}
where $P(\mathrm{log} \ M_{\rm BH}\mid M_{\rm h})$ is the conditional probability density. At fixed $M_{\rm h}$, $P(\log M_{\rm BH}\mid M_{\rm h})$ is Gaussian in $\log M_{\rm BH}$, with mean $a_M\log M_{\rm h}+b_M$ and standard deviation $\sigma_M$. In the limit $\sigma_M\to 0$, Eq.~\ref{eq:HMF_convolution_to_BHMF} recovers the standard deterministic transformation ${\rm d}n_{\rm BH}/{\rm d}M_{\rm BH} = ({\rm d}n_{\rm h}/{\rm d}M_{\rm h})\,\left|{\rm d}M_{\rm h}/{\rm d}M_{\rm BH}\right|$.

The baseline bolometric luminosity function is obtained by convolving the halo mass function with the conditional bolometric luminosity distribution:

\begin{equation}
\Phi(L_{\rm bol}) = \int  \Phi_{\rm HMF}(M_{\rm h})\,
P(\log L_{\rm bol}\,|\,M_{\rm h})\, {\rm d}\log M_{\rm h},
\end{equation}
where $\Phi_{\rm HMF}$ is the halo mass function, and $P(\log L_{\rm bol}|M_{\rm h})$ is a log-normal distribution with mean $\langle \log L_{\rm bol}\mid M_{\rm h}\rangle =
\langle \log M_{\rm BH}\mid M_{\rm h}\rangle
+ \langle \log\lambda_{\rm Edd}\mid M_{\rm h}\rangle
+ \log(1.26\times10^{38})$. Assuming independent Gaussian residuals in
the $M_{\rm BH}$--$M_{\rm h}$ and $\lambda_{\rm Edd}$--$M_{\rm h}$
relations, the standard deviation in $\log L_{\rm bol}$ is
$\sigma_L=(\sigma_M^2+\sigma_\lambda^2)^{1/2}$.
At this stage, we assume that all eligible haloes host a BH and that all BHs are active. We revisit this assumption and introduce a mass-dependent active BH fraction in Sec.~\ref{subsec:duty_cycle_theory}.

Finally, we obtain the hard X-ray (2--10~keV) luminosity function from $\Phi(L_{\rm bol})$ using the luminosity-dependent bolometric correction $\kappa_{\rm X}(L_{\rm bol})=L_{\rm bol}/L_{\rm X}$ derived by \citet{Duras2020} for their combined AGN sample. We include the intrinsic scatter of this correction by computing
\begin{equation}\label{eq:Lx_LF}
\Phi(L_{\rm X}) =
\int \Phi(L_{\rm bol})\,
P(\log L_{\rm X}\mid L_{\rm bol})\,{\rm d}\log L_{\rm bol},
\end{equation}
where, at fixed $L_{\rm bol}$, the conditional probability density is Gaussian in $\log L_{\rm X}$, with mean $\log L_{\rm bol}-\log\kappa_{\rm X}(L_{\rm bol})$ and an adopted standard deviation of $\sigma_\kappa=0.30$~dex. In the limit $\sigma_\kappa\to0$, Eq.~\ref{eq:Lx_LF} reduces to the deterministic mapping $\Phi(L_{\rm X})=\Phi(L_{\rm bol})\, |{\rm d}\log L_{\rm bol}/{\rm d}\log L_{\rm X}|$.

For all three functions, we propagate uncertainty in the fitted scaling relations using 300 random draws from their posterior distributions. At each mass or luminosity, we report the median and the 16th--84th percentile range across these draws.

We compare in Fig. \ref{fig:BHMF_LFs_at_z_6} the results of our model at $z=6$ with available data of the BH mass and luminosity functions at high redshift ($3\lesssim z \lesssim 7$). Although a large number of observational constraints are available in this redshift range, the different measurements are not always mutually consistent. Significant discrepancies are present in both the BH mass function and the bolometric luminosity function. For the BH mass function, measurements based on bright quasars \citep{Willott2010} differ substantially from those inferred from JWST AGN samples \citep{Taylor2025a, Geris2026, Fei2025}, particularly over the mass range $7.5 \lesssim \log M_{\rm BH} \lesssim 8.5$. Similarly, for the bolometric luminosity function, estimates from bright AGN surveys \citep{Shen2020} are in tension with JWST measurements \citep{Akins2025} over the luminosity range $45.5 \lesssim \log L_{\rm bol}/\rm erg \ s^{-1} \lesssim 47.0$.

Our predicted BH mass functions (dashed lines) lie systematically above the observed ones, and the corresponding luminosity functions likewise overpredict most observational estimates. This discrepancy is expected: in our baseline calculation, every eligible halo hosts a BH ($f_{\rm seed} = 1$) and all BHs are assumed to be active ($f_{\rm active}=1$), whereas our scaling relations are calibrated exclusively on bright, actively accreting sources. Consequently, these curves should be regarded as strict upper limits rather than a physical total BH mass function at $z=6$. 

Actively accreting BHs represent only a fraction of the total BH population, which we call the {\it active BH fraction} ($f_{\rm active}$). Applying this correction is essential to match the observed high-redshift BH abundance, although the inferred $f_{\rm active}$ inevitably absorbs both observational selection biases and seed-occupation uncertainties (see Sec.~\ref{sec:discussion}). In the following section, we infer $f_{\rm active}$ from the observed BH mass function at $z=6$ and apply it to our model predictions.

\begin{figure}
    \centering
    \begin{subfigure}{0.49\textwidth}
        \includegraphics[width=\linewidth]{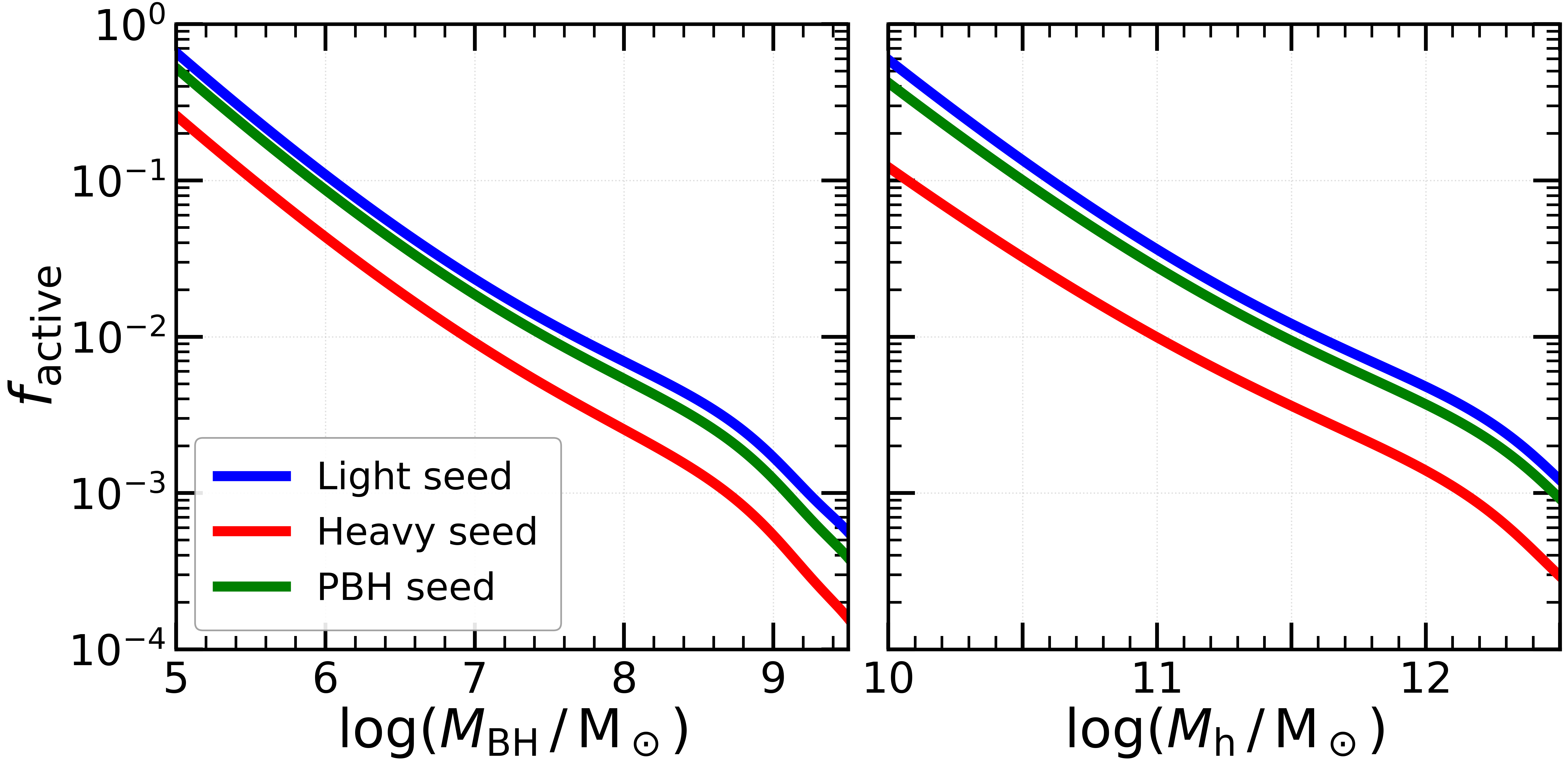}
    \end{subfigure}
    \begin{subfigure}{0.49\textwidth}
        \includegraphics[width=\linewidth]{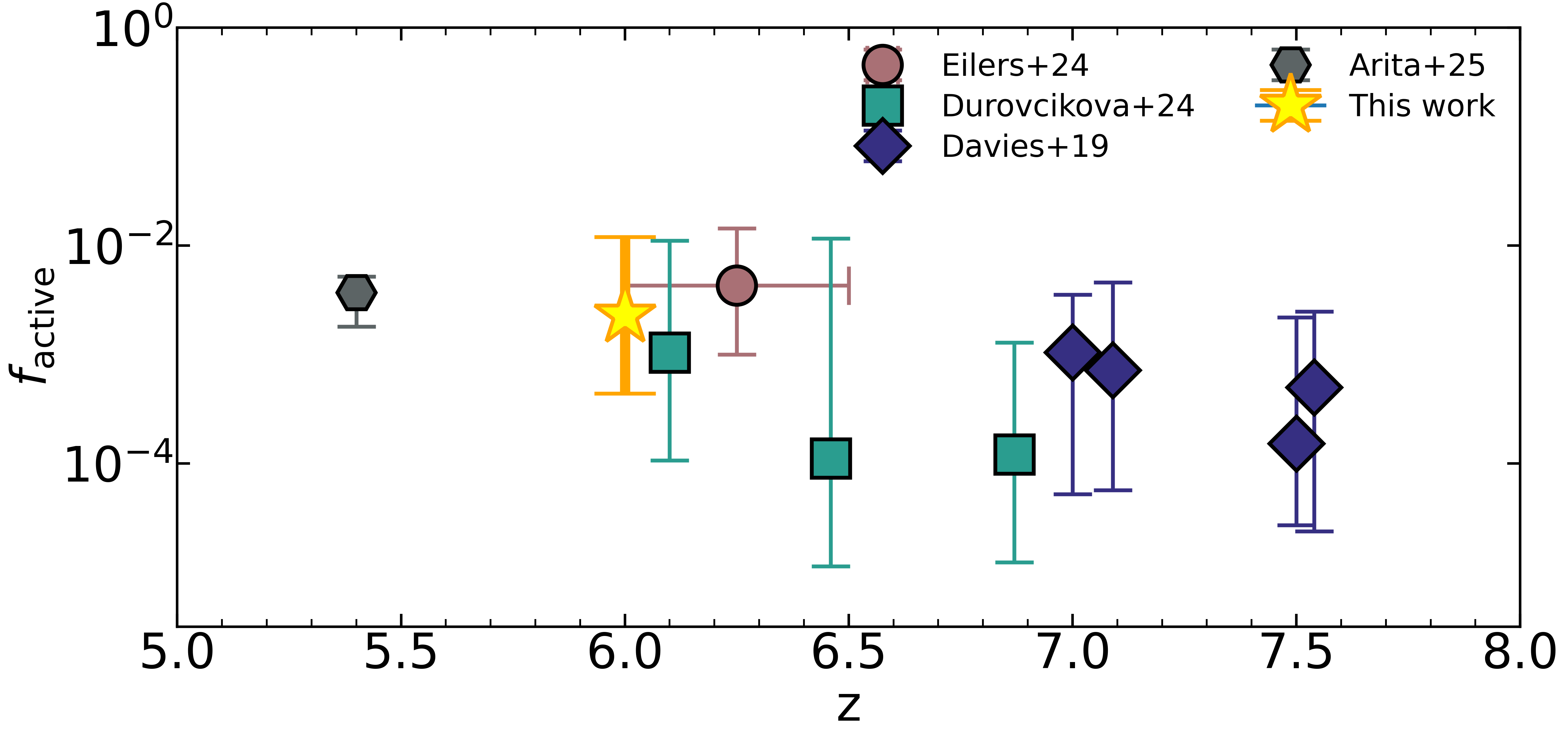}
    \end{subfigure}
\caption{
Top panels: Active BH fraction ($f_{\rm active}$) estimates at $z=6$ as a function of BH mass (left) and halo mass (right) for different seeding models. The active BH fraction is derived by comparing the predicted BHMFs with the observed one (see Sec. \ref{subsec:duty_cycle_theory}).  
\label{fig:fact_at_z6}
Bottom panel: comparison between observational constraints and our predictions for $M_{\rm h}>10^{11.5}\mathrm{M}_\odot$ (chosen to facilitate comparison with previous studies focusing on massive haloes). The dark-pink circles show the constraints from \citet{Eilers2024}, who infer the duty cycle of luminous quasars by comparing observed quasar--galaxy clustering with dark-matter simulations. The green squares show the constraints from \citet{Durovcikova2024}, who infer quasar lifetimes by fitting Ly$\alpha$ damping-wing profiles in stacked spectra of high-redshift quasars using radiative-transfer simulations; these lifetimes are used to estimate the duty cycle. The violet diamonds show the constraints from \citet{Davies2019}, who use Ly$\alpha$ proximity zones in high-redshift quasar spectra to constrain quasar activity timescales. The black hexagons represent the estimates from \citet{Arita2025}, based on the clustering of JWST-selected broad-line AGNs and the abundance of dark matter haloes. The yellow star shows our predictions, with error bars indicating the range spanned by the three seeding models.
}
\end{figure}
\subsection{Active black hole fraction corrections at $z=6$}\label{subsec:duty_cycle_theory}
We define a BH mass-dependent active BH fraction as follows:

\begin{equation}\label{eq:duty_cycle_Lbol}
    f_{\rm active} =  \frac{\Phi (M_{\rm BH})_{\mathrm{obs}}}{\Phi (M_{\rm BH})_{\mathrm{model}}}\,,
\end{equation}
where $\Phi (M_{\rm BH})_{\mathrm{model}}$ is the BH mass function resulting from our model, and $\Phi (M_{\rm BH})_{\mathrm{obs}}$ is the observed one. 

We derive the $f_{\rm active}$ in two steps.
First, we construct a smooth representation of the observed active BH mass function by jointly fitting a double-Schechter function, via an MCMC analysis, to the JWST-based estimates at $\log M_{\rm BH}/\Msun<8.5$ \citep{Taylor2025a, Geris2026, Fei2025} and to the QSO BH mass function at $\log M_{\rm BH}/\Msun>8.3$ \citep{Willott2010}; the overlap region ($8.3 < \log M_{\rm BH}/\Msun<8.5$) ensures a smooth transition between the two datasets.
Second, $f_{\rm active}$ is obtained as the ratio between this best-fitting active BH mass function and the total BH mass function predicted by our model.
%
The top panels of Fig.~\ref{fig:fact_at_z6} show the resulting fraction as a function of BH masses (left) and halo masses (right).  
We find that $f_{\rm active}$ varies from $\sim 0.1-0.5$ at $M_{\rm BH}\sim 10^{5}~\mathrm{M}_{\odot}$ ($M_{\rm halo}\sim10^{10}~\mathrm{M}_{\odot}$) to $\sim10^{-3}$ at $M_{\rm BH}\sim 10^{9}~\mathrm{M}_{\odot}$ ($M_{\rm halo}\sim10^{12}~\mathrm{M}_{\odot}$).

For each seed model, we apply $f_{\rm active} (M_{\rm BH})$ to the predicted BH mass function. The corresponding corrected luminosity function is then computed as follows:
\begin{equation}
\Phi_{\rm bol}^{\rm corr}(L_{\rm bol})
= \int \Phi_{\rm BH}^{\rm corr}(M_{\rm BH})\,
  P(\log\lambda_{\rm Edd}\mid M_{\rm BH})\,
  {\rm d}\log M_{\rm BH},
\label{eq:Lbol_LF_corrected}
\end{equation}
where
\begin{equation}
\begin{aligned}
P &(\log\lambda_{\rm Edd}\mid M_{\rm BH}) = \\[3pt]
& \frac{\int \Phi_{\rm HMF}(M_{\rm h})\,
P(\log M_{\rm BH}\mid M_{\rm h})\,
P(\log\lambda_{\rm Edd}\mid M_{\rm BH},M_{\rm h})\,
{\rm d}\log M_{\rm h}}
{\int \Phi_{\rm HMF}(M_{\rm h})\,
P(\log M_{\rm BH}\mid M_{\rm h})\,{\rm d}\log M_{\rm h}}
\end{aligned}
.
\label{eq:lambda_given_MBH}
\end{equation}
Here, $P(\log\lambda_{\rm Edd}\mid M_{\rm BH},M_{\rm h})$ is the conditional probability density for a BH of mass $M_{\rm BH}$, hosted by a halo of mass $M_h$, to accrete at $\lambda_{\rm Edd}$. Eq. \ref{eq:lambda_given_MBH} marginalises this distribution over all possible host-halo masses. At fixed \(M_{\rm BH}\), each halo mass is weighted by its abundance, \(\Phi_{\rm HMF}(M_{\rm h})\), and by the probability \(P(\log M_{\rm BH}\mid M_{\rm h})\) that it hosts a BH of the specified mass. The denominator ensures that the resulting distribution is normalised.

To determine \(P(\log \lambda_{\rm Edd}\mid M_{\rm BH},M_{\rm h})\), we jointly fit the $M_{\rm BH}$--$M_{\rm h}$ and $\lambda_{\rm Edd}$--$M_{\rm h}$ relations. At fixed halo mass, we model $\log M_{\rm BH}$ and $\log\lambda_{\rm Edd}$ as a bivariate Gaussian distribution. Their mean relations are $\mu_M=a_M\log M_{\rm h}+b_M$ and $\mu_\lambda=a_\lambda\log M_{\rm h}+b_\lambda$, with intrinsic scatters $\sigma_M$ and $\sigma_\lambda$, respectively. The correlation coefficient $\rho$ describes the correlation between the residuals of the two relations at fixed $M_h$. The conditional distribution of $\log\lambda_{\rm Edd}$ at fixed BH and halo mass is therefore Gaussian, with mean and standard deviation:
\begin{align}
\mu_{\lambda\mid M}
&= \mu_\lambda
 + \rho\,\frac{\sigma_\lambda}{\sigma_M}
   \left(\log M_{\rm BH}-\mu_M\right),\\
\sigma_{\lambda\mid M}
&= \sigma_\lambda\sqrt{1-\rho^2}.
\label{eq:lambda_conditional}
\end{align}
Thus, at fixed halo mass, BHs lying above or below the mean \(M_{\rm BH}\)–\(M_{\rm h}\) relation can have systematically different $\lambda_{\rm Edd}$ when \(\rho\neq0\); for \(\rho=0\), the conditional distribution reduces to the original \(\lambda_{\rm Edd}\)–\(M_{\rm h}\) relation.

By construction, the corrected BHMF reproduces the JWST measurements at $\log(M_{\rm BH}/ \rm M_\odot )<8.5$ and the quasar BHMF at $\log(M_{\rm BH}/ \rm M_\odot)>8.3$. 
However, for what concerns the LF, some observational estimates (e.g., \citealt{Akins2025}) remain in tension with our predictions. This discrepancy could arise from several effects, including: i) possible overestimates of the AGN luminosities in some samples (e.g., JWST LRDs and uncertainties in the bolometric correction), ii) uncertainties in the inferred number densities or survey volumes, iii) the presence of multiple AGN within a single halo (e.g., due to satellite or orphan galaxies), and iv) uncertainties introduced by scaling relations calibrated primarily on active AGN populations.

In the hard X-ray band (right panels of Fig.~\ref{fig:BHMF_LFs_at_z_6}), including the intrinsic scatter of the bolometric correction has a visible effect on the bright end. Because the luminosity function falls steeply, the scatter moves more objects up to higher $L_{\rm X}$ than down, raising the predicted number densities above $L_{\rm X}\sim10^{45}~{\rm erg~s^{-1}}$ by up to $\sim$0.3~dex relative to a one-to-one $L_{\rm bol}$--$L_{\rm X}$ mapping and improving the agreement with the observed X-ray luminosity functions. With this treatment, the predictions of all three seed models are consistent with the available X-ray constraints.

\subsection{Extending the active BH fraction beyond $z=6$}\label{factiveofz}
Extending our predictions to \(z>6\) requires specifying the redshift dependence of the active BH fraction. The bottom panel of Fig. \ref{fig:fact_at_z6} compares our estimate with existing observational constraints. However, these measurements cannot be compared at face value because active fractions and duty cycles are defined and inferred differently across studies \citep[see also][]{Roberts2026}. Clustering-based analyses, such as those of \citet{Eilers2024} and \citet{Arita2025}, estimate the fraction of haloes hosting an AGN above a given luminosity threshold by comparing AGN and halo abundances. In contrast, \citet{Durovcikova2024} and \citet{Davies2019} constrain the duration of individual luminous quasar episodes from Ly\(\alpha\) damping wings or proximity zones and convert the inferred lifetimes into duty-cycle estimates. These approaches probe different AGN populations, luminosity ranges, halo masses, and characteristic timescales.

Moreover, our \(f_{\rm active}\) is defined as the ratio between the observed active BH mass function and the total BH mass function predicted by our model, and also absorbs uncertainties in BH occupation, observational selection, and the adopted scaling relations. The literature measurements shown in Fig. \ref{fig:fact_at_z6} should therefore be regarded as qualitative consistency checks rather than direct measurements of the quantity defined here. Current constraints span a broad range and do not reveal a clear redshift dependence. 

Given the lack of sufficiently homogeneous measurements, introducing an explicit evolution would add unconstrained degrees of freedom. We therefore apply, for each seed model, the mass-dependent \(f_{\rm active}\) inferred at \(z=6\) unchanged at higher redshifts. This simplifying assumption is partly supported by the relatively short cosmic-time interval of \(\sim430\) Myr between \(z=6\) and \(z=9.5\), but should not be interpreted as evidence that \(f_{\rm active}\) is redshift-independent. Our predictions at \(z>6\) should consequently be regarded as conditional on this assumption.

\subsection{BH mass and luminosity functions at $z > 7$}

\begin{figure*}
\begin{center}
\hfill
    \begin{subfigure}{\textwidth}
    \centering
    \includegraphics[width=0.9\textwidth]{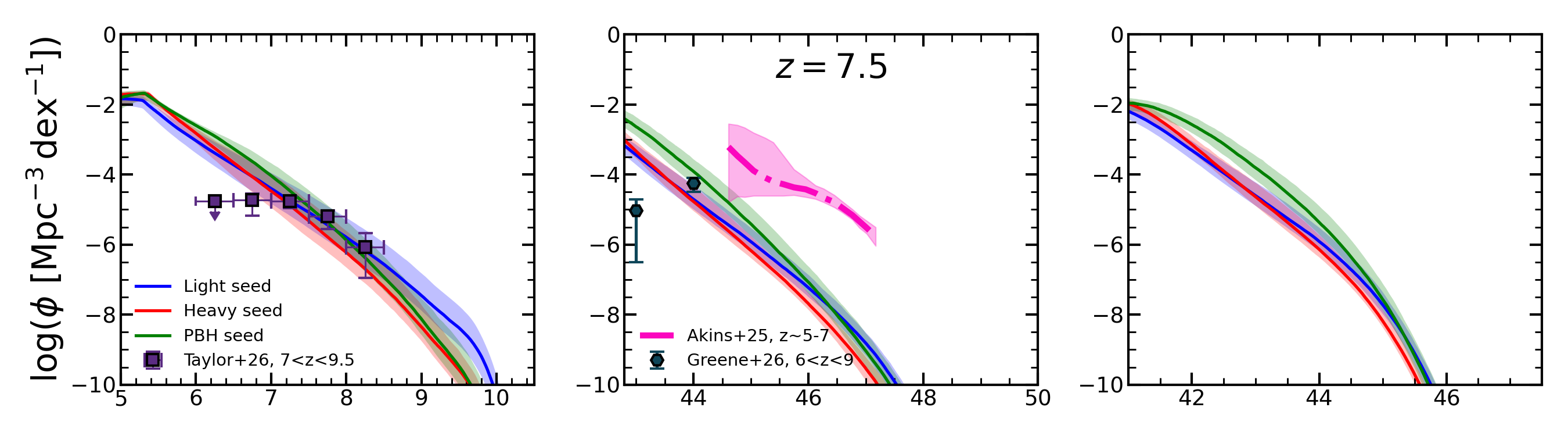}
    \includegraphics[width=0.9\textwidth]{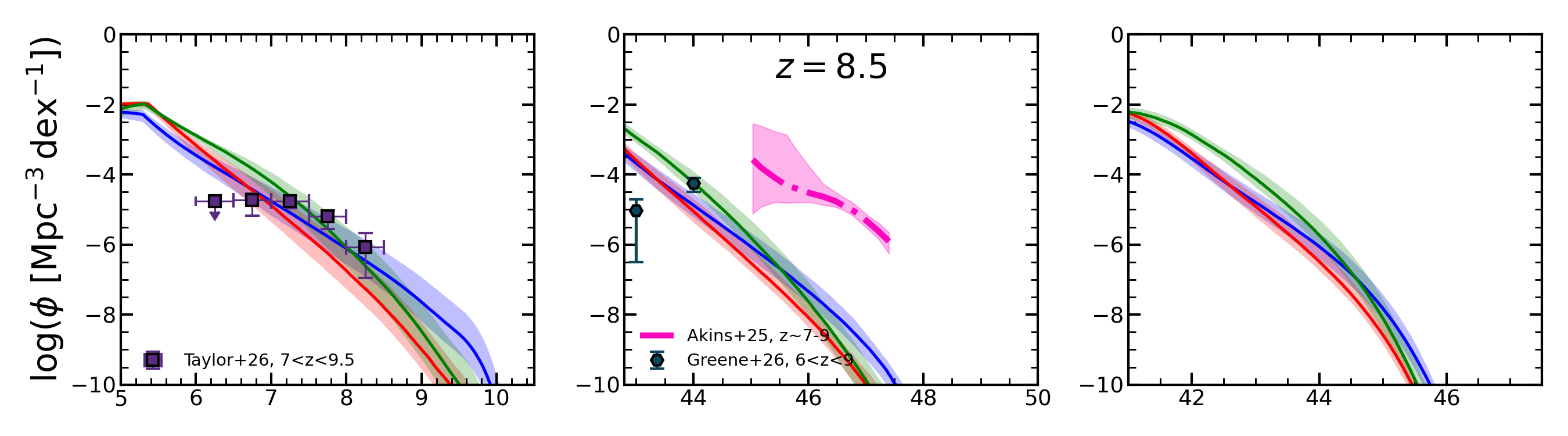}
    \includegraphics[width=0.9\textwidth]{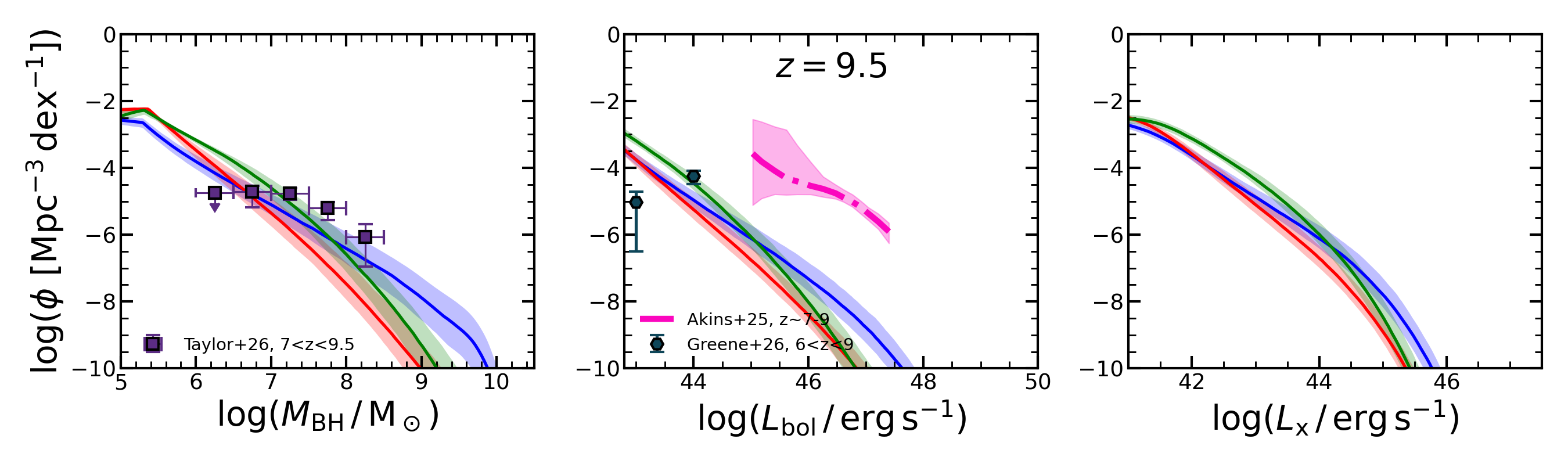}   
    \end{subfigure}
\caption{Predicted active BH mass functions (left), bolometric luminosity functions (centre) and hard X-ray luminosity functions (right) at $z=7.5$ (top-panels), $z=8.5$ (middle-panels) and $z=9.5$ (bottom-panels) for the different seeding models. BH mass functions observations from \cite{Taylor2026}, bolometric LF observations from \cite{Akins2025} and \cite{Greene2026} are reported.
\label{fig:BHMF_LFs_at_z_8_9_and_10}
}
\end{center}
\end{figure*}
We compute the BH mass and luminosity functions at $z>7$ following the procedure described in Secs. \ref{sec:scaling_relations} and \ref{sec:results}, and adopting the redshift-independent active BH fraction described in Sec. \ref{factiveofz}. Under this assumption, the redshift evolution of the differences among the three seed models is driven by their predicted BH populations and scaling relations, rather than by an imposed evolution of \(f_{\rm active}\).
Fig. \ref{fig:BHMF_LFs_at_z_8_9_and_10} shows the BH mass functions, the bolometric and hard X-ray luminosity functions predicted by the three seed models at $z=7.5, 8.5, 9.5$ (from top to bottom). 

At \(z = 7.5\) (top row), the three seeding scenarios predict BH mass functions that are consistent with each other within their \(1\sigma\) uncertainty. Thus, the BH mass function alone cannot discriminate between seeding channels at this epoch. However, the bolometric luminosity function (top-middle panel) may help to break this degeneracy at the faint end (around \(L_{\text{bol}} \sim 10^{43.5} - 10^{44}\,\text{erg s}^{-1}\)), where the PBH-seed prediction emerges above the \(1\sigma\) bands of both the light- and heavy-seed models (by \(\sim 0.5 - 0.7\,\text{dex}\)). A similar \(>1\sigma\) excess appears in the hard X-ray luminosity function around \(L_X \sim 10^{42.5} - 10^{43}\,\text{erg s}^{-1}\). At the bright end (\(L_{\text{bol}} \gtrsim 10^{46}\,\text{erg s}^{-1}\)), by contrast, all three models remain consistent within \(1\sigma\).

At \(z = 8.5\) (middle row), the main difference among the models lies in the overall slopes of the predicted distributions, with the heavy- and PBH-seed scenarios exhibiting steeper declines towards the massive and bright ends than the shallower light-seed curves. In the BH mass function (middle-left panel), the PBH-seed prediction exceeds the light-seed one by \(\sim 0.5\,\text{dex}\) at \(M_{\text{BH}} \sim 10^{6}\ \rm M_\odot\), while all three models remain consistent within \(1\sigma\) across the intermediate mass range (\(10^{6.5} \lesssim M_{\text{BH}}/\rm M_\odot \lesssim 10^{8}\)). Owing to its shallower slope, the light-seed BHMF rises above the heavy- and PBH-seed predictions by \(\sim 1\,\text{dex}\) at \(M_{\text{BH}} \sim 10^{8.5}\ \rm M_\odot\), although this separation becomes statistically significant (\(>1\sigma\)) only at larger masses. A similar trend is seen in the bolometric and hard X-ray luminosity functions (middle and right panels). At the faint end (\(L_{\text{bol}} \sim 10^{43.5} - 10^{44}\,\text{erg s}^{-1}\) and \(L_X \sim 10^{42.5} - 10^{43}\,\text{erg s}^{-1}\)), the PBH-seed model still stands above the \(1\sigma\) uncertainty bands of both the light- and heavy-seed scenarios by \(\sim 0.6 - 0.8\,\text{dex}\). At higher luminosities (\(L_{\text{bol}} \sim 10^{46}\,\text{erg s}^{-1}\) and \(L_X \sim 10^{44.5}\,\text{erg s}^{-1}\)), the shallower decline of the light-seed scenario places its median prediction above the heavy- and PBH-seed curves; however, because the model uncertainties widen towards the bright end, the light-seed excess remains broadly consistent within \(1\sigma\) with the PBH-seed predictions, and becomes only marginally significant (\(\gtrsim 1\sigma\)) relative to heavy seeds at higher luminosities.

At \(z = 9.5\) (bottom row), the qualitative trends remain similar to those at \(z = 8.5\), but the differences towards the massive and bright ends become more pronounced and statistically significant (\(>1\sigma\)). At the low-mass and faint ends the separation remains comparable to \(z = 8.5\), with PBH seeds exceeding light seeds by \(\sim 0.6\,\text{dex}\) at \(M_{\text{BH}} \sim 10^{6}\ \rm M_\odot\) and $L_{\text{bol}} \sim 10^{43.5} - 10^{44}\,\text{erg s}^{-1}$. For what concerns the high-mass and bright end, the steeper decline of the heavy- and PBH-seed models sharpens the contrast with the light-seed. Specifically, the shallower light-seed BHMF now emerges clearly above the \(1\sigma\) uncertainty bands of both the heavy- and PBH-seed models by \(M_{\text{BH}} \sim 10^{8.5}\,M_\odot\) (exceeding them by \(\gtrsim 1\,\text{dex}\), respectively), and similarly rises above both \(1\sigma\) envelopes in the luminosity functions for \(L_{\text{bol}} \gtrsim 10^{46}\,\text{erg s}^{-1}\).

We also compare our predictions across all three redshift bins with the recent JWST BH mass function measurements from \citet{Taylor2026}, which span \(7 < z < 9.5\). All three seeding scenarios provide predictions that are consistent with observed data points over the \(10^{6.5} \lesssim M_{\text{BH}}/ \rm M_\odot \lesssim 10^{8}\) range. However, this comparison must be interpreted with caution, as the \citet{Taylor2026} sample consists entirely of LRDs, whose virial BH mass estimates remain subject to significant systematic uncertainties.

Overall, our results indicate that distinguishing between BH seeding scenarios at \(7.5 \lesssim z \lesssim 9.5\) remains challenging, as the models overlap across much of the currently probed mass and luminosity ranges. Interestingly, however, we find a clear difference in the overall slopes of the predicted distributions, with light seeds producing shallower declines towards the massive and bright ends than heavy and PBH seeds. As a result, while the faint end of the luminosity functions helps distinguish PBH seeds from both light and heavy seeds, the massive end of the BHMF and the bright end of the luminosity functions may distinguish light seeds from heavy and PBH seeds at \(z \gtrsim 8.5\). Pinning down the global slope of these distributions across both regimes will therefore be crucial: combining deep, small-field-of-view observations (such as JWST and future facilities like AXIS) to probe the faint population with shallower, wide-area surveys (such as Euclid, and the Nancy Grace Roman Space Telescope) to capture rare, bright, and massive systems will be key to tightening constraints on early BH seeding.

Although the X-ray LF provides limited independent leverage on the seeding prescription over much of the range considered, the consistency of all three models with the available X-ray constraints at \(z\sim6\) provides an initial empirical anchor. As larger, independent samples at \(z\sim6\) become available, we can use them to recalibrate our framework against the observed BH mass and luminosity functions and update our forecasts for high-redshift X-ray source counts, with the spread across seeding scenarios providing a model-dependent range of predictions.

\section{Limitations and future prospects}\label{sec:discussion}

In this section, we discuss the main limitations of our model and outline promising directions for future improvements. 
\begin{itemize}
\item Observational sample: Our MCMC inference relies on a sample of $\sim 40$ high-$z$ sources that is inherently subject to flux-limited selection biases, potentially skewing the calibration towards the most massive and actively accreting BHs rather than the bulk underlying population. Furthermore, the physical interpretation and inferred properties of JWST-selected LRDs remain actively debated. To test the sensitivity of our results to these systematics, we examined all 12 LRDs in our sample and repeated the MCMC analysis for the four sources requiring revisions beyond the quoted observational uncertainties (UNCOVER-13821, UNCOVER-41225, UNCOVER-20466, and CEERS-7902), updating both $L_{\rm bol}$ \citep[following][]{Greene2026} and the corresponding virial $M_{\rm BH}$ at fixed line width, and additionally lowering $M_{\rm BH}$ by $1\,\mathrm{dex}$ for CEERS-7902 to account for potential electron-scattering broadening. The resulting $z=6$ scaling relations remain within the $1\sigma$ intrinsic scatter of the fiducial fits, with slopes and intrinsic scatters changing by at most $\sim 0.1$ and $\sim 0.2\,\mathrm{dex}$, respectively. While our scaling relations are thus robust against source-specific revisions, a systematic downward shift across the entire LRD population could still alter the observed $z=6$ BH mass function and, consequently, the normalisation of our predicted mass and luminosity functions. Moreover, we note that the observed $z \sim 6$ BH mass function, to which we anchor our predictions, is close to, or even above, local ($z \sim 0$) total BH mass function estimates, at least below $\sim 10^7\,\mathrm{M_{\odot}}$ \citep[e.g.,][]{Shankar2009,Burke2025}. As mentioned above, this outcome is partly expected as our models are tuned to specifically reproduce the statistics of the high-mass BHs at $z\sim 6$ \citep{Pacucci2023}. Taking both local and high-$z$ data at face value, this comparison would unphysically imply negligible BH growth below $z = 6$ in this low-mass regime \citep[see][for further details]{Roberts2026}. However, it is possible that measurements in the local Universe are biased low, and/or that high-$z$ estimates are biased high \citep{Li2025,Ziparo2026}. Further observations of BHs in this low-mass regime across cosmic time are therefore crucial to resolve this apparent tension and clarify their growth history. Since all seed models are anchored to the same observational constraints, our conclusions regarding their relative differences are expected to remain comparatively robust. Finally, direct hard X-ray detections are available only for the 16 bright quasars at $6 \lesssim z \lesssim 7.5$, leaving the accretion properties of fainter $z > 6$ JWST AGNs unconstrained in the X-ray band beyond upper limits. Consequently, our model predictions will need to be continuously updated as larger and deeper multi-wavelength datasets become available in this rapidly evolving field.
\item DM simulations: The Shin-Uchuu currently offers one of the best compromises between mass resolution and cosmological volume for tracking high-redshift AGN hosts. However, its finite box size limits the most massive haloes probed by our model to \(\log(M_{\text{halo}}/\rm M_\odot) \simeq 12.4\) at \(z = 6\), and its mass resolution (\(\sim 10^7\ \rm M_\odot\)) and initial snapshot (\(z = 20\)) do not resolve the earliest Pop III minihaloes (\(\sim 10^6\ \rm M_\odot\) at \(z > 20\)), requiring effective seeding prescriptions at the resolution limit. We include all merger trees above \(10^{12}\ \rm M_\odot\) to ensure completeness at the massive end, although the absence of rarer, more massive haloes means that the Bayesian evidence for the most luminous quasars can saturate at our upper halo-mass boundary (see App. \ref{Appendix:scaling_relation_z_gt_6}). Conversely, for \(10^{11} < M_h/\rm M_\odot < 10^{12}\), we randomly select 100 out of \(\sim 8000\) trees and thus sample this regime only partially. In future work, our framework can be updated using next-generation simulations with larger volumes at comparable resolution, or by grafting merger trees across nested multi-resolution simulation suites \citep[e.g., ][]{Yung2024} to simultaneously resolve early low-mass seed haloes and rare, massive quasar hosts.
\item Seeds: Resolving the microphysics of seed formation from first principles across cosmological volumes remains computationally prohibitive. Thus, as is standard in semi-numerical and cosmological modelling, each of our three seeding channels relies on a single benchmark prescription that does not encompass the full theoretical uncertainty of early BH formation. For light seeds, we assume a fixed mass of $M_{\rm seed}=10^2 \ \mathrm{M}_\odot$, whereas the initial mass function (IMF) of Population III (Pop III) stars remains poorly constrained \citep{Hirano2014,Klessen2023}; if the Pop III IMF favours more massive remnants, less efficient accretion would be needed to reproduce the observed high-redshift BH population. Future gravitational-wave observatories, such as LISA and the Einstein Telescope (ET), will provide crucial constraints on this regime and on the conditions governing early BH formation and growth \citep{Bhatt2026}. Similarly, our heavy-seed and PBH-seed models adopt specific fiducial prescriptions, whereas predicted BH abundances are sensitive to halo-mass thresholds and environmental conditions for direct collapse \citep{Dijkstra2008,DeGraf2020,Ricarte2018}, as well as to the underlying primordial mass function, abundance, and dynamical evolution of PBHs \citep{Ziparo2025}. More generally, at fixed observed BH mass, a more massive initial seed reduces the required growth and favours lower inferred accretion rates, making our predicted mass and luminosity functions conditional on the adopted seed-mass distributions. Finally, multiple seeding channels---potentially including intermediate-mass BHs formed via runaway mergers in dense star clusters \citep[e.g.,][]{Portegies_Zwart2004,Rizzuto2021}---likely coexist in the Universe \citep{volonteri2021}. Incorporating mixed-seeding populations with physically motivated occupation fractions represents a natural future extension of this framework.
\item Accretion and mergers: Our growth model relies on simplified prescriptions that neglect several coupled physical processes. First, it does not capture short-lived, extreme super-Eddington episodes seen in zoom-in simulations \citep{Sassano2023, Zana2026}, nor self-consistent BH spin evolution driven by accretion and mergers, which regulates the radiative efficiency \citep{volonteri2005, berti2008, Madau2014, tagawa2020}. Second, BH coalescences adopt a redshift-independent dynamical-friction delay \citep{Volonteri2020}, whereas shorter timescales---potentially favoured in compact high-redshift galaxies \citep{Williams2023, Herrera-Camus2026}---would enhance the merger contribution to BH growth \citep{Cacere-Burgos2026, Singh2026}, alongside omitted merger-triggered accretion bursts \citep{Capelo2015, Prole2024, Schechter2025}. Similarly, while our stochastic accretion prescription phenomenologically mimics alternating high- and low-accretion phases, it does so randomly rather than through self-consistent AGN feedback, which physically regulates gas inflows and suppresses host star formation, potentially shifting the $M_{\rm BH}$--$M_{\star}$ relation \citep{Schaye2010, Weinberger2017, Massonneau2023, Scharre2024}. Finally, standard X-ray bolometric corrections \citep{Shen2020} may not fully capture the intrinsic X-ray weakness produced by efficiently cooled coronae in super-Eddington AGNs and LRDs \citep{Tortosa2026LRD, Tortosa2026QSO}, potentially affecting the inferred accretion histories of X-ray-weak sources. Incorporating spin evolution, merger-driven accretion, and self-consistent feedback represents an important avenue for future refinements.
\item Seed occupation and active BH fractions ($f_{\rm seed}$ and $f_{\rm active}$): The fraction of seeded haloes remains uncertain \citep{Miller2015,Tremmel2024,Burke2025} and, when comparing with observations, is largely degenerate with the active BH fraction correction. We adopt $f_{\rm seed}=1$, assigning seeds to all eligible haloes. This represents an optimistic upper limit on the initial seeding efficiency, particularly for heavy-seed scenarios where direct collapse requires specific metal-poor, Lyman--Werner-irradiated environments \citep{Lodato2006,Dijkstra2008,Habouzit2016}. Reducing $f_{\rm seed}$ at fixed $f_{\rm active}$ would lower the predicted BH mass and luminosity functions as well as the merger rate \citep{DeGraf2020}. In practice, because $f_{\rm active}$ is empirically calibrated against the observed $z=6$ BH mass function, it absorbs uncertainties in the true occupation fraction, selection biases, and adopted scaling relations, and should not be interpreted as a purely physical accretion duty cycle. Combined with $f_{\rm seed}=1$ and the large scatter of relations calibrated on bright sources, our baseline curves thus represent strict upper limits for a given seeding model. Finally, extending our predictions to $z>6$ assumes a redshift-independent $f_{\rm active}$, as current high-$z$ data are too heterogeneous to constrain its evolution; future deep spectroscopic surveys will be key to breaking the degeneracy between $f_{\rm seed}$, $f_{\rm active}$, and their cosmic evolution.
\end{itemize}

\section{Conclusions}\label{sec:summary}

The main goal of this work is to identify observational signatures that can distinguish among three BH seeding scenarios: light seeds, heavy seeds, and PBH seeds. To this end, we developed a semi-numerical model of high-redshift BH evolution based on \(N\)-body merger trees from the Shin-Uchuu simulation. Using MCMC, we reconstructed for each seeding scenario the growth histories of $\sim$40 high-redshift (\(6 \lesssim z \lesssim 10.6\)) sources: 16 quasars with hard X-ray detections and 23 JWST-detected AGN, including Little Red Dots. This allows us to investigate how different initial seed populations affect subsequent BH growth, the redshift evolution of BH–halo scaling relations, and the predicted BH mass and luminosity functions. The main conclusions of our analysis are:

\begin{enumerate}

\item BH growth histories: Light seeds require substantially more efficient accretion—sustaining higher Eddington ratios—to reach the observed BH masses at \(6 \lesssim z \lesssim 10\), growing by up to four orders of magnitude between \(z = 20\) and \(z = 15\). In contrast, PBH seeds grow by approximately one order of magnitude over the same interval, as their initial masses are already closer to those of the observed BHs. Although PBH seeds are first introduced at \(z = 20\), their evolutionary tracks rapidly converge towards those of heavy seeds, which are first introduced at \(z = 16\), resulting in similar growth histories at \(z < 15\).

\item Scaling relations: The three seeding scenarios, by construction, predict nearly degenerate \(M_{\mathrm{B}H}\)–\(M_{h}\), \(L_{\mathrm{b}ol}\)–\(M_{h}\), \(L_{X}\)–\(M_{h}\), and \(\lambda _{\mathrm{E}dd}\)–\(M_{h}\) scaling relations at \(z \simeq 6 - 7\). At higher redshifts, however, their intrinsic scatter becomes increasingly sensitive to the seeding prescription: the light-seed model predicts a substantially larger scatter than the heavy- and PBH-seed scenarios. This can be seen already at \(z \gtrsim 7\) in the \(M_{\mathrm{B}H}\)–\(M_{h}\) relation and at \(z \gtrsim 8\) in \(L_{\mathrm{b}ol}\)–\(M_{h}\) and \(L_{X}\)–\(M_{h}\), and it is due to the stronger sensitivity of low-mass seeds to stochastic accretion histories. Differences in intrinsic scatter between the heavy- and PBH-seed models also become statistically significant at \(z \gtrsim 9\) in the \(M_{\mathrm{B}H}\)–\(M_{h}\) relation. Through the halo–stellar mass connection, this enhanced dispersion naturally propagates into the \(M_{\mathrm{B}H}\)–\(M_{\star }\) plane. This aligns with recent selection-aware JWST analyses finding an increased intrinsic scatter at high redshift \citep{Li2025,Ziparo2026}, as well as with models showing that episodic super-Eddington accretion drives BHs into the overmassive regime above the local scaling relation \citep{Trinca2026}. Overall, these results suggest that the intrinsic scatter of high-redshift scaling relations provides a promising diagnostic of early BH seeding and growth.
\item BH mass functions: At \(z = 7.5\), all three seeding models predict BH mass functions that are consistent within their \(1\sigma\) uncertainty bands across the entire mass range. At \(z \gtrsim 8.5\), differences emerge at both ends of the distribution due to their distinct overall slopes, while intermediate masses (\(10^{6.5} \lesssim M_{\text{BH}}/\rm M_\odot \lesssim 10^8\)) remain degenerate within \(1\sigma\). At the low-mass end (\(M_{\text{BH}} \sim 10^6\ \rm M_\odot\)), the PBH-seed model predicts the highest number densities, exceeding the light-seed scenario by \(\sim 0.5 - 0.6\,\text{dex}\) at \(z = 8.5 - 9.5\). Conversely, at the high-mass end (\(M_{\text{BH}} \gtrsim 10^{8.5}\ \rm M_\odot\)), the shallower light-seed BHMF dominates, rising above the other scenarios by \(\sim 1\,\text{dex}\) at \(z = 8.5\) (\(>1\sigma\) at larger masses) and exceeding both \(1\sigma\) envelopes by \(\gtrsim 1\,\text{dex}\) already at \(M_{\text{BH}} \sim 10^{8.5}\ \rm M_\odot\) by \(z = 9.5\). By contrast, the heavy-seed model exhibits the steepest high-mass decline, yielding the lowest number densities in this regime.
\item Luminosity functions: The bolometric and hard X-ray luminosity functions provide complementary diagnostics that separate the seeding models across different luminosity regimes. At the faint end (\(L_{\rm bol} \sim 10^{43.5} - 10^{44}\,\mathrm{erg\,s^{-1}}\) and \(L_X \sim 10^{42.5} - 10^{43}\,\mathrm{erg\,s^{-1}}\)), the PBH-seed model predicts the highest number densities across all three redshift bins, standing above the \(1\sigma\) uncertainty bands of both the light- and heavy-seed scenarios by \(\sim 0.5 - 0.8\,\mathrm{dex}\). Conversely, at the bright end (\(L_{\rm bol} \gtrsim 10^{46}\,\mathrm{erg\,s^{-1}}\) and \(L_X \gtrsim 10^{44.5}\,\mathrm{erg\,s^{-1}}\)), all three models remain consistent within \(1\sigma\) at \(z = 7.5\), while the shallower decline of the light-seed scenario gradually drives it above the other models at higher redshifts. By \(z = 9.5\), the light-seed luminosity functions emerge clearly above both the heavy- and PBH-seed \(1\sigma\) envelopes at \(L_{\rm bol} \gtrsim 10^{46}\,\mathrm{erg\,s^{-1}}\) and \(L_X \gtrsim 10^{44.5}\,\mathrm{erg\,s^{-1}}\), whereas heavy seeds again yield the lowest bright-end abundances.
\end{enumerate}
These discriminating signatures are conditional on the adopted benchmark prescriptions (see Sec. \ref{sec:discussion}). Overall, while distinguishing among BH seeding scenarios at \(z > 7\) remains challenging, our results highlight the diagnostic power of measuring the global slopes of the high-redshift BH mass and luminosity functions across different regimes. Whether the differences predicted here can be detected will depend on survey-specific flux limits, sky coverage, selection functions, and redshift completeness, which are not modelled in this work. A companion study in preparation will account for these effects to forecast AGN number counts for each of the three seeding scenarios, thereby providing a scenario-dependent range on the expected detections, while gravitational-wave signals from these populations will be explored separately.

Future facilities will significantly expand the census of high-\(z\) AGNs to make this possible: combining deep, small-field-of-view observations (such as JWST and future X-ray missions like Athena) to probe the faint population with shallower, wide-area surveys (such as the Vera C. Rubin Observatory, Euclid, and the Nancy Grace Roman Space Telescope) to capture rare, bright, and massive systems will be key to tightening constraints on early BH seeding. In parallel, gravitational-wave observatories such as LISA and the Einstein Telescope will provide complementary constraints on early BH formation and growth through merger detections \citep[e.g.][]{Dayal2019,Boco2020, Valiante2021, Trinca2022,Bhatt2026,Davari2026}.

\begin{acknowledgements} 
We gratefully acknowledge the computational resources of the Center for High Performance Computing (CHPC) at SNS.
The numerical calculations reported in this paper were partially performed using the EuroHPC Joint Undertaking (EuroHPC JU) supercomputer MareNostrum 5, hosted by the Barcelona Supercomputing Center (BSC).
We gratefully acknowledge BSC and the EuroHPC JU for providing access to these computing resources.
LB acknowledges support by the Deutsche Forschungsgemeinschaft (DFG, German Research Foundation) in the form of a Walter Benjamin position – Projektnummer 555003977.
LB acknowledges financial support from the German Excellence Strategy via the Heidelberg Cluster of Excellence (EXC 2181 - 390900948) STRUCTURES.
AL has been supported by the Istituto Nazionale di Fisica Nucleare (INFN) via the specific national initiative QGSKY. 
We acknowledge usage of the Python programming language \citep{python_van1995}, Astropy \citep{astropy2018}, Corner \citep{corner_foreman2016}, Matplotlib \citep{matplotlib_hunter2007}, Numba \citep{numba_lam2015}, Numpy \citep{numpy_harris2020}, pymultinest \citep{pymultinest_buchner2016}, Scipy \citep{scipy_virtanen2020}, and yt \citep{Turk2011}.  
\end{acknowledgements}

\bibliographystyle{aa_url}
\bibliography{biblio}

@ARTICLE{Pacucci2023,
       author = {{Pacucci}, Fabio and {Nguyen}, Bao and {Carniani}, Stefano and {Maiolino}, Roberto and {Fan}, Xiaohui},
        title = "{JWST CEERS and JADES Active Galaxies at z = 4-7 Violate the Local M $_{{\ensuremath{\bullet}}}$-M $_{{\ensuremath{\star}}}$ Relation at >3{\ensuremath{\sigma}}: Implications for Low-mass Black Holes and Seeding Models}",
      journal = {\apjl},
         year = 2023,
        month = nov,
       volume = {957},
       number = {1},
          eid = {L3},
        pages = {L3},
          doi = {10.3847/2041-8213/ad0158},
archivePrefix = {arXiv},
       eprint = {2308.12331},
 primaryClass = {astro-ph.GA},
       adsurl = {https://scixplorer.org/abs/2023ApJ...957L...3P}
}

@ARTICLE{Shankar2009,
       author = {{Shankar}, Francesco and {Weinberg}, David H. and {Miralda-Escud{\'e}}, Jordi},
        title = "{Self-Consistent Models of the AGN and Black Hole Populations: Duty Cycles, Accretion Rates, and the Mean Radiative Efficiency}",
      journal = {\apj},
         year = 2009,
        month = jan,
       volume = {690},
       number = {1},
        pages = {20-41},
          doi = {10.1088/0004-637X/690/1/20},
archivePrefix = {arXiv},
       eprint = {0710.4488},
 primaryClass = {astro-ph},
       adsurl = {https://scixplorer.org/abs/2009ApJ...690...20S}
}

@ARTICLE{Li2025,
       author = {{Li}, Junyao and {Silverman}, John D. and {Shen}, Yue and {Volonteri}, Marta and {Jahnke}, Knud and {Zhuang}, Ming-Yang and {Scoggins}, Matthew T. and {Ding}, Xuheng and {Harikane}, Yuichi and {Onoue}, Masafusa and et al.},
        title = "{Tip of the Iceberg: Overmassive Black Holes at 4 < z < 7 Found by JWST Are Not Inconsistent with the Local  Relation}",
      journal = {\apj},
         year = 2025,
        month = mar,
       volume = {981},
       number = {1},
          eid = {19},
        pages = {19},
          doi = {10.3847/1538-4357/ada603},
archivePrefix = {arXiv},
       eprint = {2403.00074},
 primaryClass = {astro-ph.GA},
       adsurl = {https://scixplorer.org/abs/2025ApJ...981...19L}
}

@ARTICLE{Gallerani2017,
       author = {{Gallerani}, S. and {Fan}, X. and {Maiolino}, R. and {Pacucci}, F.},
        title = "{Physical Properties of the First Quasars}",
      journal = {\pasa},
         year = 2017,
        month = may,
       volume = {34},
          eid = {e022},
        pages = {e022},
          doi = {10.1017/pasa.2017.14},
archivePrefix = {arXiv},
       eprint = {1702.06123},
 primaryClass = {astro-ph.GA},
       adsurl = {https://scixplorer.org/abs/2017PASA...34...22G}
}

@ARTICLE{Manti2017,
       author = {{Manti}, S. and {Gallerani}, S. and {Ferrara}, A. and {Greig}, B. and {Feruglio}, C.},
        title = "{Quasar UV luminosity function evolution up to z = 8}",
      journal = {\mnras},
         year = 2017,
        month = apr,
       volume = {466},
       number = {1},
        pages = {1160-1169},
          doi = {10.1093/mnras/stw3168},
archivePrefix = {arXiv},
       eprint = {1612.01544},
 primaryClass = {astro-ph.GA},
       adsurl = {https://scixplorer.org/abs/2017MNRAS.466.1160M}
}

@ARTICLE{davari2026,
author = {{Davari}, Nazanin and {Valiante}, Rosa and {Trinca}, Alessandro and {Schneider}, Raffaella and {Caleno}, Riccardo and {Colpi}, Monica and {Sedda}, Manuel Arca and {Bonetti}, Matteo and {Lupi}, Alessandro and {Decarli}, Roberto and et al.},
        title = "{Gravitational waves from cosmic dawn: Tracing cosmic black hole binaries with ET, LGWA, and LISA}",
      journal = {\aap},
         year = 2026,
        month = oct,
       volume = {714},
          eid = {A516},
        pages = {A516},
          doi = {10.1051/0004-6361/202660198},
archivePrefix = {arXiv},
       eprint = {2604.18173},
 primaryClass = {astro-ph.GA},
       adsurl = {https://scixplorer.org/abs/2026A&A...714A.516D}
}

@ARTICLE{dayal2026,
       author = {{Dayal}, Pratika},
        title = "{Light, heavy, primordial: exploring the diversity of black hole seeding and growth mechanisms in the JWST era}",
      journal = {arXiv e-prints},
         year = 2026,
        month = apr,
          eid = {arXiv:2604.20966},
        pages = {arXiv:2604.20966},
          doi = {10.48550/arXiv.2604.20966},
archivePrefix = {arXiv},
       eprint = {2604.20966},
 primaryClass = {astro-ph.GA},
       adsurl = {https://scixplorer.org/abs/2026arXiv260420966D}
}

@ARTICLE{Boco2020,
       author = {{Boco}, L. and {Lapi}, A. and {Danese}, L.},
        title = "{Growth of Supermassive Black Hole Seeds in ETG Star-forming Progenitors: Multiple Merging of Stellar Compact Remnants via Gaseous Dynamical Friction and Gravitational-wave Emission}",
      journal = {\apj},
         year = 2020,
        month = mar,
       volume = {891},
       number = {1},
          eid = {94},
        pages = {94},
          doi = {10.3847/1538-4357/ab7446},
archivePrefix = {arXiv},
       eprint = {2002.03645},
 primaryClass = {astro-ph.GA},
       adsurl = {https://scixplorer.org/abs/2020ApJ...891...94B}
}

@ARTICLE{Valiante2021,
       author = {{Valiante}, Rosa and {Colpi}, Monica and {Schneider}, Raffaella and {Mangiagli}, Alberto and {Bonetti}, Matteo and {Cerini}, Giulia and {Fairhurst}, Stephen and {Haardt}, Francesco and {Mills}, Cameron and {Sesana}, Alberto},
        title = "{Unveiling early black hole growth with multifrequency gravitational wave observations}",
      journal = {\mnras},
         year = 2021,
        month = jan,
       volume = {500},
       number = {3},
        pages = {4095-4109},
          doi = {10.1093/mnras/staa3395},
archivePrefix = {arXiv},
       eprint = {2010.15096},
 primaryClass = {astro-ph.GA},
       adsurl = {https://scixplorer.org/abs/2021MNRAS.500.4095V}
}

@ARTICLE{Trinca2026,
       author = {{Trinca}, Alessandro and {Valiante}, Rosa and {Schneider}, Raffaella and {Juod{\v{z}}balis}, Ignas and {Maiolino}, Roberto and {Graziani}, Luca and {Lupi}, Alessandro and {Natarajan}, Priyamvada and {Volonteri}, Marta and {Zana}, Tommaso},
        title = "{Episodic super-Eddington accretion as a clue to overmassive black holes in the early Universe}",
      journal = {\mnras},
         year = 2026,
        month = oct,
       volume = {552},
       number = {1},
          eid = {stag1608},
        pages = {stag1608},
          doi = {10.1093/mnras/stag1608},
archivePrefix = {arXiv},
       eprint = {2412.14248},
 primaryClass = {astro-ph.GA},
       adsurl = {https://scixplorer.org/abs/2026MNRAS.552g1608T}
}

@ARTICLE{Ziparo2026,
       author = {{Ziparo}, F. and {Carniani}, S. and {Gallerani}, S. and {Trefoloni}, B.},
        title = "{A selection-aware view of black hole-galaxy coevolution at high redshift}",
      journal = {\aap},
         year = 2026,
        month = oct,
       volume = {714},
          eid = {A290},
        pages = {A290},
          doi = {10.1051/0004-6361/202659574},
archivePrefix = {arXiv},
       eprint = {2603.04358},
 primaryClass = {astro-ph.GA},
       adsurl = {https://scixplorer.org/abs/2026A&A...714A.290Z}
}

@ARTICLE{Yung2024,
       author = {{Yung}, L.~Y. Aaron and {Somerville}, Rachel S. and {Nguyen}, Tri and {Behroozi}, Peter and {Modi}, Chirag and {Gardner}, Jonathan P.},
        title = "{Characterizing ultra-high-redshift dark matter halo demographics and assembly histories with the GUREFT simulations}",
      journal = {\mnras},
         year = 2024,
        month = jun,
       volume = {530},
       number = {4},
        pages = {4868-4886},
          doi = {10.1093/mnras/stae1188},
archivePrefix = {arXiv},
       eprint = {2309.14408},
 primaryClass = {astro-ph.CO},
       adsurl = {https://scixplorer.org/abs/2024MNRAS.530.4868Y}
}

@ARTICLE{Taylor2026,
       author = {{Taylor}, Anthony J. and {Finkelstein}, Steven L. and {Akins}, Hollis B. and {Kokorev}, Vasily and {Arrabal Haro}, Pablo and {Koudmani}, Sophie and {Casey}, Caitlin M. and {Dickinson}, Mark and {Jeon}, Junehyoung and {Brooks}, Madisyn and et al.},
        title = "{Little Red Dots with Broad H$β$ Lines Reveal the Black Hole Mass Function at 7<z<9.5}",
      journal = {arXiv e-prints},
         year = 2026,
        month = oct,
          eid = {arXiv:2610.37564},
        pages = {arXiv:2610.37564},
          doi = {10.48550/arXiv.2610.37564},
archivePrefix = {arXiv},
       eprint = {2610.37564},
 primaryClass = {astro-ph.GA},
       adsurl = {https://scixplorer.org/abs/2026arXiv261037564T}
}

@ARTICLE{Tortosa2026LRD,
       author = {{Tortosa}, A. and {Ricci}, C. and {Du}, P. and {Venturi}, G. and {Ho}, L.~C. and {Li}, R. and {Wang}, J.-M. and {Berton}, M.},
        title = "{The X-ray weakness of little red dots and JWST-selected AGN: Comparison with local AGN in different accretion regimes}",
      journal = {\aap},
         year = 2026,
        month = apr,
       volume = {708},
          eid = {A293},
        pages = {A293},
          doi = {10.1051/0004-6361/202557444},
archivePrefix = {arXiv},
       eprint = {2603.10162},
 primaryClass = {astro-ph.GA},
       adsurl = {https://ui.adsabs.harvard.edu/abs/2026A&A...708A.293T}
}

@ARTICLE{Tortosa2026QSO,
       author = {{Tortosa}, A. and {Zappacosta}, L. and {Piconcelli}, E. and {Saccheo}, I. and {Lanzuisi}, G. and {Bertola}, E. and {Vito}, F. and {Bischetti}, M. and {Brazzini}, M. and {Castellano}, M. and {Carniani}, S. and {Comastri}, A. and {Gallerani}, S. and {Gilli}, R. and {La Franca}, F. and {Madau}, P. and {Maiolino}, R. and {Miniutti}, G. and {Musiimenta}, B. and {Piscitelli}, C. and {Salvestrini}, F. and {Tombesi}, F. and {Tripodi}, R. and {Vignali}, C. and {Volonteri}, M. and {Bongiorno}, A. and {Borrelli}, L. and {Brusa}, M. and {Chilingaria}, I.~V. and {Civano}, F. and {Cristiani}, S. and {D'Odorico}, V. and {De Cicco}, D. and {Done}, C. and {Elvis}, M. and {Fan}, X. and {Feruglio}, C. and {Fiore}, F. and {Grazian}, A. and {Guainazzi}, M. and {Haardt}, F. and {Luminari}, A. and {Menci}, N. and {Middei}, R. and {Nicastro}, F. and {Paolillo}, M. and {Perna}, M. and {Puccetti}, S. and {Schneider}, R. and {Testa}, V. and {Valiante}, R. and {Vallini}, L. and {Vanzella}, E. and {Vietri}, G.},
        title = "{Widespread steep X-ray spectra of luminous $z=5.85-7.64$ quasars and their implications for future X-ray surveys}",
      journal = {arXiv e-prints},
         year = 2026,
        month = oct,
          eid = {arXiv:2610.10522},
        pages = {arXiv:2610.10522},
          doi = {10.48550/arXiv.2610.10522},
archivePrefix = {arXiv},
       eprint = {2610.10522},
 primaryClass = {astro-ph.HE},
       adsurl = {https://ui.adsabs.harvard.edu/abs/2026arXiv261010522T}
}

@ARTICLE{scholtz2026,
       author = {{Scholtz}, J. and {D'Eugenio}, F. and {Maiolino}, R. and {Brazzini}, M. and {{\"U}bler}, H. and {Ji}, X. and {Perna}, M. and {Sun}, F. and {Brocchi}, G. and {Carniani}, S. and {Cresci}, G. and {Ivey}, L.~R. and {Juod{\v{z}}balis}, I. and {Marconi}, A. and {Mazzolari}, G. and {Risaliti}, G. and {Trefoloni}, B.},
        title = "{Little Red and Blue Dots: simply stratified Broad Line Regions}",
      journal = {arXiv e-prints},
         year = 2026,
        month = mar,
          eid = {arXiv:2603.22277},
        pages = {arXiv:2603.22277},
          doi = {10.48550/arXiv.2603.22277},
archivePrefix = {arXiv},
       eprint = {2603.22277},
 primaryClass = {astro-ph.GA},
       adsurl = {https://ui.adsabs.harvard.edu/abs/2026arXiv260322277S}
}

@ARTICLE{Ni2022,
       author = {{Ni}, Yueying and {Di Matteo}, Tiziana and {Bird}, Simeon and {Croft}, Rupert and {Feng}, Yu and {Chen}, Nianyi and {Tremmel}, Michael and {DeGraf}, Colin and {Li}, Yin},
        title = "{The ASTRID simulation: the evolution of supermassive black holes}",
      journal = {\mnras},
         year = 2022,
        month = jun,
       volume = {513},
       number = {1},
        pages = {670-692},
          doi = {10.1093/mnras/stac351},
archivePrefix = {arXiv},
       eprint = {2110.14154},
 primaryClass = {astro-ph.GA},
       adsurl = {https://ui.adsabs.harvard.edu/abs/2022MNRAS.513..670N}
}

@ARTICLE{Zhu2022,
       author = {{Zhu}, Qirong and {Li}, Yuexing and {Li}, Yiting and {Maji}, Moupiya and {Yajima}, Hidenobu and {Schneider}, Raffaella and {Hernquist}, Lars},
        title = "{The formation of the first quasars: the black hole seeds, accretion, and feedback models}",
      journal = {\mnras},
         year = 2022,
        month = aug,
       volume = {514},
       number = {4},
        pages = {5583-5606},
          doi = {10.1093/mnras/stac1556},
archivePrefix = {arXiv},
       eprint = {2012.01458},
 primaryClass = {astro-ph.GA},
       adsurl = {https://ui.adsabs.harvard.edu/abs/2022MNRAS.514.5583Z}
}

@ARTICLE{Izquierdo2020,
       author = {{Izquierdo-Villalba}, David and {Bonoli}, Silvia and {Dotti}, Massimo and {Sesana}, Alberto and {Rosas-Guevara}, Yetli and {Spinoso}, Daniele},
        title = "{From galactic nuclei to the halo outskirts: tracing supermassive black holes across cosmic history and environments}",
      journal = {\mnras},
         year = 2020,
        month = jul,
       volume = {495},
       number = {4},
        pages = {4681-4706},
          doi = {10.1093/mnras/staa1399},
archivePrefix = {arXiv},
       eprint = {2001.10548},
 primaryClass = {astro-ph.GA},
       adsurl = {https://ui.adsabs.harvard.edu/abs/2020MNRAS.495.4681I}
}

@ARTICLE{park2021,
       author = {{Park}, Jongwon and {Ricotti}, Massimo and {Sugimura}, Kazuyuki},
        title = "{Population III star formation in an X-ray background - I. Critical halo mass of formation and total mass in stars}",
      journal = {\mnras},
         year = 2021,
        month = dec,
       volume = {508},
       number = {4},
        pages = {6176-6192},
          doi = {10.1093/mnras/stab2999},
archivePrefix = {arXiv},
       eprint = {2107.07883},
 primaryClass = {astro-ph.GA},
       adsurl = {https://ui.adsabs.harvard.edu/abs/2021MNRAS.508.6176P}
}

@ARTICLE{Ananna2024,
       author = {{Ananna}, Tonima Tasnim and {Bogd{\'a}n}, {\'A}kos and {Kov{\'a}cs}, Orsolya E. and {Natarajan}, Priyamvada and {Hickox}, Ryan C.},
        title = "{X-Ray View of Little Red Dots: Do They Host Supermassive Black Holes?}",
      journal = {\apjl},
         year = 2024,
        month = jul,
       volume = {969},
       number = {1},
          eid = {L18},
        pages = {L18},
          doi = {10.3847/2041-8213/ad5669},
archivePrefix = {arXiv},
       eprint = {2404.19010},
 primaryClass = {astro-ph.GA},
       adsurl = {https://ui.adsabs.harvard.edu/abs/2024ApJ...969L..18A}
}

@ARTICLE{pizzati2025,
       author = {{Pizzati}, Elia and {Hennawi}, Joseph F. and {Schaye}, Joop and {Eilers}, Anna-Christina and {Huang}, Jiamu and {Schindler}, Jan-Torge and {Wang}, Feige},
        title = "{'Little red dots' cannot reside in the same dark matter haloes as comparably luminous unobscured quasars}",
      journal = {\mnras},
         year = 2025,
        month = jun,
       volume = {539},
       number = {4},
        pages = {2910-2925},
          doi = {10.1093/mnras/staf660},
archivePrefix = {arXiv},
       eprint = {2409.18208},
 primaryClass = {astro-ph.GA},
       adsurl = {https://ui.adsabs.harvard.edu/abs/2025MNRAS.539.2910P}
}

@ARTICLE{Fan2023,
       author = {{Fan}, Xiaohui and {Ba{\~n}ados}, Eduardo and {Simcoe}, Robert A.},
        title = "{Quasars and the Intergalactic Medium at Cosmic Dawn}",
      journal = {\araa},
         year = 2023,
        month = aug,
       volume = {61},
        pages = {373-426},
          doi = {10.1146/annurev-astro-052920-102455},
archivePrefix = {arXiv},
       eprint = {2212.06907},
 primaryClass = {astro-ph.GA},
       adsurl = {https://ui.adsabs.harvard.edu/abs/2023ARA&A..61..373F}
}

@ARTICLE{Greene2024,
       author = {{Greene}, Jenny E. and {Labbe}, Ivo and {Goulding}, Andy D. and {Furtak}, Lukas J. and {Chemerynska}, Iryna and {Kokorev}, Vasily and {Dayal}, Pratika and {Volonteri}, Marta and {Williams}, Christina C. and {Wang}, Bingjie and {Setton}, David J. and {Burgasser}, Adam J. and {Bezanson}, Rachel and {Atek}, Hakim and {Brammer}, Gabriel and {Cutler}, Sam E. and {Feldmann}, Robert and {Fujimoto}, Seiji and {Glazebrook}, Karl and {de Graaff}, Anna and {Khullar}, Gourav and {Leja}, Joel and {Marchesini}, Danilo and {Maseda}, Michael V. and {Matthee}, Jorryt and {Miller}, Tim B. and {Naidu}, Rohan P. and {Nanayakkara}, Themiya and {Oesch}, Pascal A. and {Pan}, Richard and {Papovich}, Casey and {Price}, Sedona H. and {van Dokkum}, Pieter and {Weaver}, John R. and {Whitaker}, Katherine E. and {Zitrin}, Adi},
        title = "{UNCOVER Spectroscopy Confirms the Surprising Ubiquity of Active Galactic Nuclei in Red Sources at z > 5}",
      journal = {\apj},
         year = 2024,
        month = mar,
       volume = {964},
       number = {1},
          eid = {39},
        pages = {39},
          doi = {10.3847/1538-4357/ad1e5f},
archivePrefix = {arXiv},
       eprint = {2309.05714},
 primaryClass = {astro-ph.GA},
       adsurl = {https://ui.adsabs.harvard.edu/abs/2024ApJ...964...39G}
}

@ARTICLE{Harikane2023,
       author = {{Harikane}, Yuichi and {Zhang}, Yechi and {Nakajima}, Kimihiko and {Ouchi}, Masami and {Isobe}, Yuki and {Ono}, Yoshiaki and {Hatano}, Shun and {Xu}, Yi and {Umeda}, Hiroya},
        title = "{A JWST/NIRSpec First Census of Broad-line AGNs at z = 4-7: Detection of 10 Faint AGNs with M $_{BH}$ {}10$^{6}$-{}10$^{8}$ M $_{{\ensuremath{\odot}}}$ and Their Host Galaxy Properties}",
      journal = {\apj},
         year = 2023,
        month = dec,
       volume = {959},
       number = {1},
          eid = {39},
        pages = {39},
          doi = {10.3847/1538-4357/ad029e},
archivePrefix = {arXiv},
       eprint = {2303.11946},
 primaryClass = {astro-ph.GA},
       adsurl = {https://ui.adsabs.harvard.edu/abs/2023ApJ...959...39H}
}

@ARTICLE{Maiolino2024b,
       author = {{Maiolino}, Roberto and {Scholtz}, Jan and {Curtis-Lake}, Emma and {Carniani}, Stefano and {Baker}, William and {de Graaff}, Anna and {Tacchella}, Sandro and {{\"U}bler}, Hannah and {D'Eugenio}, Francesco and {Witstok}, Joris and {Curti}, Mirko and {Arribas}, Santiago and {Bunker}, Andrew J. and {Charlot}, St{\'e}phane and {Chevallard}, Jacopo and {Eisenstein}, Daniel J. and {Egami}, Eiichi and {Ji}, Zhiyuan and {Jones}, Gareth C. and {Lyu}, Jianwei and {Rawle}, Tim and {Robertson}, Brant and {Rujopakarn}, Wiphu and {Perna}, Michele and {Sun}, Fengwu and {Venturi}, Giacomo and {Williams}, Christina C. and {Willott}, Chris},
        title = "{JADES: The diverse population of infant black holes at 4 < z < 11: Merging, tiny, poor, but mighty}",
      journal = {\aap},
         year = 2024,
        month = nov,
       volume = {691},
          eid = {A145},
        pages = {A145},
          doi = {10.1051/0004-6361/202347640},
archivePrefix = {arXiv},
       eprint = {2308.01230},
 primaryClass = {astro-ph.GA},
       adsurl = {https://ui.adsabs.harvard.edu/abs/2024A&A...691A.145M}
}

@ARTICLE{Kokorev2024,
       author = {{Kokorev}, Vasily and {Caputi}, Karina I. and {Greene}, Jenny E. and {Dayal}, Pratika and {Trebitsch}, Maxime and {Cutler}, Sam E. and {Fujimoto}, Seiji and {Labb{\'e}}, Ivo and {Miller}, Tim B. and {Iani}, Edoardo and {Navarro-Carrera}, Rafael and {Rinaldi}, Pierluigi},
        title = "{A Census of Photometrically Selected Little Red Dots at 4 < z < 9 in JWST Blank Fields}",
      journal = {\apj},
         year = 2024,
        month = jun,
       volume = {968},
       number = {1},
          eid = {38},
        pages = {38},
          doi = {10.3847/1538-4357/ad4265},
archivePrefix = {arXiv},
       eprint = {2401.09981},
 primaryClass = {astro-ph.GA},
       adsurl = {https://ui.adsabs.harvard.edu/abs/2024ApJ...968...38K}
}

@ARTICLE{Kocevski2023,
       author = {{Kocevski}, Dale D. and {Onoue}, Masafusa and {Inayoshi}, Kohei and {Trump}, Jonathan R. and {Arrabal Haro}, Pablo and {Grazian}, Andrea and {Dickinson}, Mark and {Finkelstein}, Steven L. and {Kartaltepe}, Jeyhan S. and {Hirschmann}, Michaela and {Aird}, James and {Holwerda}, Benne W. and {Fujimoto}, Seiji and {Juneau}, St{\'e}phanie and {Amor{\'\i}n}, Ricardo O. and {Backhaus}, Bren E. and {Bagley}, Micaela B. and {Barro}, Guillermo and {Bell}, Eric F. and {Bisigello}, Laura and {Calabr{\`o}}, Antonello and {Cleri}, Nikko J. and {Cooper}, M.~C. and {Ding}, Xuheng and {Grogin}, Norman A. and {Ho}, Luis C. and {Hutchison}, Taylor A. and {Inoue}, Akio K. and {Jiang}, Linhua and {Jones}, Brenda and {Koekemoer}, Anton M. and {Li}, Wenxiu and {Li}, Zhengrong and {McGrath}, Elizabeth J. and {Molina}, Juan and {Papovich}, Casey and {P{\'e}rez-Gonz{\'a}lez}, Pablo G. and {Pirzkal}, Nor and {Wilkins}, Stephen M. and {Yang}, Guang and {Yung}, L.~Y. Aaron},
        title = "{Hidden Little Monsters: Spectroscopic Identification of Low-mass, Broad-line AGNs at z > 5 with CEERS}",
      journal = {\apjl},
         year = 2023,
        month = sep,
       volume = {954},
       number = {1},
          eid = {L4},
        pages = {L4},
          doi = {10.3847/2041-8213/ace5a0},
archivePrefix = {arXiv},
       eprint = {2302.00012},
 primaryClass = {astro-ph.GA},
       adsurl = {https://ui.adsabs.harvard.edu/abs/2023ApJ...954L...4K}
}

@ARTICLE{Kocevski2025,
       author = {{Kocevski}, Dale D. and {Finkelstein}, Steven L. and {Barro}, Guillermo and {Taylor}, Anthony J. and {Calabr{\`o}}, Antonello and {Laloux}, Brivael and {Buchner}, Johannes and {Trump}, Jonathan R. and {Leung}, Gene C.~K. and {Yang}, Guang and {Dickinson}, Mark and {P{\'e}rez-Gonz{\'a}lez}, Pablo G. and {Pacucci}, Fabio and {Inayoshi}, Kohei and {Somerville}, Rachel S. and {McGrath}, Elizabeth J. and {Akins}, Hollis B. and {Bagley}, Micaela B. and {Bowler}, Rebecca A.~A. and {Bisigello}, Laura and {Carnall}, Adam and {Casey}, Caitlin M. and {Cheng}, Yingjie and {Cleri}, Nikko J. and {Costantin}, Luca and {Cullen}, Fergus and {Davis}, Kelcey and {Donnan}, Callum T. and {Dunlop}, James S. and {Ellis}, Richard S. and {Ferguson}, Henry C. and {Fujimoto}, Seiji and {Fontana}, Adriano and {Giavalisco}, Mauro and {Grazian}, Andrea and {Grogin}, Norman A. and {Hathi}, Nimish P. and {Hirschmann}, Michaela and {Huertas-Company}, Marc and {Holwerda}, Benne W. and {Illingworth}, Garth and {Juneau}, St{\'e}phanie and {Kartaltepe}, Jeyhan S. and {Koekemoer}, Anton M. and {Li}, Wenxiu and {Lucas}, Ray A. and {Magee}, Dan and {Mason}, Charlotte and {McLeod}, Derek J. and {McLure}, Ross J. and {Napolitano}, Lorenzo and {Papovich}, Casey and {Pirzkal}, Nor and {Rodighiero}, Giulia and {Santini}, Paola and {Wilkins}, Stephen M. and {Yung}, L.~Y. Aaron},
        title = "{The Rise of Faint, Red Active Galactic Nuclei at z > 4: A Sample of Little Red Dots in the JWST Extragalactic Legacy Fields}",
      journal = {\apj},
         year = 2025,
        month = jun,
       volume = {986},
       number = {2},
          eid = {126},
        pages = {126},
          doi = {10.3847/1538-4357/adbc7d},
       adsurl = {https://ui.adsabs.harvard.edu/abs/2025ApJ...986..126K}
}

@ARTICLE{Habouzit2021,
       author = {{Habouzit}, M{\'e}lanie and {Li}, Yuan and {Somerville}, Rachel S. and {Genel}, Shy and {Pillepich}, Annalisa and {Volonteri}, Marta and {Dav{\'e}}, Romeel and {Rosas-Guevara}, Yetli and {McAlpine}, Stuart and {Peirani}, S{\'e}bastien and {Hernquist}, Lars and {Angl{\'e}s-Alc{\'a}zar}, Daniel and {Reines}, Amy and {Bower}, Richard and {Dubois}, Yohan and {Nelson}, Dylan and {Pichon}, Christophe and {Vogelsberger}, Mark},
        title = "{Supermassive black holes in cosmological simulations I: M$_{BH}$ - M$_{{\ensuremath{\star}}}$ relation and black hole mass function}",
      journal = {\mnras},
         year = 2021,
        month = may,
       volume = {503},
       number = {2},
        pages = {1940-1975},
          doi = {10.1093/mnras/stab496},
archivePrefix = {arXiv},
       eprint = {2006.10094},
 primaryClass = {astro-ph.GA},
       adsurl = {https://ui.adsabs.harvard.edu/abs/2021MNRAS.503.1940H}
}

@ARTICLE{Bhatt2024,
       author = {{Bhatt}, Maulik and {Gallerani}, Simona and {Ferrara}, Andrea and {Mazzucchelli}, Chiara and {D'Odorico}, Valentina and {Valentini}, Milena and {Zana}, Tommaso and {Farina}, Emanuele Paolo and {Chakraborty}, Srija},
        title = "{Is GN-z11 powered by a super-Eddington massive black hole?}",
      journal = {\aap},
         year = 2024,
        month = jun,
       volume = {686},
          eid = {A141},
        pages = {A141},
          doi = {10.1051/0004-6361/202449321},
archivePrefix = {arXiv},
       eprint = {2401.13733},
 primaryClass = {astro-ph.GA},
       adsurl = {https://ui.adsabs.harvard.edu/abs/2024A&A...686A.141B}
}

@ARTICLE{Maiolino2024,
       author = {{Maiolino}, Roberto and {Scholtz}, Jan and {Witstok}, Joris and {Carniani}, Stefano and {D'Eugenio}, Francesco and {de Graaff}, Anna and {{\"U}bler}, Hannah and {Tacchella}, Sandro and {Curtis-Lake}, Emma and {Arribas}, Santiago and {Bunker}, Andrew and {Charlot}, St{\'e}phane and {Chevallard}, Jacopo and {Curti}, Mirko and {Looser}, Tobias J. and {Maseda}, Michael V. and {Rawle}, Timothy D. and {Rodr{\'\i}guez del Pino}, Bruno and {Willott}, Chris J. and {Egami}, Eiichi and {Eisenstein}, Daniel J. and {Hainline}, Kevin N. and {Robertson}, Brant and {Williams}, Christina C. and {Willmer}, Christopher N.~A. and {Baker}, William M. and {Boyett}, Kristan and {DeCoursey}, Christa and {Fabian}, Andrew C. and {Helton}, Jakob M. and {Ji}, Zhiyuan and {Jones}, Gareth C. and {Kumari}, Nimisha and {Laporte}, Nicolas and {Nelson}, Erica J. and {Perna}, Michele and {Sandles}, Lester and {Shivaei}, Irene and {Sun}, Fengwu},
        title = "{A small and vigorous black hole in the early Universe}",
      journal = {\nat},
         year = 2024,
        month = mar,
       volume = {627},
       number = {8002},
        pages = {59-63},
          doi = {10.1038/s41586-024-07052-5},
archivePrefix = {arXiv},
       eprint = {2305.12492},
 primaryClass = {astro-ph.GA},
       adsurl = {https://ui.adsabs.harvard.edu/abs/2024Natur.627...59M}
}

@ARTICLE{Banados2018,
       author = {{Ba{\~n}ados}, Eduardo and {Venemans}, Bram P. and {Mazzucchelli}, Chiara and {Farina}, Emanuele P. and {Walter}, Fabian and {Wang}, Feige and {Decarli}, Roberto and {Stern}, Daniel and {Fan}, Xiaohui and {Davies}, Frederick B. and {Hennawi}, Joseph F. and {Simcoe}, Robert A. and {Turner}, Monica L. and {Rix}, Hans-Walter and {Yang}, Jinyi and {Kelson}, Daniel D. and {Rudie}, Gwen C. and {Winters}, Jan Martin},
        title = "{An 800-million-solar-mass black hole in a significantly neutral Universe at a redshift of 7.5}",
      journal = {\nat},
         year = 2018,
        month = jan,
       volume = {553},
       number = {7689},
        pages = {473-476},
          doi = {10.1038/nature25180},
archivePrefix = {arXiv},
       eprint = {1712.01860},
 primaryClass = {astro-ph.GA},
       adsurl = {https://ui.adsabs.harvard.edu/abs/2018Natur.553..473B}
}

@ARTICLE{Farina2022,
       author = {{Farina}, Emanuele Paolo and {Schindler}, Jan-Torge and {Walter}, Fabian and {Ba{\~n}ados}, Eduardo and {Davies}, Frederick B. and {Decarli}, Roberto and {Eilers}, Anna-Christina and {Fan}, Xiaohui and {Hennawi}, Joseph F. and {Mazzucchelli}, Chiara and {Meyer}, Romain A. and {Trakhtenbrot}, Benny and {Volonteri}, Marta and {Wang}, Feige and {Worseck}, G{\'a}bor and {Yang}, Jinyi and {Gutcke}, Thales A. and {Venemans}, Bram P. and {Bosman}, Sarah E.~I. and {Costa}, Tiago and {De Rosa}, Gisella and {Drake}, Alyssa B. and {Onoue}, Masafusa},
        title = "{The X-shooter/ALMA Sample of Quasars in the Epoch of Reionization. II. Black Hole Masses, Eddington Ratios, and the Formation of the First Quasars}",
      journal = {\apj},
         year = 2022,
        month = dec,
       volume = {941},
       number = {2},
          eid = {106},
        pages = {106},
          doi = {10.3847/1538-4357/ac9626},
archivePrefix = {arXiv},
       eprint = {2207.05113},
 primaryClass = {astro-ph.GA},
       adsurl = {https://ui.adsabs.harvard.edu/abs/2022ApJ...941..106F}
}

@ARTICLE{Mazzucchelli2023,
       author = {{Mazzucchelli}, C. and {Bischetti}, M. and {D'Odorico}, V. and {Feruglio}, C. and {Schindler}, J. -T. and {Onoue}, M. and {Ba{\~n}ados}, E. and {Becker}, G.~D. and {Bian}, F. and {Carniani}, S. and {Decarli}, R. and {Eilers}, A. -C. and {Farina}, E.~P. and {Gallerani}, S. and {Lai}, S. and {Meyer}, R.~A. and {Rojas-Ruiz}, S. and {Satyavolu}, S. and {Venemans}, B.~P. and {Wang}, F. and {Yang}, J. and {Zhu}, Y.},
        title = "{XQR-30: Black hole masses and accretion rates of 42 z {\ensuremath{\gtrsim}} 6 quasars}",
      journal = {\aap},
         year = 2023,
        month = aug,
       volume = {676},
          eid = {A71},
        pages = {A71},
          doi = {10.1051/0004-6361/202346317},
archivePrefix = {arXiv},
       eprint = {2306.16474},
 primaryClass = {astro-ph.GA},
       adsurl = {https://ui.adsabs.harvard.edu/abs/2023A&A...676A..71M}
}

@ARTICLE{Taylor2025a,
       author = {{Taylor}, Anthony J. and {Finkelstein}, Steven L. and {Kocevski}, Dale D. and {Jeon}, Junehyoung and {Bromm}, Volker and {Amor{\'\i}n}, Ricardo O. and {Arrabal Haro}, Pablo and {Backhaus}, Bren E. and {Bagley}, Micaela B. and {Banados}, Eduardo and {Bhatawdekar}, Rachana and {Brooks}, Madisyn and {Calabr{\`o}}, Antonello and {Ch{\'a}vez Ortiz}, {\'O}scar A. and {Cheng}, Yingjie and {Cleri}, Nikko J. and {Cole}, Justin W. and {Davis}, Kelcey and {Dickinson}, Mark and {Donnan}, Callum and {Dunlop}, James S. and {Ellis}, Richard S. and {Fern{\'a}ndez}, Vital and {Fontana}, Adriano and {Fujimoto}, Seiji and {Giavalisco}, Mauro and {Grazian}, Andrea and {Guo}, Jingsong and {Hathi}, Nimish P. and {Holwerda}, Benne W. and {Hirschmann}, Michaela and {Inayoshi}, Kohei and {Kartaltepe}, Jeyhan S. and {Khusanova}, Yana and {Koekemoer}, Anton M. and {Kokorev}, Vasily and {Larson}, Rebecca L. and {Leung}, Gene C.~K. and {Lucas}, Ray A. and {McLeod}, Derek J. and {Napolitano}, Lorenzo and {Onoue}, Masafusa and {Pacucci}, Fabio and {Papovich}, Casey and {P{\'e}rez-Gonz{\'a}lez}, Pablo G. and {Pirzkal}, Nor and {Somerville}, Rachel S. and {Trump}, Jonathan R. and {Wilkins}, Stephen M. and {Yung}, L.~Y. Aaron and {Zhang}, Haowen},
        title = "{Broad-line AGNs at 3.5 < z < 6: The Black Hole Mass Function and a Connection with Little Red Dots}",
      journal = {\apj},
         year = 2025,
        month = jun,
       volume = {986},
       number = {2},
          eid = {165},
        pages = {165},
          doi = {10.3847/1538-4357/add15b},
archivePrefix = {arXiv},
       eprint = {2409.06772},
 primaryClass = {astro-ph.GA},
       adsurl = {https://ui.adsabs.harvard.edu/abs/2025ApJ...986..165T}
}

@ARTICLE{Adamo2025,
       author = {{Adamo}, Angela and {Atek}, Hakim and {Bagley}, Micaela B. and {Ba{\~n}ados}, Eduardo and {Barrow}, Kirk S.~S. and {Berg}, Danielle A. and {Bezanson}, Rachel and {Brada{\v{c}}}, Maru{\v{s}}a and {Brammer}, Gabriel and {Carnall}, Adam C. and {Chisholm}, John and {Coe}, Dan and {Dayal}, Pratika and {Eisenstein}, Daniel J. and {Eldridge}, Jan J. and {Ferrara}, Andrea and {Fujimoto}, Seiji and {Graaff}, Anna de and {Habouzit}, Melanie and {Hutchison}, Taylor A. and {Kartaltepe}, Jeyhan S. and {Kassin}, Susan A. and {Kriek}, Mariska and {Labb{\'e}}, Ivo and {Maiolino}, Roberto and {Marques-Chaves}, Rui and {Maseda}, Michael V. and {Mason}, Charlotte and {Matthee}, Jorryt and {McQuinn}, Kristen B.~W. and {Meynet}, Georges and {Naidu}, Rohan P. and {Oesch}, Pascal A. and {Pentericci}, Laura and {P{\'e}rez-Gonz{\'a}lez}, Pablo G. and {Rigby}, Jane R. and {Roberts-Borsani}, Guido and {Schaerer}, Daniel and {Shapley}, Alice E. and {Stark}, Daniel P. and {Stiavelli}, Massimo and {Strom}, Allison L. and {Vanzella}, Eros and {Wang}, Feige and {Wilkins}, Stephen M. and {Williams}, Christina C. and {Willott}, Chris J. and {Wylezalek}, Dominika and {Nota}, Antonella},
        title = "{The first billion years according to JWST}",
      journal = {Nature Astronomy},
         year = 2025,
        month = aug,
       volume = {9},
        pages = {1134-1147},
          doi = {10.1038/s41550-025-02624-5},
archivePrefix = {arXiv},
       eprint = {2405.21054},
 primaryClass = {astro-ph.GA},
       adsurl = {https://ui.adsabs.harvard.edu/abs/2025NatAs...9.1134A}
}

@ARTICLE{Tripodi2025,
       author = {{Tripodi}, Roberta and {Martis}, Nicholas and {Markov}, Vladan and {Brada{\v{c}}}, Maru{\v{s}}a and {Di Mascia}, Fabio and {Cammelli}, Vieri and {D'Eugenio}, Francesco and {Willott}, Chris and {Curti}, Mirko and {Bhatt}, Maulik and {Gallerani}, Simona and {Rihtar{\v{s}}i{\v{c}}}, Gregor and {Singh}, Jasbir and {Gaspar}, Gaia and {Harshan}, Anishya and {Jude{\v{z}}}, Jon and {Merida}, Rosa M. and {Desprez}, Guillaume and {Sawicki}, Marcin and {Goovaerts}, Ilias and {Muzzin}, Adam and {Noirot}, Ga{\"e}l and {Sarrouh}, Ghassan T.~E. and {Abraham}, Roberto and {Asada}, Yoshihisa and {Brammer}, Gabriel and {Estrada-Carpenter}, Vicente and {Felicioni}, Giordano and {Fujimoto}, Seiji and {Iyer}, Kartheik and {Mowla}, Lamiya and {Strait}, Victoria},
        title = "{Extreme properties of a compact and massive accreting black hole host in the first 500 Myr}",
      journal = {Nature Communications},
         year = 2025,
        month = nov,
       volume = {16},
       number = {1},
          eid = {9830},
        pages = {9830},
          doi = {10.1038/s41467-025-65070-x},
archivePrefix = {arXiv},
       eprint = {2412.04983},
 primaryClass = {astro-ph.GA},
       adsurl = {https://ui.adsabs.harvard.edu/abs/2025NatCo..16.9830T}
}

@ARTICLE{Ishiyama2021,
       author = {{Ishiyama}, Tomoaki and {Prada}, Francisco and {Klypin}, Anatoly A. and {Sinha}, Manodeep and {Metcalf}, R. Benton and {Jullo}, Eric and {Altieri}, Bruno and {Cora}, Sof{\'\i}a A. and {Croton}, Darren and {de la Torre}, Sylvain and {Mill{\'a}n-Calero}, David E. and {Oogi}, Taira and {Ruedas}, Jos{\'e} and {Vega-Mart{\'\i}nez}, Cristian A.},
        title = "{The Uchuu simulations: Data Release 1 and dark matter halo concentrations}",
      journal = {\mnras},
         year = 2021,
        month = sep,
       volume = {506},
       number = {3},
        pages = {4210-4231},
          doi = {10.1093/mnras/stab1755},
archivePrefix = {arXiv},
       eprint = {2007.14720},
 primaryClass = {astro-ph.CO},
       adsurl = {https://ui.adsabs.harvard.edu/abs/2021MNRAS.506.4210I}
}

@ARTICLE{Ferrara2014,
       author = {{Ferrara}, A. and {Salvadori}, S. and {Yue}, B. and {Schleicher}, D.},
        title = "{Initial mass function of intermediate-mass black hole seeds}",
      journal = {\mnras},
         year = 2014,
        month = sep,
       volume = {443},
       number = {3},
        pages = {2410-2425},
          doi = {10.1093/mnras/stu1280},
archivePrefix = {arXiv},
       eprint = {1406.6685},
 primaryClass = {astro-ph.GA},
       adsurl = {https://ui.adsabs.harvard.edu/abs/2014MNRAS.443.2410F}
}

@ARTICLE{Taylor2025,
       author = {{Taylor}, Anthony J. and {Kokorev}, Vasily and {Kocevski}, Dale D. and {Akins}, Hollis B. and {Cullen}, Fergus and {Dickinson}, Mark and {Finkelstein}, Steven L. and {Arrabal Haro}, Pablo and {Bromm}, Volker and {Giavalisco}, Mauro and {Inayoshi}, Kohei and {Juneau}, St{\'e}phanie and {Leung}, Gene C.~K. and {P{\'e}rez-Gonz{\'a}lez}, Pablo G. and {Somerville}, Rachel S. and {Trump}, Jonathan R. and {Amor{\'\i}n}, Ricardo O. and {Barro}, Guillermo and {Burgarella}, Denis and {Brooks}, Madisyn and {Carnall}, Adam C. and {Casey}, Caitlin M. and {Cheng}, Yingjie and {Chisholm}, John and {Chworowsky}, Katherine and {Davis}, Kelcey and {Donnan}, Callum T. and {Dunlop}, James S. and {Ellis}, Richard S. and {Fern{\'a}ndez}, Vital and {Fujimoto}, Seiji and {Grogin}, Norman A. and {Gupta}, Ansh R. and {Hathi}, Nimish P. and {Jung}, Intae and {Hirschmann}, Michaela and {Kartaltepe}, Jeyhan S. and {Koekemoer}, Anton M. and {Larson}, Rebecca L. and {Leung}, Ho-Hin and {Llerena}, Mario and {Lucas}, Ray A. and {McLeod}, Derek J. and {McLure}, Ross and {Napolitano}, Lorenzo and {Papovich}, Casey and {Stanton}, Thomas M. and {Tripodi}, Roberta and {Wang}, Xin and {Wilkins}, Stephen M. and {Yung}, L.~Y. Aaron and {Zavala}, Jorge A.},
        title = "{CAPERS-LRD-z9: A Gas-enshrouded Little Red Dot Hosting a Broad-line Active Galactic Nucleus at z = 9.288}",
      journal = {\apjl},
         year = 2025,
        month = aug,
       volume = {989},
       number = {1},
          eid = {L7},
        pages = {L7},
          doi = {10.3847/2041-8213/ade789},
archivePrefix = {arXiv},
       eprint = {2505.04609},
 primaryClass = {astro-ph.GA},
       adsurl = {https://ui.adsabs.harvard.edu/abs/2025ApJ...989L...7T}
}

@ARTICLE{Larson2023,
       author = {{Larson}, Rebecca L. and {Finkelstein}, Steven L. and {Kocevski}, Dale D. and {Hutchison}, Taylor A. and {Trump}, Jonathan R. and {Arrabal Haro}, Pablo and {Bromm}, Volker and {Cleri}, Nikko J. and {Dickinson}, Mark and {Fujimoto}, Seiji and {Kartaltepe}, Jeyhan S. and {Koekemoer}, Anton M. and {Papovich}, Casey and {Pirzkal}, Nor and {Tacchella}, Sandro and {Zavala}, Jorge A. and {Bagley}, Micaela and {Behroozi}, Peter and {Champagne}, Jaclyn B. and {Cole}, Justin W. and {Jung}, Intae and {Morales}, Alexa M. and {Yang}, Guang and {Zhang}, Haowen and {Zitrin}, Adi and {Amor{\'\i}n}, Ricardo O. and {Burgarella}, Denis and {Casey}, Caitlin M. and {Ch{\'a}vez Ortiz}, {\'O}scar A. and {Cox}, Isabella G. and {Chworowsky}, Katherine and {Fontana}, Adriano and {Gawiser}, Eric and {Grazian}, Andrea and {Grogin}, Norman A. and {Harish}, Santosh and {Hathi}, Nimish P. and {Hirschmann}, Michaela and {Holwerda}, Benne W. and {Juneau}, St{\'e}phanie and {Leung}, Gene C.~K. and {Lucas}, Ray A. and {McGrath}, Elizabeth J. and {P{\'e}rez-Gonz{\'a}lez}, Pablo G. and {Rigby}, Jane R. and {Seill{\'e}}, Lise-Marie and {Simons}, Raymond C. and {de La Vega}, Alexander and {Weiner}, Benjamin J. and {Wilkins}, Stephen M. and {Yung}, L.~Y. Aaron and {Ceers Team}},
        title = "{A CEERS Discovery of an Accreting Supermassive Black Hole 570 Myr after the Big Bang: Identifying a Progenitor of Massive z > 6 Quasars}",
      journal = {\apjl},
         year = 2023,
        month = aug,
       volume = {953},
       number = {2},
          eid = {L29},
        pages = {L29},
          doi = {10.3847/2041-8213/ace619},
archivePrefix = {arXiv},
       eprint = {2303.08918},
 primaryClass = {astro-ph.GA},
       adsurl = {https://ui.adsabs.harvard.edu/abs/2023ApJ...953L..29L}
}

@ARTICLE{Juodzbalis2025,
       author = {{Juod{\v{z}}balis}, Ignas and {Maiolino}, Roberto and {Baker}, William M. and {Lake}, Emma Curtis and {Scholtz}, Jan and {D'Eugenio}, Francesco and {Trefoloni}, Bartolomeo and {Isobe}, Yuki and {Tacchella}, Sandro and {Bunker}, Andrew J. and {Carniani}, Stefano and {Charlot}, St{\'e}phane and {Jones}, Gareth C. and {Parlanti}, Eleonora and {Perna}, Michele and {Rinaldi}, Pierluigi and {Robertson}, Brant and {{\"U}bler}, Hannah and {Venturi}, Giacomo and {Willott}, Chris},
        title = "{JADES: comprehensive census of broad-line AGN from reionization to cosmic noon revealed by JWST}",
      journal = {\mnras},
         year = 2026,
        month = mar,
       volume = {546},
       number = {3},
          eid = {stag086},
        pages = {stag086},
          doi = {10.1093/mnras/stag086},
archivePrefix = {arXiv},
       eprint = {2504.03551},
 primaryClass = {astro-ph.GA},
       adsurl = {https://ui.adsabs.harvard.edu/abs/2026MNRAS.546ag086J}
}

@ARTICLE{Juodzbalis2024,
       author = {{Juod{\v{z}}balis}, Ignas and {Maiolino}, Roberto and {Baker}, William M. and {Tacchella}, Sandro and {Scholtz}, Jan and {D'Eugenio}, Francesco and {Witstok}, Joris and {Schneider}, Raffaella and {Trinca}, Alessandro and {Valiante}, Rosa and {DeCoursey}, Christa and {Curti}, Mirko and {Carniani}, Stefano and {Chevallard}, Jacopo and {de Graaff}, Anna and {Arribas}, Santiago and {Bennett}, Jake S. and {Bourne}, Martin A. and {Bunker}, Andrew J. and {Charlot}, St{\'e}phane and {Jiang}, Brian and {Koudmani}, Sophie and {Perna}, Michele and {Robertson}, Brant and {Sijacki}, Debora and {{\"U}bler}, Hannah and {Williams}, Christina C. and {Willott}, Chris},
        title = "{A dormant overmassive black hole in the early Universe}",
      journal = {\nat},
         year = 2024,
        month = dec,
       volume = {636},
       number = {8043},
        pages = {594-597},
          doi = {10.1038/s41586-024-08210-5},
archivePrefix = {arXiv},
       eprint = {2403.03872},
 primaryClass = {astro-ph.GA},
       adsurl = {https://ui.adsabs.harvard.edu/abs/2024Natur.636..594J}
}

@ARTICLE{Madau2014,
       author = {{Madau}, Piero and {Haardt}, Francesco and {Dotti}, Massimo},
        title = "{Super-critical Growth of Massive Black Holes from Stellar-mass Seeds}",
      journal = {\apjl},
         year = 2014,
        month = apr,
       volume = {784},
       number = {2},
          eid = {L38},
        pages = {L38},
          doi = {10.1088/2041-8205/784/2/L38},
archivePrefix = {arXiv},
       eprint = {1402.6995},
 primaryClass = {astro-ph.CO},
       adsurl = {https://ui.adsabs.harvard.edu/abs/2014ApJ...784L..38M}
}

@ARTICLE{Bogdan2024,
       author = {{Bogd{\'a}n}, {\'A}kos and {Goulding}, Andy D. and {Natarajan}, Priyamvada and {Kov{\'a}cs}, Orsolya E. and {Tremblay}, Grant R. and {Chadayammuri}, Urmila and {Volonteri}, Marta and {Kraft}, Ralph P. and {Forman}, William R. and {Jones}, Christine and {Churazov}, Eugene and {Zhuravleva}, Irina},
        title = "{Evidence for heavy-seed origin of early supermassive black holes from a z {\ensuremath{\approx}} 10 X-ray quasar}",
      journal = {Nature Astronomy},
         year = 2024,
        month = jan,
       volume = {8},
       number = {1},
        pages = {126-133},
          doi = {10.1038/s41550-023-02111-9},
archivePrefix = {arXiv},
       eprint = {2305.15458},
 primaryClass = {astro-ph.GA},
       adsurl = {https://ui.adsabs.harvard.edu/abs/2024NatAs...8..126B}
}

@ARTICLE{Kovacs2024,
       author = {{Kov{\'a}cs}, Orsolya E. and {Bogd{\'a}n}, {\'A}kos and {Natarajan}, Priyamvada and {Werner}, Norbert and {Azadi}, Mojegan and {Volonteri}, Marta and {Tremblay}, Grant R. and {Chadayammuri}, Urmila and {Forman}, William R. and {Jones}, Christine and {Kraft}, Ralph P.},
        title = "{A Candidate Supermassive Black Hole in a Gravitationally Lensed Galaxy at Z {\ensuremath{\approx}} 10}",
      journal = {\apjl},
         year = 2024,
        month = apr,
       volume = {965},
       number = {2},
          eid = {L21},
        pages = {L21},
          doi = {10.3847/2041-8213/ad391f},
archivePrefix = {arXiv},
       eprint = {2403.14745},
 primaryClass = {astro-ph.GA},
       adsurl = {https://ui.adsabs.harvard.edu/abs/2024ApJ...965L..21K}
}

@ARTICLE{Behroozi2013a,
       author = {{Behroozi}, Peter S. and {Wechsler}, Risa H. and {Wu}, Hao-Yi},
        title = "{The ROCKSTAR Phase-space Temporal Halo Finder and the Velocity Offsets of Cluster Cores}",
      journal = {\apj},
         year = 2013,
        month = jan,
       volume = {762},
       number = {2},
          eid = {109},
        pages = {109},
          doi = {10.1088/0004-637X/762/2/109},
archivePrefix = {arXiv},
       eprint = {1110.4372},
 primaryClass = {astro-ph.CO},
       adsurl = {https://ui.adsabs.harvard.edu/abs/2013ApJ...762..109B}
}

@ARTICLE{Behroozi2013b,
       author = {{Behroozi}, Peter S. and {Wechsler}, Risa H. and {Wu}, Hao-Yi and {Busha}, Michael T. and {Klypin}, Anatoly A. and {Primack}, Joel R.},
        title = "{Gravitationally Consistent Halo Catalogs and Merger Trees for Precision Cosmology}",
      journal = {\apj},
         year = 2013,
        month = jan,
       volume = {763},
       number = {1},
          eid = {18},
        pages = {18},
          doi = {10.1088/0004-637X/763/1/18},
archivePrefix = {arXiv},
       eprint = {1110.4370},
 primaryClass = {astro-ph.CO},
       adsurl = {https://ui.adsabs.harvard.edu/abs/2013ApJ...763...18B}
}

@ARTICLE{Volonteri2020,
       author = {{Volonteri}, Marta and {Pfister}, Hugo and {Beckmann}, Ricarda S. and {Dubois}, Yohan and {Colpi}, Monica and {Conselice}, Christopher J. and {Dotti}, Massimo and {Martin}, Garreth and {Jackson}, Ryan and {Kraljic}, Katarina and {Pichon}, Christophe and {Trebitsch}, Maxime and {Yi}, Sukyoung K. and {Devriendt}, Julien and {Peirani}, S{\'e}bastien},
        title = "{Black hole mergers from dwarf to massive galaxies with the NewHorizon and Horizon-AGN simulations}",
      journal = {\mnras},
         year = 2020,
        month = oct,
       volume = {498},
       number = {2},
        pages = {2219-2238},
          doi = {10.1093/mnras/staa2384},
archivePrefix = {arXiv},
       eprint = {2005.04902},
 primaryClass = {astro-ph.GA},
       adsurl = {https://ui.adsabs.harvard.edu/abs/2020MNRAS.498.2219V}
}

@ARTICLE{Shen2020,
       author = {{Shen}, Xuejian and {Hopkins}, Philip F. and {Faucher-Gigu{\`e}re}, Claude-Andr{\'e} and {Alexander}, D.~M. and {Richards}, Gordon T. and {Ross}, Nicholas P. and {Hickox}, R.~C.},
        title = "{The bolometric quasar luminosity function at z = 0-7}",
      journal = {\mnras},
         year = 2020,
        month = jan,
       volume = {495},
       number = {3},
        pages = {3252-3275},
          doi = {10.1093/mnras/staa1381},
archivePrefix = {arXiv},
       eprint = {2001.02696},
 primaryClass = {astro-ph.GA},
       adsurl = {https://ui.adsabs.harvard.edu/abs/2020MNRAS.495.3252S}
}

@ARTICLE{Feroz2009,
       author = {{Feroz}, F. and {Hobson}, M.~P. and {Bridges}, M.},
        title = "{MULTINEST: an efficient and robust Bayesian inference tool for cosmology and particle physics}",
      journal = {\mnras},
         year = 2009,
        month = oct,
       volume = {398},
       number = {4},
        pages = {1601-1614},
          doi = {10.1111/j.1365-2966.2009.14548.x},
archivePrefix = {arXiv},
       eprint = {0809.3437},
 primaryClass = {astro-ph},
       adsurl = {https://ui.adsabs.harvard.edu/abs/2009MNRAS.398.1601F}
}

@ARTICLE{Ziparo2025,
       author = {{Ziparo}, F. and {Gallerani}, S. and {Ferrara}, A.},
        title = "{Primordial black holes as supermassive black hole seeds}",
      journal = {\jcap},
         year = 2025,
        month = apr,
       volume = {2025},
       number = {4},
          eid = {040},
        pages = {040},
          doi = {10.1088/1475-7516/2025/04/040},
archivePrefix = {arXiv},
       eprint = {2411.03448},
 primaryClass = {astro-ph.CO},
       adsurl = {https://ui.adsabs.harvard.edu/abs/2025JCAP...04..040Z}
}

@ARTICLE{Vito2019,
       author = {{Vito}, F. and {Brandt}, W.~N. and {Bauer}, F.~E. and {Calura}, F. and {Gilli}, R. and {Luo}, B. and {Shemmer}, O. and {Vignali}, C. and {Zamorani}, G. and {Brusa}, M. and {Civano}, F. and {Comastri}, A. and {Nanni}, R.},
        title = "{The X-ray properties of z > 6 quasars: no evident evolution of accretion physics in the first Gyr of the Universe}",
      journal = {\aap},
         year = 2019,
        month = oct,
       volume = {630},
          eid = {A118},
        pages = {A118},
          doi = {10.1051/0004-6361/201936217},
archivePrefix = {arXiv},
       eprint = {1908.09849},
 primaryClass = {astro-ph.GA},
       adsurl = {https://ui.adsabs.harvard.edu/abs/2019A&A...630A.118V}
}

@ARTICLE{Sadowski2009,
       author = {{S{\k{a}}dowski}, Aleksander},
        title = "{Slim Disks Around Kerr Black Holes Revisited}",
      journal = {\apjs},
         year = 2009,
        month = aug,
       volume = {183},
       number = {2},
        pages = {171-178},
          doi = {10.1088/0067-0049/183/2/171},
archivePrefix = {arXiv},
       eprint = {0906.0355},
 primaryClass = {astro-ph.HE},
       adsurl = {https://ui.adsabs.harvard.edu/abs/2009ApJS..183..171S}
}

@ARTICLE{Behroozi2019,
       author = {{Behroozi}, Peter and {Wechsler}, Risa H. and {Hearin}, Andrew P. and {Conroy}, Charlie},
        title = "{UNIVERSEMACHINE: The correlation between galaxy growth and dark matter halo assembly from z = 0-10}",
      journal = {\mnras},
         year = 2019,
        month = sep,
       volume = {488},
       number = {3},
        pages = {3143-3194},
          doi = {10.1093/mnras/stz1182},
archivePrefix = {arXiv},
       eprint = {1806.07893},
 primaryClass = {astro-ph.GA},
       adsurl = {https://ui.adsabs.harvard.edu/abs/2019MNRAS.488.3143B}
}

@ARTICLE{White2012,
       author = {{White}, Martin and {Myers}, Adam D. and {Ross}, Nicholas P. and {Schlegel}, David J. and {Hennawi}, Joseph F. and {Shen}, Yue and {McGreer}, Ian and {Strauss}, Michael A. and {Bolton}, Adam S. and {Bovy}, Jo and {Fan}, X. and {Miralda-Escude}, Jordi and {Palanque-Delabrouille}, N. and {Paris}, I. and {Petitjean}, P. and {Schneider}, D.~P. and {Viel}, M. and {Weinberg}, David H. and {Yeche}, Ch. and {Zehavi}, I. and {Pan}, K. and {Snedden}, S. and {Bizyaev}, D. and {Brewington}, H. and {Brinkmann}, J. and {Malanushenko}, V. and {Malanushenko}, E. and {Oravetz}, D. and {Simmons}, A. and {Sheldon}, A. and {Weaver}, Benjamin A.},
        title = "{The clustering of intermediate-redshift quasars as measured by the Baryon Oscillation Spectroscopic Survey}",
      journal = {\mnras},
         year = 2012,
        month = aug,
       volume = {424},
       number = {2},
        pages = {933-950},
          doi = {10.1111/j.1365-2966.2012.21251.x},
archivePrefix = {arXiv},
       eprint = {1203.5306},
 primaryClass = {astro-ph.CO},
       adsurl = {https://ui.adsabs.harvard.edu/abs/2012MNRAS.424..933W}
}

@ARTICLE{Pizzati2024,
       author = {{Pizzati}, Elia and {Hennawi}, Joseph F. and {Schaye}, Joop and {Schaller}, Matthieu and {Eilers}, Anna-Christina and {Wang}, Feige and {Frenk}, Carlos S. and {Elbers}, Willem and {Helly}, John C. and {Mackenzie}, Ruari and {Matthee}, Jorryt and {Bordoloi}, Rongmon and {Kashino}, Daichi and {Naidu}, Rohan P. and {Yue}, Minghao},
        title = "{A unified model for the clustering of quasars and galaxies at z {\ensuremath{\approx}} 6}",
      journal = {\mnras},
         year = 2024,
        month = nov,
       volume = {534},
       number = {4},
        pages = {3155-3175},
          doi = {10.1093/mnras/stae2307},
archivePrefix = {arXiv},
       eprint = {2403.12140},
 primaryClass = {astro-ph.GA},
       adsurl = {https://ui.adsabs.harvard.edu/abs/2024MNRAS.534.3155P}
}

@ARTICLE{Eilers2024,
       author = {{Eilers}, Anna-Christina and {Mackenzie}, Ruari and {Pizzati}, Elia and {Matthee}, Jorryt and {Hennawi}, Joseph F. and {Zhang}, Haowen and {Bordoloi}, Rongmon and {Kashino}, Daichi and {Lilly}, Simon J. and {Naidu}, Rohan P. and {Simcoe}, Robert A. and {Yue}, Minghao and {Frenk}, Carlos S. and {Helly}, John C. and {Schaller}, Matthieu and {Schaye}, Joop},
        title = "{EIGER. VI. The Correlation Function, Host Halo Mass, and Duty Cycle of Luminous Quasars at z {\ensuremath{\gtrsim}} 6}",
      journal = {\apj},
         year = 2024,
        month = oct,
       volume = {974},
       number = {2},
          eid = {275},
        pages = {275},
          doi = {10.3847/1538-4357/ad778b},
archivePrefix = {arXiv},
       eprint = {2403.07986},
 primaryClass = {astro-ph.GA},
       adsurl = {https://ui.adsabs.harvard.edu/abs/2024ApJ...974..275E}
}

@ARTICLE{Durovcikova2024,
       author = {{{\v{D}}urov{\v{c}}{\'\i}kov{\'a}}, Dominika and {Eilers}, Anna-Christina and {Chen}, Huanqing and {Satyavolu}, Sindhu and {Kulkarni}, Girish and {Simcoe}, Robert A. and {Keating}, Laura C. and {Haehnelt}, Martin G. and {Ba{\~n}ados}, Eduardo},
        title = "{Chronicling the Reionization History at 6 {\ensuremath{\lesssim}} z {\ensuremath{\lesssim}} 7 with Emergent Quasar Damping Wings}",
      journal = {\apj},
         year = 2024,
        month = jul,
       volume = {969},
       number = {2},
          eid = {162},
        pages = {162},
          doi = {10.3847/1538-4357/ad4888},
archivePrefix = {arXiv},
       eprint = {2401.10328},
 primaryClass = {astro-ph.CO},
       adsurl = {https://ui.adsabs.harvard.edu/abs/2024ApJ...969..162D}
}

@ARTICLE{Geris2026,
       author = {{Geris}, Sophia and {Maiolino}, Roberto and {Isobe}, Yuki and {Scholtz}, Jan and {D'Eugenio}, Francesco and {Ji}, Xihan and {Juod{\v{z}}balis}, Ignas and {Simmonds}, Charlotte and {Dayal}, Pratika and {Trinca}, Alessandro and {Schneider}, Raffaella and {Arribas}, Santiago and {Bhatawdekar}, Rachana and {Bunker}, Andrew J. and {Carniani}, Stefano and {Charlot}, St{\'e}phane and {Chevallard}, Jacopo and {Curtis-Lake}, Emma and {Johnson}, Benjamin D. and {Parlanti}, Eleonora and {Rinaldi}, Pierluigi and {Robertson}, Brant and {Tacchella}, Sandro and {{\"U}bler}, Hannah and {Venturi}, Giacomo and {Williams}, Christina C. and {Witstok}, Joris},
        title = "{JADES reveals a large population of low-mass black holes at high redshift}",
      journal = {\mnras},
         year = 2026,
        month = jan,
       volume = {545},
       number = {1},
          eid = {staf1979},
        pages = {staf1979},
          doi = {10.1093/mnras/staf1979},
archivePrefix = {arXiv},
       eprint = {2506.22147},
 primaryClass = {astro-ph.GA},
       adsurl = {https://ui.adsabs.harvard.edu/abs/2026MNRAS.545f1979G}
}

@ARTICLE{Prole2025a,
       author = {{Prole}, Lewis R and {Regan}, John A and {Mehta}, Daxal and {Coles}, Peter and {Dayal}, Pratika},
        title = "{Primordial black holes in cosmological simulations: growth prospects for supermassive black holes}",
      journal = {The Open Journal of Astrophysics},
         year = 2025,
        month = aug,
       volume = {8},
          eid = {126},
        pages = {126},
          doi = {10.33232/001c.143643},
archivePrefix = {arXiv},
       eprint = {2506.11233},
 primaryClass = {astro-ph.GA},
       adsurl = {https://ui.adsabs.harvard.edu/abs/2025OJAp....8E.126P}
}

@ARTICLE{Mehta2024,
       author = {{Mehta}, Daxal and {Regan}, John A. and {Prole}, Lewis},
        title = "{Growth of Light-Seed Black Holes in Gas-Rich Galaxies at High Redshift}",
      journal = {The Open Journal of Astrophysics},
         year = 2024,
        month = nov,
       volume = {7},
          eid = {107},
        pages = {107},
          doi = {10.33232/001c.126629},
archivePrefix = {arXiv},
       eprint = {2409.08326},
 primaryClass = {astro-ph.GA},
       adsurl = {https://ui.adsabs.harvard.edu/abs/2024OJAp....7E.107M}
}

@ARTICLE{Arita2025,
       author = {{Arita}, Junya and {Kashikawa}, Nobunari and {Onoue}, Masafusa and {Yoshioka}, Takehiro and {Takeda}, Yoshihiro and {Hoshi}, Hiroki and {Shimizu}, Shunta},
        title = "{The nature of low-luminosity AGNs discovered by JWST based on clustering analysis: progenitors of low-z quasars?}",
      journal = {\mnras},
         year = 2025,
        month = feb,
       volume = {536},
       number = {4},
        pages = {3677-3688},
          doi = {10.1093/mnras/stae2765},
archivePrefix = {arXiv},
       eprint = {2410.08707},
 primaryClass = {astro-ph.GA},
       adsurl = {https://ui.adsabs.harvard.edu/abs/2025MNRAS.536.3677A}
}

@ARTICLE{Inayoshi2020,
       author = {{Inayoshi}, Kohei and {Visbal}, Eli and {Haiman}, Zolt{\'a}n},
        title = "{The Assembly of the First Massive Black Holes}",
      journal = {\araa},
         year = 2020,
        month = aug,
       volume = {58},
        pages = {27-97},
          doi = {10.1146/annurev-astro-120419-014455},
archivePrefix = {arXiv},
       eprint = {1911.05791},
 primaryClass = {astro-ph.GA},
       adsurl = {https://ui.adsabs.harvard.edu/abs/2020ARA&A..58...27I}
}

@ARTICLE{Sheth1999,
       author = {{Sheth}, Ravi K. and {Tormen}, Giuseppe},
        title = "{Large-scale bias and the peak background split}",
      journal = {\mnras},
         year = 1999,
        month = sep,
       volume = {308},
       number = {1},
        pages = {119-126},
          doi = {10.1046/j.1365-8711.1999.02692.x},
archivePrefix = {arXiv},
       eprint = {astro-ph/9901122},
 primaryClass = {astro-ph},
       adsurl = {https://ui.adsabs.harvard.edu/abs/1999MNRAS.308..119S}
}

@ARTICLE{Madau2001,
       author = {{Madau}, Piero and {Rees}, Martin J.},
        title = "{Massive Black Holes as Population III Remnants}",
      journal = {\apjl},
         year = 2001,
        month = apr,
       volume = {551},
       number = {1},
        pages = {L27-L30},
          doi = {10.1086/319848},
archivePrefix = {arXiv},
       eprint = {astro-ph/0101223},
 primaryClass = {astro-ph},
       adsurl = {https://ui.adsabs.harvard.edu/abs/2001ApJ...551L..27M}
}

@ARTICLE{Volonteri2012,
       author = {{Volonteri}, M.},
        title = "{The Formation and Evolution of Massive Black Holes}",
      journal = {Science},
         year = 2012,
        month = aug,
       volume = {337},
       number = {6094},
        pages = {544},
          doi = {10.1126/science.1220843},
archivePrefix = {arXiv},
       eprint = {1208.1106},
 primaryClass = {astro-ph.CO},
       adsurl = {https://ui.adsabs.harvard.edu/abs/2012Sci...337..544V}
}

@ARTICLE{Volonteri2010,
       author = {{Volonteri}, Marta},
        title = "{Formation of supermassive black holes}",
      journal = {\aapr},
         year = 2010,
        month = jul,
       volume = {18},
       number = {3},
        pages = {279-315},
          doi = {10.1007/s00159-010-0029-x},
archivePrefix = {arXiv},
       eprint = {1003.4404},
 primaryClass = {astro-ph.CO},
       adsurl = {https://ui.adsabs.harvard.edu/abs/2010A&ARv..18..279V}
}

@ARTICLE{Latif2013,
       author = {{Latif}, M.~A. and {Schleicher}, D.~R.~G. and {Schmidt}, W. and {Niemeyer}, J.},
        title = "{Black hole formation in the early Universe}",
      journal = {\mnras},
         year = 2013,
        month = aug,
       volume = {433},
       number = {2},
        pages = {1607-1618},
          doi = {10.1093/mnras/stt834},
archivePrefix = {arXiv},
       eprint = {1304.0962},
 primaryClass = {astro-ph.CO},
       adsurl = {https://ui.adsabs.harvard.edu/abs/2013MNRAS.433.1607L}
}

@ARTICLE{Akins2025,
       author = {{Akins}, Hollis B. and {Casey}, Caitlin M. and {Lambrides}, Erini and {Allen}, Natalie and {Andika}, Irham T. and {Brinch}, Malte and {Champagne}, Jaclyn B. and {Cooper}, Olivia and {Ding}, Xuheng and {Drakos}, Nicole E. and {Faisst}, Andreas and {Finkelstein}, Steven L. and {Franco}, Maximilien and {Fujimoto}, Seiji and {Gentile}, Fabrizio and {Gillman}, Steven and {Gozaliasl}, Ghassem and {Harish}, Santosh and {Hayward}, Christopher C. and {Hirschmann}, Michaela and {Ilbert}, Olivier and {Kartaltepe}, Jeyhan S. and {Kocevski}, Dale D. and {Koekemoer}, Anton M. and {Kokorev}, Vasily and {Liu}, Daizhong and {Long}, Arianna S. and {McCracken}, Henry Joy and {McKinney}, Jed and {Onoue}, Masafusa and {Paquereau}, Louise and {Renzini}, Alvio and {Rhodes}, Jason and {Robertson}, Brant E. and {Shuntov}, Marko and {Silverman}, John D. and {Tanaka}, Takumi S. and {Toft}, Sune and {Trakhtenbrot}, Benny and {Valentino}, Francesco and {Zavala}, Jorge},
        title = "{COSMOS-Web: The Overabundance and Physical Nature of ``Little Red Dots''{\textemdash}Implications for Early Galaxy and SMBH Assembly}",
      journal = {\apj},
         year = 2025,
        month = sep,
       volume = {991},
       number = {1},
          eid = {37},
        pages = {37},
          doi = {10.3847/1538-4357/ade984},
archivePrefix = {arXiv},
       eprint = {2406.10341},
 primaryClass = {astro-ph.GA},
       adsurl = {https://ui.adsabs.harvard.edu/abs/2025ApJ...991...37A}
}

@ARTICLE{Willott2010,
       author = {{Willott}, Chris J. and {Albert}, Loic and {Arzoumanian}, Doris and {Bergeron}, Jacqueline and {Crampton}, David and {Delorme}, Philippe and {Hutchings}, John B. and {Omont}, Alain and {Reyl{\'e}}, C{\'e}line and {Schade}, David},
        title = "{Eddington-limited Accretion and the Black Hole Mass Function at Redshift 6}",
      journal = {\aj},
         year = 2010,
        month = aug,
       volume = {140},
       number = {2},
        pages = {546-560},
          doi = {10.1088/0004-6256/140/2/546},
archivePrefix = {arXiv},
       eprint = {1006.1342},
 primaryClass = {astro-ph.CO},
       adsurl = {https://ui.adsabs.harvard.edu/abs/2010AJ....140..546W}
}

@ARTICLE{Arita2023,
       author = {{Arita}, Junya and {Kashikawa}, Nobunari and {Matsuoka}, Yoshiki and {He}, Wanqiu and {Ito}, Kei and {Liang}, Yongming and {Ishimoto}, Rikako and {Yoshioka}, Takehiro and {Takeda}, Yoshihiro and {Iwasawa}, Kazushi and {Onoue}, Masafusa and {Toba}, Yoshiki and {Imanishi}, Masatoshi},
        title = "{Subaru High-z Exploration of Low-luminosity Quasars (SHELLQs). XVIII. The Dark Matter Halo Mass of Quasars at z   6}",
      journal = {\apj},
         year = 2023,
        month = sep,
       volume = {954},
       number = {2},
          eid = {210},
        pages = {210},
          doi = {10.3847/1538-4357/ace43a},
archivePrefix = {arXiv},
       eprint = {2307.02531},
 primaryClass = {astro-ph.GA},
       adsurl = {https://ui.adsabs.harvard.edu/abs/2023ApJ...954..210A}
}

@ARTICLE{Carr1974,
       author = {{Carr}, B.~J. and {Hawking}, S.~W.},
        title = "{Black holes in the early Universe}",
      journal = {\mnras},
         year = 1974,
        month = aug,
       volume = {168},
        pages = {399-416},
          doi = {10.1093/mnras/168.2.399},
       adsurl = {https://ui.adsabs.harvard.edu/abs/1974MNRAS.168..399C}
}

@ARTICLE{Duchting2004,
       author = {{D{\"u}chting}, Norbert},
        title = "{Supermassive black holes from primordial black hole seeds}",
      journal = {\prd},
         year = 2004,
        month = sep,
       volume = {70},
       number = {6},
          eid = {064015},
        pages = {064015},
          doi = {10.1103/PhysRevD.70.064015},
archivePrefix = {arXiv},
       eprint = {astro-ph/0406260},
 primaryClass = {astro-ph},
       adsurl = {https://ui.adsabs.harvard.edu/abs/2004PhRvD..70f4015D}
}

@ARTICLE{Shuntov2025,
       author = {{Shuntov}, M. and {Ilbert}, O. and {Toft}, S. and {Arango-Toro}, R.~C. and {Akins}, H.~B. and {Casey}, C.~M. and {Franco}, M. and {Harish}, S. and {Kartaltepe}, J.~S. and {Koekemoer}, A.~M. and {McCracken}, H.~J. and {Paquereau}, L. and {Laigle}, C. and {Bethermin}, M. and {Dubois}, Y. and {Drakos}, N.~E. and {Faisst}, A. and {Gozaliasl}, G. and {Gillman}, S. and {Hayward}, C.~C. and {Hirschmann}, M. and {Huertas-Company}, M. and {Jespersen}, C.~K. and {Jin}, S. and {Kokorev}, V. and {Lambrides}, E. and {Le Borgne}, D. and {Liu}, D. and {Magdis}, G. and {Massey}, R. and {McPartland}, C.~J.~R. and {Mercier}, W. and {McCleary}, J.~E. and {McKinney}, J. and {Oesch}, P.~A. and {Renzini}, A. and {Rhodes}, J.~D. and {Rich}, R.~M. and {Robertson}, B.~E. and {Sanders}, D. and {Trebitsch}, M. and {Tresse}, L. and {Valentino}, F. and {Vijayan}, A.~P. and {Weaver}, J.~R. and {Weibel}, A. and {Wilkins}, S.~M. and {Yang}, L.},
        title = "{COSMOS-Web: Stellar mass assembly in relation to dark matter halos across 0.2 < z < 12 of cosmic history}",
      journal = {\aap},
         year = 2025,
        month = mar,
       volume = {695},
          eid = {A20},
        pages = {A20},
          doi = {10.1051/0004-6361/202452570},
archivePrefix = {arXiv},
       eprint = {2410.08290},
 primaryClass = {astro-ph.GA},
       adsurl = {https://ui.adsabs.harvard.edu/abs/2025A&A...695A..20S}
}

@ARTICLE{Mehta2026,
       author = {{Mehta}, Daxal H. and {Regan}, John A. and {Prole}, Lewis},
        title = "{The growth of light seed black holes in the early Universe}",
      journal = {Nature Astronomy},
         year = 2026,
        month = jan,
          doi = {10.1038/s41550-025-02767-5},
archivePrefix = {arXiv},
       eprint = {2601.14395},
 primaryClass = {astro-ph.GA},
       adsurl = {https://ui.adsabs.harvard.edu/abs/2026NatAs.tmp...21M}
}

@ARTICLE{Davies2019,
       author = {{Davies}, Frederick B. and {Hennawi}, Joseph F. and {Eilers}, Anna-Christina},
        title = "{Evidence for Low Radiative Efficiency or Highly Obscured Growth of z > 7 Quasars}",
      journal = {\apjl},
         year = 2019,
        month = oct,
       volume = {884},
       number = {1},
          eid = {L19},
        pages = {L19},
          doi = {10.3847/2041-8213/ab42e3},
archivePrefix = {arXiv},
       eprint = {1906.10130},
 primaryClass = {astro-ph.GA},
       adsurl = {https://ui.adsabs.harvard.edu/abs/2019ApJ...884L..19D}
}

@ARTICLE{Schindler2023,
       author = {{Schindler}, Jan-Torge and {Ba{\~n}ados}, Eduardo and {Connor}, Thomas and {Decarli}, Roberto and {Fan}, Xiaohui and {Farina}, Emanuele Paolo and {Mazzucchelli}, Chiara and {Nanni}, Riccardo and {Rix}, Hans-Walter and {Stern}, Daniel and {Venemans}, Bram P. and {Walter}, Fabian},
        title = "{The Pan-STARRS1 z > 5.6 Quasar Survey. III. The z {\ensuremath{\approx}} 6 Quasar Luminosity Function}",
      journal = {\apj},
         year = 2023,
        month = jan,
       volume = {943},
       number = {1},
          eid = {67},
        pages = {67},
          doi = {10.3847/1538-4357/aca7ca},
archivePrefix = {arXiv},
       eprint = {2212.04179},
 primaryClass = {astro-ph.GA},
       adsurl = {https://ui.adsabs.harvard.edu/abs/2023ApJ...943...67S}
}

@ARTICLE{Barlow-Hall2025,
       author = {{Barlow-Hall}, C.~L. and {Aird}, J.},
        title = "{Measurements of the z=4-10 X-ray Luminosity Function: the high space density of moderate-luminosity, obscured AGN}",
      journal = {arXiv e-prints},
         year = 2025,
        month = jun,
          eid = {arXiv:2506.16145},
        pages = {arXiv:2506.16145},
          doi = {10.48550/arXiv.2506.16145},
archivePrefix = {arXiv},
       eprint = {2506.16145},
 primaryClass = {astro-ph.HE},
       adsurl = {https://ui.adsabs.harvard.edu/abs/2025arXiv250616145B}
}

@ARTICLE{Greene2026,
       author = {{Greene}, Jenny E. and {Setton}, David J. and {Furtak}, Lukas J. and {Naidu}, Rohan P. and {Volonteri}, Marta and {Dayal}, Pratika and {Labbe}, Ivo and {van Dokkum}, Pieter and {Bezanson}, Rachel and {Brammer}, Gabriel and {Cutler}, Sam E. and {Glazebrook}, Karl and {de Graaff}, Anna and {Hirschmann}, Michaela and {Hviding}, Raphael E. and {Kokorev}, Vasily and {Leja}, Joel and {Liu}, Hanpu and {Ma}, Yilun and {Matthee}, Jorryt and {Nanayakkara}, Themiya and {Oesch}, Pascal A. and {Pan}, Richard and {Price}, Sedona H. and {Spilker}, Justin S. and {Wang}, Bingjie and {Weaver}, John R. and {Whitaker}, Katherine E. and {Williams}, Christina C. and {Zitrin}, Adi},
        title = "{What You See Is What You Get: Empirically Measured Bolometric Luminosities of Little Red Dots}",
      journal = {\apj},
         year = 2026,
        month = jan,
       volume = {996},
       number = {2},
          eid = {129},
        pages = {129},
          doi = {10.3847/1538-4357/ae1836},
archivePrefix = {arXiv},
       eprint = {2509.05434},
 primaryClass = {astro-ph.GA},
       adsurl = {https://ui.adsabs.harvard.edu/abs/2026ApJ...996..129G}
}

@ARTICLE{Lapi2026,
       author = {{Lapi}, Andrea and {Shankar}, Francesco and {Bosi}, Michele and {Roberts}, Daniel and {Fu}, Hao and {Varadarajan}, Karthik M. and {Boco}, Lumen},
        title = "{Semi-empirical framework of supermassive black hole evolution: highlighting a possible tension between demographics and gravitational wave background}",
      journal = {\jcap},
         year = 2026,
        month = feb,
       volume = {2026},
       number = {2},
          eid = {001},
        pages = {001},
          doi = {10.1088/1475-7516/2026/02/001},
archivePrefix = {arXiv},
       eprint = {2507.15436},
 primaryClass = {astro-ph.CO},
       adsurl = {https://ui.adsabs.harvard.edu/abs/2026JCAP...02..001L}
}

@ARTICLE{Roberts2026,
       author = {{Roberts}, Daniel and {Shankar}, Francesco and {Cammelli}, Vieri and {Fontanot}, Fabio and {Trinca}, Alessandro and {Bisigello}, Laura and {Bont{\`a}}, Elena Dalla and {Fu}, Hao and {Gilli}, Roberto and {Grazian}, Andrea and {Graziani}, Luca and {Lapi}, Andrea and {Menci}, Nicola and {Scholtz}, Jan and {Varadarajan}, Karthik Mahesh},
        title = "{Too many or too massive? Investigating the high-z demography of active SMBHs from JWST}",
      journal = {\mnras},
         year = 2026,
        month = mar,
       volume = {546},
       number = {4},
          eid = {stag223},
        pages = {stag223},
          doi = {10.1093/mnras/stag223},
archivePrefix = {arXiv},
       eprint = {2601.23250},
 primaryClass = {astro-ph.GA},
       adsurl = {https://ui.adsabs.harvard.edu/abs/2026MNRAS.546ag223R}
}

@ARTICLE{Lupi2021,
       author = {{Lupi}, Alessandro and {Haiman}, Zolt{\'a}n and {Volonteri}, Marta},
        title = "{Forming massive seed black holes in high-redshift quasar host progenitors}",
      journal = {\mnras},
         year = 2021,
        month = may,
       volume = {503},
       number = {4},
        pages = {5046-5060},
          doi = {10.1093/mnras/stab692},
archivePrefix = {arXiv},
       eprint = {2102.05051},
 primaryClass = {astro-ph.GA},
       adsurl = {https://ui.adsabs.harvard.edu/abs/2021MNRAS.503.5046L}
}

@ARTICLE{Alvarez2009,
       author = {{Alvarez}, Marcelo A. and {Wise}, John H. and {Abel}, Tom},
        title = "{Accretion onto the First Stellar-Mass Black Holes}",
      journal = {\apjl},
         year = 2009,
        month = aug,
       volume = {701},
       number = {2},
        pages = {L133-L137},
          doi = {10.1088/0004-637X/701/2/L133},
archivePrefix = {arXiv},
       eprint = {0811.0820},
 primaryClass = {astro-ph},
       adsurl = {https://ui.adsabs.harvard.edu/abs/2009ApJ...701L.133A}
}

@ARTICLE{Bhowmick2024,
       author = {{Bhowmick}, Aklant K. and {Blecha}, Laura and {Torrey}, Paul and {Kelley}, Luke Zoltan and {Weinberger}, Rainer and {Vogelsberger}, Mark and {Hernquist}, Lars and {Somerville}, Rachel S. and {Evans}, Analis Eolyn},
        title = "{Introducing the BRAHMA simulation suite: signatures of low-mass black hole seeding models in cosmological simulations}",
      journal = {\mnras},
         year = 2024,
        month = jul,
       volume = {531},
       number = {4},
        pages = {4311-4335},
          doi = {10.1093/mnras/stae1386},
archivePrefix = {arXiv},
       eprint = {2402.03626},
 primaryClass = {astro-ph.GA},
       adsurl = {https://ui.adsabs.harvard.edu/abs/2024MNRAS.531.4311B}
}

@ARTICLE{Shankar2010,
       author = {{Shankar}, Francesco and {Crocce}, Martin and {Miralda-Escud{\'e}}, Jordi and {Fosalba}, Pablo and {Weinberg}, David H.},
        title = "{On the Radiative Efficiencies, Eddington Ratios, and Duty Cycles of Luminous High-redshift Quasars}",
      journal = {\apj},
         year = 2010,
        month = jul,
       volume = {718},
       number = {1},
        pages = {231-250},
          doi = {10.1088/0004-637X/718/1/231},
archivePrefix = {arXiv},
       eprint = {0810.4919},
 primaryClass = {astro-ph},
       adsurl = {https://ui.adsabs.harvard.edu/abs/2010ApJ...718..231S}
}

@ARTICLE{Shankar2016,
       author = {{Shankar}, Francesco and {Bernardi}, Mariangela and {Sheth}, Ravi K. and {Ferrarese}, Laura and {Graham}, Alister W. and {Savorgnan}, Giulia and {Allevato}, Viola and {Marconi}, Alessandro and {L{\"a}sker}, Ronald and {Lapi}, Andrea},
        title = "{Selection bias in dynamically measured supermassive black hole samples: its consequences and the quest for the most fundamental relation}",
      journal = {\mnras},
         year = 2016,
        month = aug,
       volume = {460},
       number = {3},
        pages = {3119-3142},
          doi = {10.1093/mnras/stw678},
archivePrefix = {arXiv},
       eprint = {1603.01276},
 primaryClass = {astro-ph.GA},
       adsurl = {https://ui.adsabs.harvard.edu/abs/2016MNRAS.460.3119S}
}

@ARTICLE{Habouzit2017,
       author = {{Habouzit}, M{\'e}lanie and {Volonteri}, Marta and {Dubois}, Yohan},
        title = "{Blossoms from black hole seeds: properties and early growth regulated by supernova feedback}",
      journal = {\mnras},
         year = 2017,
        month = jul,
       volume = {468},
       number = {4},
        pages = {3935-3948},
          doi = {10.1093/mnras/stx666},
archivePrefix = {arXiv},
       eprint = {1605.09394},
 primaryClass = {astro-ph.GA},
       adsurl = {https://ui.adsabs.harvard.edu/abs/2017MNRAS.468.3935H}
}

@ARTICLE{Haiman2001,
       author = {{Haiman}, Zolt{\'a}n and {Loeb}, Abraham},
        title = "{What Is the Highest Plausible Redshift of Luminous Quasars?}",
      journal = {\apj},
         year = 2001,
        month = may,
       volume = {552},
       number = {2},
        pages = {459-463},
          doi = {10.1086/320586},
archivePrefix = {arXiv},
       eprint = {astro-ph/0011529},
 primaryClass = {astro-ph},
       adsurl = {https://ui.adsabs.harvard.edu/abs/2001ApJ...552..459H}
}

@ARTICLE{Sassano2023,
       author = {{Sassano}, Federica and {Capelo}, Pedro R. and {Mayer}, Lucio and {Schneider}, Raffaella and {Valiante}, Rosa},
        title = "{Super-critical accretion of medium-weight seed black holes in gaseous proto-galactic nuclei}",
      journal = {\mnras},
         year = 2023,
        month = feb,
       volume = {519},
       number = {2},
        pages = {1837-1855},
          doi = {10.1093/mnras/stac3608},
archivePrefix = {arXiv},
       eprint = {2204.10330},
 primaryClass = {astro-ph.GA},
       adsurl = {https://ui.adsabs.harvard.edu/abs/2023MNRAS.519.1837S}
}

@ARTICLE{Trinca2022,
       author = {{Trinca}, Alessandro and {Schneider}, Raffaella and {Valiante}, Rosa and {Graziani}, Luca and {Zappacosta}, Luca and {Shankar}, Francesco},
        title = "{The low-end of the black hole mass function at cosmic dawn}",
      journal = {\mnras},
         year = 2022,
        month = mar,
       volume = {511},
       number = {1},
        pages = {616-640},
          doi = {10.1093/mnras/stac062},
archivePrefix = {arXiv},
       eprint = {2201.02630},
 primaryClass = {astro-ph.GA},
       adsurl = {https://ui.adsabs.harvard.edu/abs/2022MNRAS.511..616T}
}

@ARTICLE{Schneider2023,
       author = {{Schneider}, Raffaella and {Valiante}, Rosa and {Trinca}, Alessandro and {Graziani}, Luca and {Volonteri}, Marta and {Maiolino}, Roberto},
        title = "{Are we surprised to find SMBHs with JWST at z {\ensuremath{\geq}} 9?}",
      journal = {\mnras},
         year = 2023,
        month = dec,
       volume = {526},
       number = {3},
        pages = {3250-3261},
          doi = {10.1093/mnras/stad2503},
archivePrefix = {arXiv},
       eprint = {2305.12504},
 primaryClass = {astro-ph.GA},
       adsurl = {https://ui.adsabs.harvard.edu/abs/2023MNRAS.526.3250S}
}

@ARTICLE{Dayal2019,
       author = {{Dayal}, Pratika and {Rossi}, Elena M. and {Shiralilou}, Banafsheh and {Piana}, Olmo and {Choudhury}, Tirthankar Roy and {Volonteri}, Marta},
        title = "{The hierarchical assembly of galaxies and black holes in the first billion years: predictions for the era of gravitational wave astronomy}",
      journal = {\mnras},
         year = 2019,
        month = jun,
       volume = {486},
       number = {2},
        pages = {2336-2350},
          doi = {10.1093/mnras/stz897},
archivePrefix = {arXiv},
       eprint = {1810.11033},
 primaryClass = {astro-ph.GA},
       adsurl = {https://ui.adsabs.harvard.edu/abs/2019MNRAS.486.2336D}
}

@ARTICLE{Dayal2024,
       author = {{Dayal}, Pratika},
        title = "{Exploring a primordial solution for early black holes detected with JWST}",
      journal = {\aap},
         year = 2024,
        month = oct,
       volume = {690},
          eid = {A182},
        pages = {A182},
          doi = {10.1051/0004-6361/202451481},
archivePrefix = {arXiv},
       eprint = {2407.07162},
 primaryClass = {astro-ph.GA},
       adsurl = {https://ui.adsabs.harvard.edu/abs/2024A&A...690A.182D}
}

@ARTICLE{Hawking1971,
       author = {{Hawking}, Stephen},
        title = "{Gravitationally collapsed objects of very low mass}",
      journal = {\mnras},
         year = 1971,
        month = jan,
       volume = {152},
        pages = {75},
          doi = {10.1093/mnras/152.1.75},
       adsurl = {https://ui.adsabs.harvard.edu/abs/1971MNRAS.152...75H}
}

@ARTICLE{Singh2026,
       author = {{Singh}, Jasbir and {Severgnini}, Paola and {Cammelli}, Vieri and {De Rosa}, Alessandra and {Vignali}, Cristian and {Rigamonti}, Fabio and {Valiante}, Rosa and {Monaco}, Pierluigi and {Tan}, Jonathan C. and {Battistini}, Lorenzo and {Della Ceca}, Roberto and {Harms}, Jan and {Parvatikar}, Manali},
        title = "{Black hole merger rates for LISA and LGWA from semi-analytical modelling of light seeds}",
      journal = {\aap},
         year = 2026,
        month = feb,
       volume = {706},
          eid = {A196},
        pages = {A196},
          doi = {10.1051/0004-6361/202556833},
archivePrefix = {arXiv},
       eprint = {2512.06094},
 primaryClass = {astro-ph.CO},
       adsurl = {https://ui.adsabs.harvard.edu/abs/2026A&A...706A.196S}
}

@ARTICLE{Cammelli2025,
       author = {{Cammelli}, Vieri and {Monaco}, Pierluigi and {Tan}, Jonathan C. and {Singh}, Jasbir and {Fontanot}, Fabio and {De Lucia}, Gabriella and {Hirschmann}, Michaela and {Xie}, Lizhi},
        title = "{The formation of supermassive black holes from Population III.1 seeds. III. Galaxy evolution and black hole growth from semi-analytic modelling}",
      journal = {\mnras},
         year = 2025,
        month = jan,
       volume = {536},
       number = {1},
        pages = {851-870},
          doi = {10.1093/mnras/stae2663},
archivePrefix = {arXiv},
       eprint = {2407.09949},
 primaryClass = {astro-ph.GA},
       adsurl = {https://ui.adsabs.harvard.edu/abs/2025MNRAS.536..851C}
}

@ARTICLE{Regan2014,
       author = {{Regan}, John A. and {Johansson}, Peter H. and {Wise}, John H.},
        title = "{The Direct Collapse of a Massive Black Hole Seed under the Influence of an Anisotropic Lyman-Werner Source}",
      journal = {\apj},
         year = 2014,
        month = nov,
       volume = {795},
       number = {2},
          eid = {137},
        pages = {137},
          doi = {10.1088/0004-637X/795/2/137},
archivePrefix = {arXiv},
       eprint = {1407.4472},
 primaryClass = {astro-ph.GA},
       adsurl = {https://ui.adsabs.harvard.edu/abs/2014ApJ...795..137R}
}

@ARTICLE{Banados2016,
       author = {{Ba{\~n}ados}, E. and {Venemans}, B.~P. and {Decarli}, R. and {Farina}, E.~P. and {Mazzucchelli}, C. and {Walter}, F. and {Fan}, X. and {Stern}, D. and {Schlafly}, E. and {Chambers}, K.~C. and {Rix}, H.-W. and {Jiang}, L. and {McGreer}, I. and {Simcoe}, R. and {Wang}, F. and {Yang}, J. and {Morganson}, E. and {De Rosa}, G. and {Greiner}, J. and {Balokovi{\'c}}, M. and {Burgett}, W.~S. and {Cooper}, T. and {Draper}, P.~W. and {Flewelling}, H. and {Hodapp}, K.~W. and {Jun}, H.~D. and {Kaiser}, N. and {Kudritzki}, R.-P. and {Magnier}, E.~A. and {Metcalfe}, N. and {Miller}, D. and {Schindler}, J.-T. and {Tonry}, J.~L. and {Wainscoat}, R.~J. and {Waters}, C. and {Yang}, Q.},
        title = "{The Pan-STARRS1 Distant z > 5.6 Quasar Survey: More than 100 Quasars within the First Gyr of the Universe}",
      journal = {\apjs},
         year = 2016,
        month = nov,
       volume = {227},
       number = {1},
          eid = {11},
        pages = {11},
          doi = {10.3847/0067-0049/227/1/11},
archivePrefix = {arXiv},
       eprint = {1608.03279},
 primaryClass = {astro-ph.GA},
       adsurl = {https://ui.adsabs.harvard.edu/abs/2016ApJS..227...11B}
}

@ARTICLE{Schechter2025,
       author = {{Schechter}, Aimee L. and {Genel}, Shy and {Terrazas}, Bryan and {Comerford}, Julia M. and {Hartley}, Abigail and {Somerville}, Rachel S. and {Nevin}, Rebecca and {Simon}, Joseph and {Nelson}, Erica},
        title = "{Enhanced Star Formation and Black Hole Accretion Rates in Galaxy Mergers in IllustrisTNG50}",
      journal = {\apj},
         year = 2025,
        month = aug,
       volume = {989},
       number = {2},
          eid = {149},
        pages = {149},
          doi = {10.3847/1538-4357/ade791},
archivePrefix = {arXiv},
       eprint = {2507.01092},
 primaryClass = {astro-ph.GA},
       adsurl = {https://ui.adsabs.harvard.edu/abs/2025ApJ...989..149S}
}

@ARTICLE{Capelo2015,
       author = {{Capelo}, Pedro R. and {Volonteri}, Marta and {Dotti}, Massimo and {Bellovary}, Jillian M. and {Mayer}, Lucio and {Governato}, Fabio},
        title = "{Growth and activity of black holes in galaxy mergers with varying mass ratios}",
      journal = {\mnras},
         year = 2015,
        month = mar,
       volume = {447},
       number = {3},
        pages = {2123-2143},
          doi = {10.1093/mnras/stu2500},
archivePrefix = {arXiv},
       eprint = {1409.0004},
 primaryClass = {astro-ph.GA},
       adsurl = {https://ui.adsabs.harvard.edu/abs/2015MNRAS.447.2123C}
}

@ARTICLE{Massonneau2023,
       author = {{Massonneau}, Warren and {Volonteri}, Marta and {Dubois}, Yohan and {Beckmann}, Ricarda S.},
        title = "{How the super-Eddington regime regulates black hole growth in high-redshift galaxies}",
      journal = {\aap},
         year = 2023,
        month = feb,
       volume = {670},
          eid = {A180},
        pages = {A180},
          doi = {10.1051/0004-6361/202243170},
archivePrefix = {arXiv},
       eprint = {2201.08766},
 primaryClass = {astro-ph.GA},
       adsurl = {https://ui.adsabs.harvard.edu/abs/2023A&A...670A.180M}
}

@ARTICLE{Labbe2025,
       author = {{Labbe}, Ivo and {Greene}, Jenny E. and {Bezanson}, Rachel and {Fujimoto}, Seiji and {Furtak}, Lukas J. and {Goulding}, Andy D. and {Matthee}, Jorryt and {Naidu}, Rohan P. and {Oesch}, Pascal A. and {Atek}, Hakim and {Brammer}, Gabriel and {Chemerynska}, Iryna and {Coe}, Dan and {Cutler}, Sam E. and {Dayal}, Pratika and {Feldmann}, Robert and {Franx}, Marijn and {Glazebrook}, Karl and {Leja}, Joel and {Maseda}, Michael and {Marchesini}, Danilo and {Nanayakkara}, Themiya and {Nelson}, Erica J. and {Pan}, Richard and {Papovich}, Casey and {Price}, Sedona H. and {Suess}, Katherine A. and {Wang}, Bingjie and {Weaver}, John R. and {Whitaker}, Katherine E. and {Williams}, Christina C. and {Zitrin}, Adi},
        title = "{UNCOVER: Candidate Red Active Galactic Nuclei at 3 < z < 7 with JWST and ALMA}",
      journal = {\apj},
         year = 2025,
        month = jan,
       volume = {978},
       number = {1},
          eid = {92},
        pages = {92},
          doi = {10.3847/1538-4357/ad3551},
archivePrefix = {arXiv},
       eprint = {2306.07320},
 primaryClass = {astro-ph.GA},
       adsurl = {https://ui.adsabs.harvard.edu/abs/2025ApJ...978...92L}
}

@ARTICLE{Prole2024,
       author = {{Prole}, Lewis R. and {Regan}, John A. and {Whalen}, Daniel J. and {Glover}, Simon C.~O. and {Klessen}, Ralf S.},
        title = "{Halo mergers enhance the growth of massive black hole seeds}",
      journal = {\aap},
         year = 2024,
        month = dec,
       volume = {692},
          eid = {A213},
        pages = {A213},
          doi = {10.1051/0004-6361/202452486},
archivePrefix = {arXiv},
       eprint = {2410.06141},
 primaryClass = {astro-ph.GA},
       adsurl = {https://ui.adsabs.harvard.edu/abs/2024A&A...692A.213P}
}

@ARTICLE{Fei2025,
       author = {{Fei}, Qinyue and {Fujimoto}, Seiji and {Naidu}, Rohan P. and {Chisholm}, John and {Atek}, Hakim and {Brammer}, Gabriel and {Asada}, Yoshihisa and {Berg}, Danielle A. and {Bromm}, Volker and {Furtak}, Lukas J. and {Greene}, Jenny E. and {Hsiao}, Tiger Yu-Yang and {Jeon}, Junehyoung and {Kokorev}, Vasily and {Matthee}, Jorryt and {Natarajan}, Priyamvada and {Pan}, Richard and {Richard}, Johan and {Saldana-Lopez}, Alberto and {Schaerer}, Daniel and {Volonteri}, Marta and {Zitrin}, Adi},
        title = "{A GLIMPSE of Intermediate Mass Black Holes in the Epoch of Reionization: Witnessing the Descendants of Direct Collapse?}",
      journal = {\apj},
         year = 2026,
        month = jun,
       volume = {1003},
       number = {2},
          eid = {244},
        pages = {244},
          doi = {10.3847/1538-4357/ae6248},
archivePrefix = {arXiv},
       eprint = {2509.20452},
 primaryClass = {astro-ph.GA},
       adsurl = {https://ui.adsabs.harvard.edu/abs/2026ApJ..1003..244F}
}

@ARTICLE{Maiolino2025a,
       author = {{Maiolino}, Roberto and {Risaliti}, Guido and {Signorini}, Matilde and {Trefoloni}, Bartolomeo and {Juod{\v{z}}balis}, Ignas and {Scholtz}, Jan and {{\"U}bler}, Hannah and {D'Eugenio}, Francesco and {Carniani}, Stefano and {Fabian}, Andy and {Ji}, Xihan and {Mazzolari}, Giovanni and {Bertola}, Elena and {Brusa}, Marcella and {Bunker}, Andrew J. and {Charlot}, Stephane and {Comastri}, Andrea and {Cresci}, Giovanni and {DeCoursey}, Christa Noel and {Egami}, Eiichi and {Fiore}, Fabrizio and {Gilli}, Roberto and {Perna}, Michele and {Tacchella}, Sandro and {Venturi}, Giacomo},
        title = "{JWST meets Chandra: a large population of Compton thick, feedback-free, and intrinsically X-ray weak AGN, with a sprinkle of SNe}",
      journal = {\mnras},
         year = 2025,
        month = apr,
       volume = {538},
       number = {3},
        pages = {1921-1943},
          doi = {10.1093/mnras/staf359},
archivePrefix = {arXiv},
       eprint = {2405.00504},
 primaryClass = {astro-ph.GA},
       adsurl = {https://ui.adsabs.harvard.edu/abs/2025MNRAS.538.1921M}
}

@ARTICLE{Duras2020,
       author = {{Duras}, F. and {Bongiorno}, A. and {Ricci}, F. and {Piconcelli}, E. and {Shankar}, F. and {Lusso}, E. and {Bianchi}, S. and {Fiore}, F. and {Maiolino}, R. and {Marconi}, A. and {Onori}, F. and {Sani}, E. and {Schneider}, R. and {Vignali}, C. and {La Franca}, F.},
        title = "{Universal bolometric corrections for active galactic nuclei over seven luminosity decades}",
      journal = {\aap},
         year = 2020,
        month = apr,
       volume = {636},
          eid = {A73},
        pages = {A73},
          doi = {10.1051/0004-6361/201936817},
archivePrefix = {arXiv},
       eprint = {2001.09984},
 primaryClass = {astro-ph.GA},
       adsurl = {https://ui.adsabs.harvard.edu/abs/2020A&A...636A..73D}
}

@ARTICLE{Bulichi2026,
       author = {{Bulichi}, Teodora-Elena and {Leung}, Gene C.~K. and {Eilers}, Anna-Christina and {Perez-Gonzalez}, Pablo G. and {Barro}, Guillermo and {Finkelstein}, Steven L. and {Bagley}, Micaela B. and {Koekemoer}, Anton M. and {Backhaus}, Bren E. and {Dickinson}, Mark and {Grogin}, Norman A. and {Kocevski}, Dale D. and {Lucas}, Ray A. and {Pacucci}, Fabio and {Pirzkal}, Nor and {Pizzati}, Elia and {Schindler}, Jan-Torge and {Traina}, Alberto and {Yang}, Guang},
        title = "{MEOW: The increase in the obscured AGN fraction in mid-infrared from 0 < z < 6 with JWST MIRI}",
      journal = {arXiv e-prints},
         year = 2026,
        month = mar,
          eid = {arXiv:2603.22393},
        pages = {arXiv:2603.22393},
          doi = {10.48550/arXiv.2603.22393},
archivePrefix = {arXiv},
       eprint = {2603.22393},
 primaryClass = {astro-ph.GA},
       adsurl = {https://ui.adsabs.harvard.edu/abs/2026arXiv260322393B}
}

@ARTICLE{Cacere-Burgos2026,
       author = {{C{\'a}ceres-Burgos}, P.~F.~V. and {Dayal}, P. and {Lira}, P. and {Mauerhofer}, V. and {Pratama}, F.~P. and {Trebitsch}, M.},
        title = "{Black hole merger rates in the first billion years in light of JWST data}",
      journal = {\aap},
         year = 2026,
        month = mar,
       volume = {707},
          eid = {A360},
        pages = {A360},
          doi = {10.1051/0004-6361/202556153},
archivePrefix = {arXiv},
       eprint = {2511.20414},
 primaryClass = {astro-ph.GA},
       adsurl = {https://ui.adsabs.harvard.edu/abs/2026A&A...707A.360C}
}

@ARTICLE{Dsilva2025,
       author = {{D'Silva}, Jordan C.~J. and {Driver}, Simon P. and {Lagos}, Claudia D.~P. and {Robotham}, Aaron S.~G. and {Adams}, Nathan J. and {Conselice}, Christopher J. and {Frye}, Brenda and {Hathi}, Nimish P. and {Harvey}, Thomas and {Koekemoer}, Anton M. and {Ortiz}, III, Rafael and {Ricotti}, Massimo and {Robertson}, Clayton and {Silver}, Ross M. and {Wilkins}, Stephen M. and {Willmer}, Christopher N.~A. and {Windhorst}, Rogier A. and {Cohen}, Seth H. and {Jansen}, Rolf A. and {Summers}, Jake and {Coe}, Dan and {Grogin}, Norman A. and {Marshall}, Madeline A. and {Pirzkal}, Nor and {Ryan}, Jr., Russell E. and {Yan}, Haojing},
        title = "{Dissecting Reionization with the Cosmic Star Formation and Active Galactic Nuclei Luminosity History}",
      journal = {\apj},
         year = 2025,
        month = dec,
       volume = {995},
       number = {1},
          eid = {93},
        pages = {93},
          doi = {10.3847/1538-4357/ae17b9},
archivePrefix = {arXiv},
       eprint = {2507.16112},
 primaryClass = {astro-ph.GA},
       adsurl = {https://ui.adsabs.harvard.edu/abs/2025ApJ...995...93D}
}

@article{numpy_harris2020,
  title={Array programming with NumPy},
  author={Harris, Charles R and Millman, K Jarrod and Van Der Walt, St{\'e}fan J and Gommers, Ralf and Virtanen, Pauli and Cournapeau, David and Wieser, Eric and Taylor, Julian and Berg, Sebastian and Smith, Nathaniel J and others},
  journal={nature},
  volume={585},
  number={7825},
  pages={357--362},
  year={2020},
  publisher={Nature Publishing Group UK London}
}

@article{scipy_virtanen2020,
  title={SciPy 1.0: fundamental algorithms for scientific computing in Python},
  author={Virtanen, Pauli and Gommers, Ralf and Oliphant, Travis E and Haberland, Matt and Reddy, Tyler and Cournapeau, David and Burovski, Evgeni and Peterson, Pearu and Weckesser, Warren and Bright, Jonathan and others},
  journal={Nature methods},
  volume={17},
  number={3},
  pages={261--272},
  year={2020},
  publisher={Nature Publishing Group US New York}
}

@article{matplotlib_hunter2007,
  title={Matplotlib: A 2D graphics environment},
  author={Hunter, John D},
  journal={Computing in science \& engineering},
  volume={9},
  number={3},
  pages={90--95},
  year={2007},
  publisher={IEEE}
}

@article{numba_lam2015,
  title = {Numba: A LLVM-based Python JIT Compiler},
  author = {Lam, Siu Kwan and Pitrou, Antoine and Seibert, Stanley},
  booktitle = {Proceedings of the Second Workshop on the LLVM Compiler Infrastructure in HPC},
  pages = {1--6},
  year = {2015},
  publisher = {Association for Computing Machinery},
  address = {New York, NY, USA},
  doi = {10.1145/2833157.2833162},
  isbn = {978-1-4503-4005-2}
}

@article{corner_foreman2016,
  title={corner. py: Scatterplot matrices in Python.},
  author={Foreman-Mackey, Daniel and others},
  journal={J. Open Source Softw.},
  volume={1},
  number={2},
  pages={24},
  year={2016}
}

@article{pymultinest_buchner2016,
  title={PyMultiNest: Python interface for MultiNest},
  author={Buchner, Johannes},
  journal={Astrophysics Source Code Library},
  pages={ascl--1606},
  year={2016}
}

@article{astropy2018,
  title={The astropy project: Building an open-science project and status of the v2. 0 core package},
  author={Astropy Collaboration and Price-Whelan, a AM and Sip{\H{o}}cz, BM and G{\"u}nther, HM and Lim, PL and Crawford, SMea and Conseil, S and Shupe, DL and Craig, MW and Dencheva, N and others},
  journal={The Astronomical Journal},
  volume={156},
  number={3},
  pages={123},
  year={2018},
  publisher={The American Astronomical Society}
}

@book{python_van1995,
  title={Python reference manual},
  author={Van Rossum, Guido and Drake, Fred L and others},
  volume={111},
  year={1995},
  publisher={Centrum voor Wiskunde en Informatica Amsterdam}
}

@ARTICLE{Kelly2013,
       author = {{Kelly}, Brandon C. and {Shen}, Yue},
        title = "{The Demographics of Broad-line Quasars in the Mass-Luminosity Plane. II. Black Hole Mass and Eddington Ratio Functions}",
      journal = {\apj},
         year = 2013,
        month = feb,
       volume = {764},
       number = {1},
          eid = {45},
        pages = {45},
          doi = {10.1088/0004-637X/764/1/45},
archivePrefix = {arXiv},
       eprint = {1209.0477},
 primaryClass = {astro-ph.CO},
       adsurl = {https://ui.adsabs.harvard.edu/abs/2013ApJ...764...45K}
}

@ARTICLE{Ananna2022,
       author = {{Ananna}, Tonima Tasnim and {Urry}, C. Megan and {Ricci}, Claudio and {Natarajan}, Priyamvada and {Hickox}, Ryan C. and {Trakhtenbrot}, Benny and {Treister}, Ezequiel and {Weigel}, Anna K. and {Ueda}, Yoshihiro and {Koss}, Michael J. and {Bauer}, F.~E. and {Temple}, Matthew J. and {Balokovi{\'c}}, Mislav and {Mushotzky}, Richard and {Auge}, Connor and {Sanders}, David B. and {Kakkad}, Darshan and {Sartori}, Lia F. and {Marchesi}, Stefano and {Harrison}, Fiona and {Stern}, Daniel and {Oh}, Kyuseok and {Caglar}, Turgay and {Powell}, Meredith C. and {Podjed}, Stephanie A. and {Mej{\'\i}a-Restrepo}, Julian E.},
        title = "{Probing the Structure and Evolution of BASS Active Galactic Nuclei through Eddington Ratios}",
      journal = {\apjl},
         year = 2022,
        month = nov,
       volume = {939},
       number = {1},
          eid = {L13},
        pages = {L13},
          doi = {10.3847/2041-8213/ac9979},
archivePrefix = {arXiv},
       eprint = {2210.08401},
 primaryClass = {astro-ph.GA},
       adsurl = {https://ui.adsabs.harvard.edu/abs/2022ApJ...939L..13A}
}

@ARTICLE{Schulze2015,
       author = {{Schulze}, A. and {Bongiorno}, A. and {Gavignaud}, I. and {Schramm}, M. and {Silverman}, J. and {Merloni}, A. and {Zamorani}, G. and {Hirschmann}, M. and {Mainieri}, V. and {Wisotzki}, L. and {Shankar}, F. and {Fiore}, F. and {Koekemoer}, A.~M. and {Temporin}, G.},
        title = "{The cosmic growth of the active black hole population at 1 <z <2 in zCOSMOS, VVDS and SDSS}",
      journal = {\mnras},
         year = 2015,
        month = mar,
       volume = {447},
       number = {3},
        pages = {2085-2111},
          doi = {10.1093/mnras/stu2549},
archivePrefix = {arXiv},
       eprint = {1412.0754},
 primaryClass = {astro-ph.GA},
       adsurl = {https://ui.adsabs.harvard.edu/abs/2015MNRAS.447.2085S}
}

@ARTICLE{Fan2001,
       author = {{Fan}, Xiaohui and {Narayanan}, Vijay K. and {Lupton}, Robert H. and {Strauss}, Michael A. and {Knapp}, Gillian R. and {Becker}, Robert H. and {White}, Richard L. and {Pentericci}, Laura and {Leggett}, S.~K. and {Haiman}, Zolt{\'a}n and {Gunn}, James E. and {Ivezi{\'c}}, {\v{Z}}eljko and {Schneider}, Donald P. and {Anderson}, Scott F. and {Brinkmann}, J. and {Bahcall}, Neta A. and {Connolly}, Andrew J. and {Csabai}, Istv{\'a}n and {Doi}, Mamoru and {Fukugita}, Masataka and {Geballe}, Tom and {Grebel}, Eva K. and {Harbeck}, Daniel and {Hennessy}, Gregory and {Lamb}, Don Q. and {Miknaitis}, Gajus and {Munn}, Jeffrey A. and {Nichol}, Robert and {Okamura}, Sadanori and {Pier}, Jeffrey R. and {Prada}, Francisco and {Richards}, Gordon T. and {Szalay}, Alex and {York}, Donald G.},
        title = "{A Survey of z>5.8 Quasars in the Sloan Digital Sky Survey. I. Discovery of Three New Quasars and the Spatial Density of Luminous Quasars at z\raisebox{-0.5ex}\textasciitilde6}",
      journal = {\aj},
         year = 2001,
        month = dec,
       volume = {122},
       number = {6},
        pages = {2833-2849},
          doi = {10.1086/324111},
archivePrefix = {arXiv},
       eprint = {astro-ph/0108063},
 primaryClass = {astro-ph},
       adsurl = {https://ui.adsabs.harvard.edu/abs/2001AJ....122.2833F}
}

@ARTICLE{Zana2026,
       author = {{Zana}, Tommaso and {Capelo}, Pedro R. and {Boresta}, Mairo and {Schneider}, Raffaella and {Lupi}, Alessandro and {Trinca}, Alessandro and {Mayer}, Lucio and {Valiante}, Rosa and {Graziani}, Luca},
        title = "{Super-Eddington accretion in protogalactic cores}",
      journal = {\aap},
         year = 2026,
        month = mar,
       volume = {708},
          eid = {A7},
        pages = {A7},
          doi = {10.1051/0004-6361/202557006},
archivePrefix = {arXiv},
       eprint = {2508.21114},
 primaryClass = {astro-ph.GA},
       adsurl = {https://ui.adsabs.harvard.edu/abs/2026A&A...708A...7Z}
}

@ARTICLE{Herrera-Camus2026,
       author = {{Herrera-Camus}, Rodrigo and {F{\"o}rster Schreiber}, Natascha M. and {Vallini}, Livia and {Bouwens}, Rychard and {Silverman}, John D.},
        title = "{The early Universe with JWST and ALMA}",
      journal = {Nature Astronomy},
         year = 2026,
        month = jan,
       volume = {10},
        pages = {34-41},
          doi = {10.1038/s41550-025-02726-0},
archivePrefix = {arXiv},
       eprint = {2601.04314},
 primaryClass = {astro-ph.GA},
       adsurl = {https://ui.adsabs.harvard.edu/abs/2026NatAs..10...34H}
}

@ARTICLE{Williams2023,
       author = {{Williams}, Hayley and {Kelly}, Patrick L. and {Chen}, Wenlei and {Brammer}, Gabriel and {Zitrin}, Adi and {Treu}, Tommaso and {Scarlata}, Claudia and {Koekemoer}, Anton M. and {Oguri}, Masamune and {Lin}, Yu-Heng and {Diego}, Jose M. and {Nonino}, Mario and {Hjorth}, Jens and {Langeroodi}, Danial and {Broadhurst}, Tom and {Rogers}, Noah and {Perez-Fournon}, Ismael and {Foley}, Ryan J. and {Jha}, Saurabh and {Filippenko}, Alexei V. and {Strolger}, Lou and {Pierel}, Justin and {Poidevin}, Frederick and {Yang}, Lilan},
        title = "{A magnified compact galaxy at redshift 9.51 with strong nebular emission lines}",
      journal = {Science},
         year = 2023,
        month = apr,
       volume = {380},
       number = {6643},
        pages = {416-420},
          doi = {10.1126/science.adf5307},
archivePrefix = {arXiv},
       eprint = {2210.15699},
 primaryClass = {astro-ph.GA},
       adsurl = {https://ui.adsabs.harvard.edu/abs/2023Sci...380..416W}
}

@ARTICLE{Miller2015,
       author = {{Miller}, Brendan P. and {Gallo}, Elena and {Greene}, Jenny E. and {Kelly}, Brandon C. and {Treu}, Tommaso and {Woo}, Jong-Hak and {Baldassare}, Vivienne},
        title = "{X-Ray Constraints on the Local Supermassive Black Hole Occupation Fraction}",
      journal = {\apj},
         year = 2015,
        month = jan,
       volume = {799},
       number = {1},
          eid = {98},
        pages = {98},
          doi = {10.1088/0004-637X/799/1/98},
archivePrefix = {arXiv},
       eprint = {1403.4246},
 primaryClass = {astro-ph.GA},
       adsurl = {https://ui.adsabs.harvard.edu/abs/2015ApJ...799...98M}
}

@ARTICLE{Burke2025,
       author = {{Burke}, Colin J. and {Natarajan}, Priyamvada and {Baldassare}, Vivienne F. and {Geha}, Marla},
        title = "{Multiwavelength Constraints on the Local Black Hole Occupation Fraction}",
      journal = {\apj},
         year = 2025,
        month = jan,
       volume = {978},
       number = {1},
          eid = {77},
        pages = {77},
          doi = {10.3847/1538-4357/ad94d9},
archivePrefix = {arXiv},
       eprint = {2410.11177},
 primaryClass = {astro-ph.GA},
       adsurl = {https://ui.adsabs.harvard.edu/abs/2025ApJ...978...77B}
}

@ARTICLE{Tremmel2024,
       author = {{Tremmel}, Michael and {Ricarte}, Angelo and {Natarajan}, Priyamvada and {Bellovary}, Jillian and {Sharma}, Ray and {Quinn}, Thomas R.},
        title = "{An Enhanced Massive Black Hole Occupation Fraction Predicted in Cluster Dwarf Galaxies}",
      journal = {The Open Journal of Astrophysics},
         year = 2024,
        month = apr,
       volume = {7},
          eid = {26},
        pages = {26},
          doi = {10.33232/001c.116617},
archivePrefix = {arXiv},
       eprint = {2306.12813},
 primaryClass = {astro-ph.GA},
       adsurl = {https://ui.adsabs.harvard.edu/abs/2024OJAp....7E..26T}
}

@ARTICLE{Yuan2014,
       author = {{Yuan}, Feng and {Narayan}, Ramesh},
        title = "{Hot Accretion Flows Around Black Holes}",
      journal = {\araa},
         year = 2014,
        month = aug,
       volume = {52},
        pages = {529-588},
          doi = {10.1146/annurev-astro-082812-141003},
archivePrefix = {arXiv},
       eprint = {1401.0586},
 primaryClass = {astro-ph.HE},
       adsurl = {https://ui.adsabs.harvard.edu/abs/2014ARA&A..52..529Y}
}

@ARTICLE{Narayan1995,
       author = {{Narayan}, Ramesh and {Yi}, Insu},
        title = "{Advection-dominated Accretion: Underfed Black Holes and Neutron Stars}",
      journal = {\apj},
         year = 1995,
        month = oct,
       volume = {452},
        pages = {710},
          doi = {10.1086/176343},
archivePrefix = {arXiv},
       eprint = {astro-ph/9411059},
 primaryClass = {astro-ph},
       adsurl = {https://ui.adsabs.harvard.edu/abs/1995ApJ...452..710N}
}

@article{berti2008,
  title={Cosmological black hole spin evolution by mergers and accretion},
  author={Berti, Emanuele and Volonteri, Marta},
  journal={The Astrophysical Journal},
  volume={684},
  number={2},
  pages={822--828},
  year={2008}
}

@article{volonteri2005,
  title={The distribution and cosmic evolution of massive black hole spins},
  author={Volonteri, Marta and Madau, Piero and Quataert, Eliot and Rees, Martin J},
  journal={The Astrophysical Journal},
  volume={620},
  number={1},
  pages={69--77},
  year={2005}
}

@ARTICLE{Turk2011,
       author = {{Turk}, Matthew J. and {Smith}, Britton D. and {Oishi}, Jeffrey S. and {Skory}, Stephen and {Skillman}, Samuel W. and {Abel}, Tom and {Norman}, Michael L.},
        title = "{yt: A Multi-code Analysis Toolkit for Astrophysical Simulation Data}",
      journal = {\apjs},
         year = 2011,
        month = jan,
       volume = {192},
       number = {1},
          eid = {9},
        pages = {9},
          doi = {10.1088/0067-0049/192/1/9},
archivePrefix = {arXiv},
       eprint = {1011.3514},
 primaryClass = {astro-ph.IM},
       adsurl = {https://ui.adsabs.harvard.edu/abs/2011ApJS..192....9T}
}

@article{tagawa2020,
  title={Spin evolution of stellar-mass black hole binaries in active galactic nuclei},
  author={Tagawa, Hiromichi and Haiman, Zolt{\'a}n and Bartos, Imre and Kocsis, Bence},
  journal={The Astrophysical Journal},
  volume={899},
  number={1},
  pages={26},
  year={2020},
  publisher={The American Astronomical Society}
}
\label{lastpage}
\appendix

\section{Stellar mass-halo mass relation}\label{App:Halo_mass_stellar_mass}

In this work, we adopt the stellar mass--halo mass ($M_{\rm h}$--$M_\star$) relation from \citetalias{Behroozi2019}. The median stellar mass as a function of halo mass is parameterised as

\begin{equation}
    \mathrm{log} \left( \frac{M_{\star}}{M_{1}} \right) = \epsilon - \mathrm{log} (10^{-\alpha x} + 10^{-\beta x}) + \gamma \ \mathrm{exp} \left[ -0.5 \left( \frac{x}{\delta} \right)^2 \right],
\end{equation}
where $x \equiv \mathrm{log} \left(M_{\rm h}/M_{1} \right)$ and the redshift evolution of the characteristic halo mass is given by
\begin{equation}
    \mathrm{log} \left( \frac{M_{1}}{\mathrm{M}_\odot} \right) = M_{0} + M_{a} (a-1) - M_{\mathrm lna} \ \mathrm{ln}(a) + M_{z} z \,,
\end{equation}
where $a=(1+z)^{-1}$ is the cosmological scale factor. The remaining parameters evolve with redshift according to
\begin{subequations}
\begin{align}
    \epsilon = & \ \epsilon_{0} + \epsilon_{a} (a-1) - \epsilon_{\rm lna} \mathrm{ln}(a) + \epsilon_{z} z\\     
    \alpha = & \ \alpha_{0} + \alpha_{a} (a-1) - \alpha_{\rm lna} \mathrm{ln} (a) + \alpha_{z} z  \\
    \beta = & \ \beta_{0} + \beta_{a} (a-1) + \beta_{z} z \\
    \delta = & \ \delta_{0}\\ 
    \mathrm{log} (\gamma)  = & - 1.034 - 3.10 \ (a-1) - 1.055 \ z
\end{align}
\end{subequations}

The best-fit parameter values adopted from \citetalias{Behroozi2019} are $\epsilon_{0} = -1.435,\ \alpha_{lna} = -1.732,\ \epsilon_a = 1.831,\ \alpha_z = 0.178,\ \epsilon_{lna} = 1.368,\ \beta_0 = 0.482,\ \epsilon_z = -0.217,\ \beta_a = -0.841,\ M_0 = 12.035,\ \beta_z = -0.471,\ M_a = 4.556,\ \delta_0 = 0.411,\ M_{lna} = 4.417,\ \gamma_0 = -1.034,\ M_z = -0.731,\ \gamma_a = -3.10,\ \alpha_0 = 1.963,\ \gamma_z = -1.055,\ \alpha_a = -2.316 $.

\section{Comparison with the halo mass-stellar mass relation from \cite{Shuntov2025}}\label{appendix:Suntov_comparison}

To assess the impact of different stellar–halo mass relations on our results, we compare the \citetalias{Behroozi2019} relation, used in our likelihood function to convert halo mass to stellar mass, with the more recent \citetalias{Shuntov2025} calibration.

\begin{figure}[t]
    \hfill
    \includegraphics[width=\linewidth]{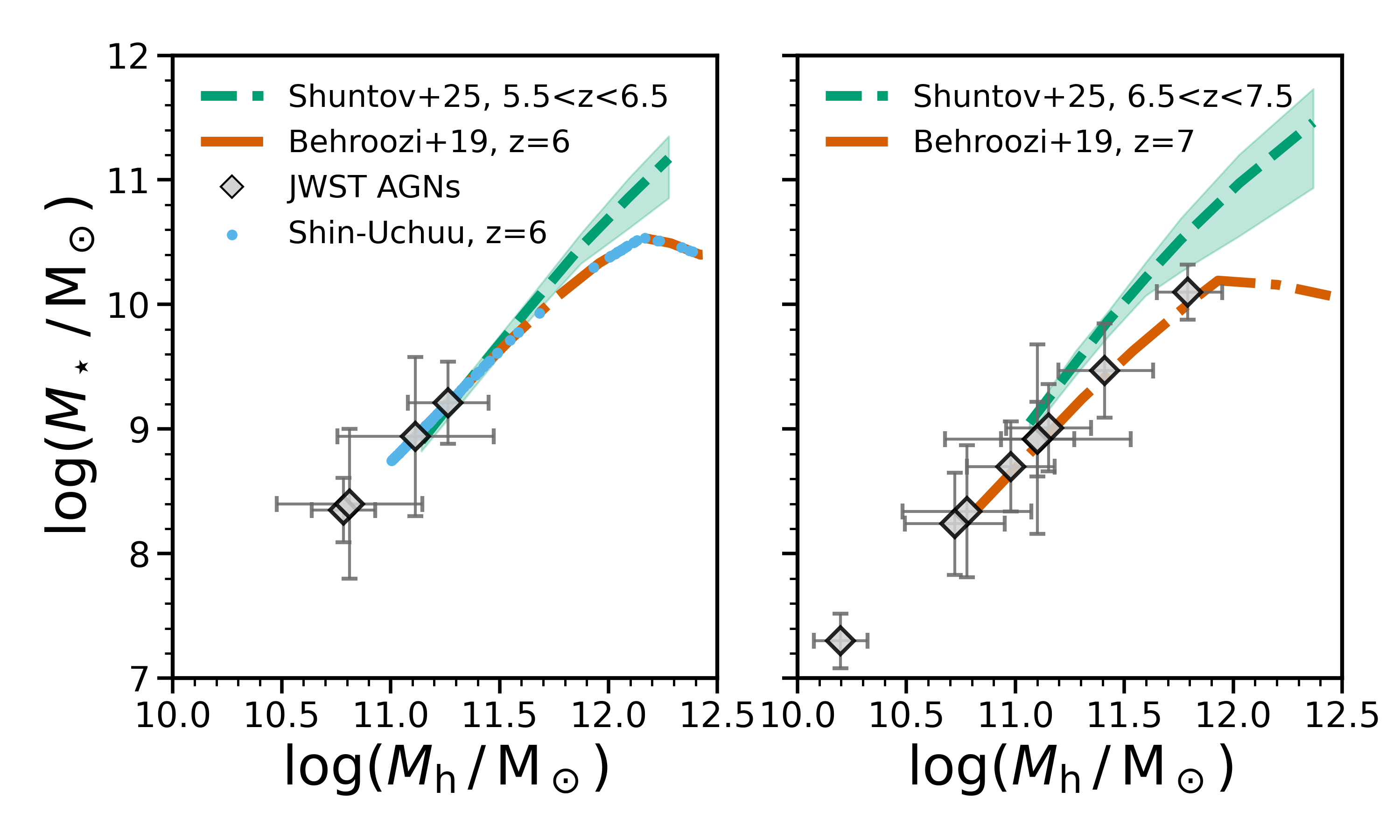}
    \caption{
    \textbf{Left panel}: the \cite{Shuntov2025} relation between host DM halo mass and stellar mass (cyan shaded region) is compared with the \citealt{Behroozi2019} relation (light brown dash-dotted line) at $5.5<z<6.5$. Blue points show the stellar mass converted to halo masses at $z=6$ for the {\it Shin-Uchuu} merger trees used in this work using \citet{Behroozi2019}.
    \textbf{Right panel}: \citet{Shuntov2025} relation at $6.5 < z < 7.5$, shown together with the \citet{Behroozi2019} and the JWST stellar mass constraints. For the JWST data, stellar masses are converted to halo masses using the \citealt{Behroozi2019} relation.
    \label{fig:Shuntov_comparison}
    }
\end{figure}

The left panel of Fig. \ref{fig:Shuntov_comparison} shows the \citetalias{Shuntov2025} relation (cyan shaded region) in the redshift range $5.5 < z < 6.5 $, together with the \citetalias{Behroozi2019} relation (brown dash-dotted line) and the halo masses from all 129 {\it Shin-Uchuu} merger trees used in this work (blue points). Across the halo‑mass range relevant for our analysis, the two relations are consistent within their respective $1\sigma$ uncertainties.

Moreover, the right panel of Fig. \ref{fig:Shuntov_comparison} shows the comparison of \citetalias{Shuntov2025} relation in the redshift range $6.5 < z < 7.5$ with the host galaxy stellar mass of JWST detected BHs considered in this work for $6.5<z<7.5$. In this redshift interval, the stellar and halo masses remain consistent within the respective $1\sigma$ uncertainties once observational errors are taken into account.

Moreover, two objects in our full sample lie below the lower stellar-mass limit probed by the Shin-Uchuu merger trees in their respective redshift bins: PRIMER-UDS-29881, in the $5.5<z<6.5$ bin (left panel Fig. \ref{fig:Shuntov_comparison}), with an estimated stellar mass of $\log(M_*/\rm M_\odot)\sim 8.35$, and Abell 2744-QSO1, in the $6.5<z<7.5$ bin (right panel Fig. \ref{fig:Shuntov_comparison}), with $\log(M_*/\rm M_\odot)\leq 7.3$. For these two objects, the inferred Eddington ratios are affected by the lower-mass limit of the available Shin-Uchuu merger trees. Since their stellar masses fall below the range probed by our models, the evidence peaks at the lowest available halo mass. If lower-mass merger trees were included, the evidence might favour even less massive haloes, in which black hole seeds form later and have less time to grow, requiring higher Eddington ratios to reach the observed black hole masses. Therefore, our current estimates may underestimate the Eddington ratios of these two objects. 

To assess the impact of these two sources on our population-level results, we repeated the scaling-relation analysis after excluding them from the sample. For all three seeding scenarios, the slopes and intercepts of the resulting $M_{\rm BH}-M_{\rm halo}$ relations remain consistent with the full-sample values within 1$\sigma$, while the inferred intrinsic scatter is unchanged at the quoted precision. The other scaling relations are also only marginally affected. We therefore conclude that the limited halo-mass coverage can bias the inferred properties of these two individual sources but does not significantly affect our population-level results.

\section{Scaling relations at $z\geq 6$}\label{Appendix:scaling_relation_z_gt_6}
\begin{figure*}

    \hfill
    \begin{subfigure}{\textwidth}
        \includegraphics[width=\linewidth]{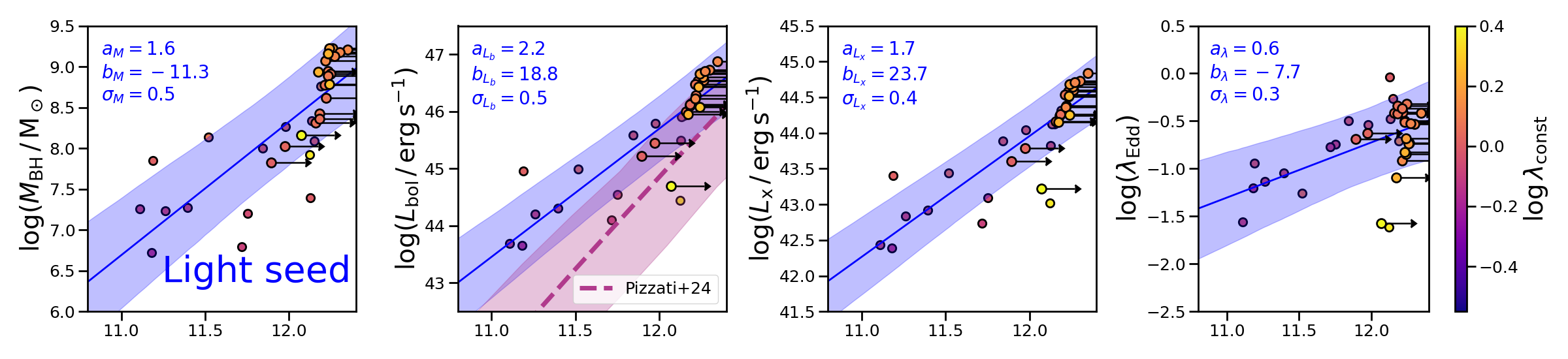}
    \end{subfigure}
    \newline
    \begin{subfigure}{\textwidth}
        \includegraphics[width=\linewidth]{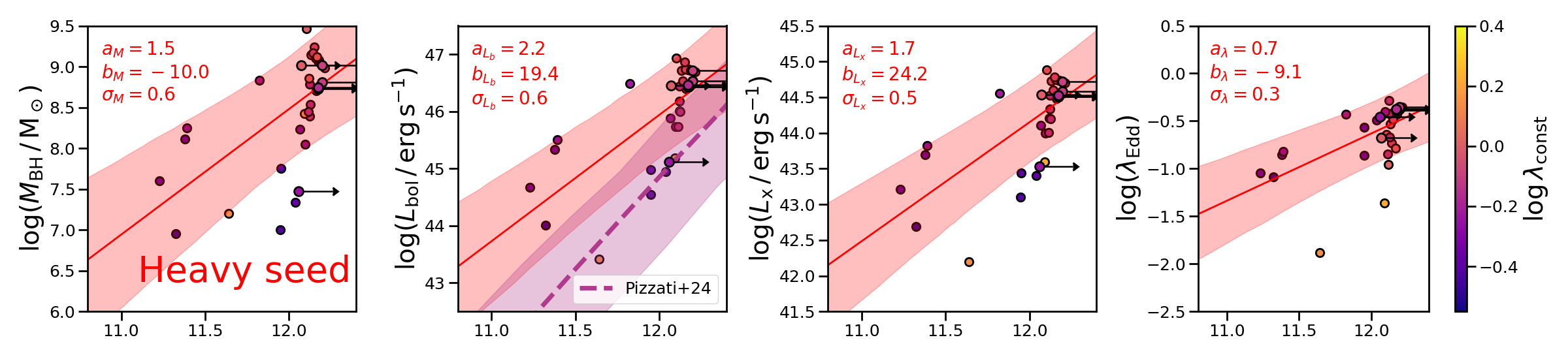}
    \end{subfigure}
    \hfill
    \begin{subfigure}{\textwidth}
        \includegraphics[width=\linewidth]{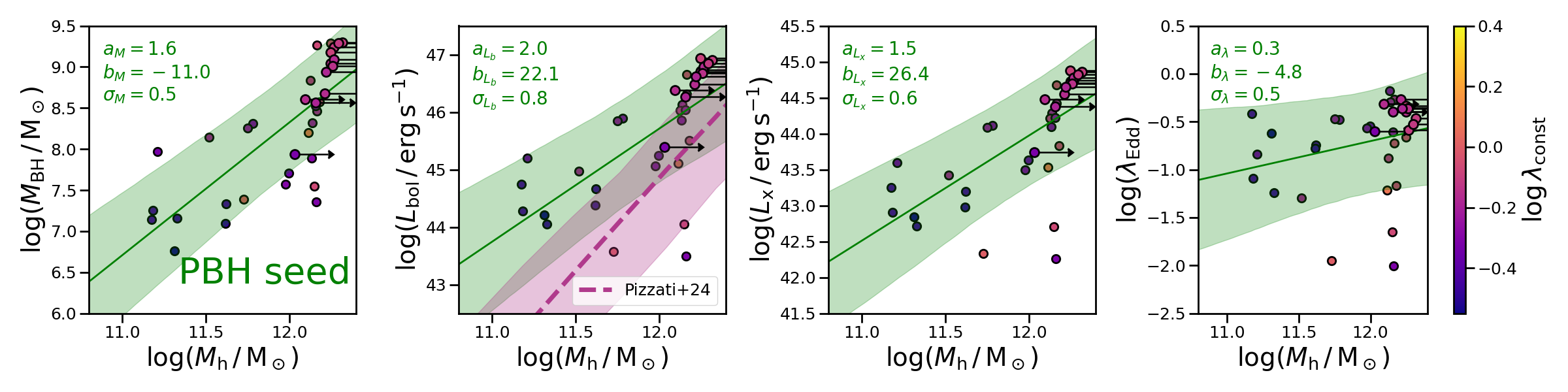}
    \end{subfigure}
    \caption{
    Scaling relations between halo mass and BH properties ($M_{BH}$, $L_{bol}$, $L_X$, $\lambda_{Edd}$, from left to right) at $z=6$.
    Each row represents the different seeding models, light seed, heavy seed, and PBH seed from top to bottom.
    The solid line represents the best-fitting linear relation (slope $a$, intercept $b$) obtained using an MCMC analysis, while the shaded region indicates the $1\sigma$ credible interval derived from the posterior distribution (intrinsic scatter $\sigma_{\rm int}$).
    Lower limits are adopted for cases where the strongest Bayesian evidence occurs in one of the three most massive haloes in the merger trees.
    The purple dashed line and shaded region show the $L_{bol}-M_h$ relation for QSOs from \cite{Pizzati2024} at $z\sim6$.
    As in Fig. \ref{fig:all_BH_properties_evolution}, the colour bar indicates log$(\lambda_{\rm const})$ (Eq. \ref{eq_lambda_const}).
    \label{fig:halo_mass_BH_prop_at_z_6}
    }
\end{figure*}

\begin{figure*}
    \centering
    \hfill
    \begin{subfigure}{\textwidth}
        \includegraphics[width=\linewidth]{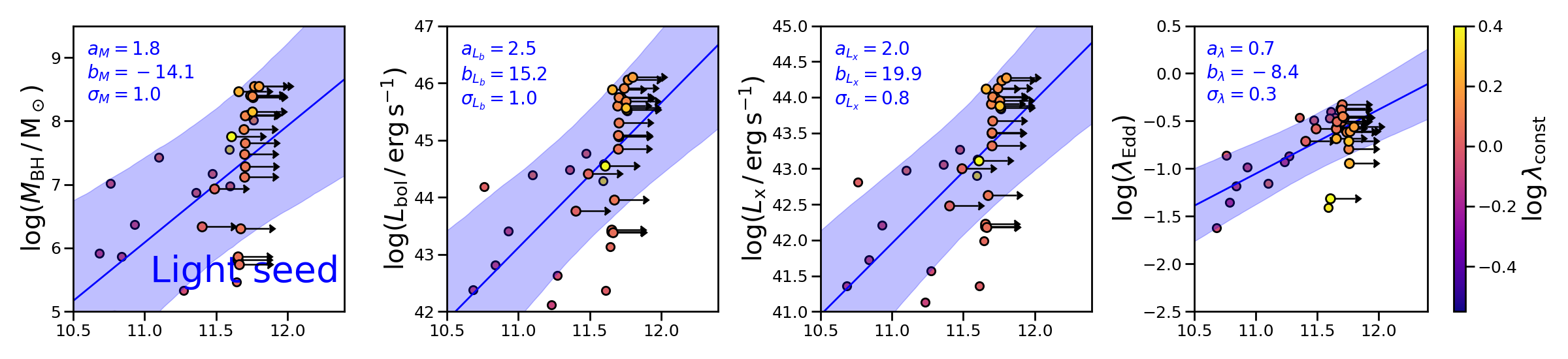}
    \end{subfigure}
    \begin{subfigure}{\textwidth}
        \includegraphics[width=\linewidth]{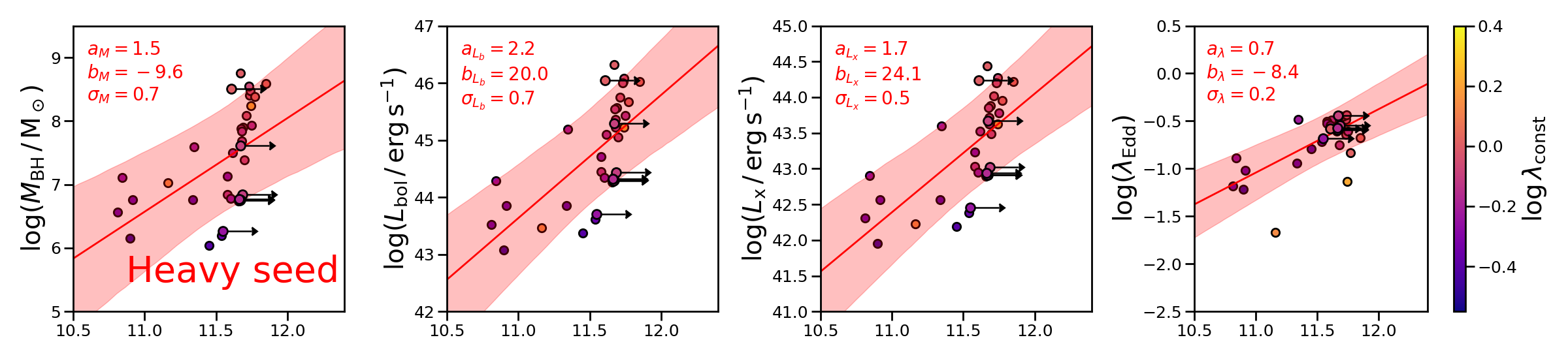}
    \end{subfigure}
    \hfill
    \begin{subfigure}{\textwidth}
        \includegraphics[width=\linewidth]{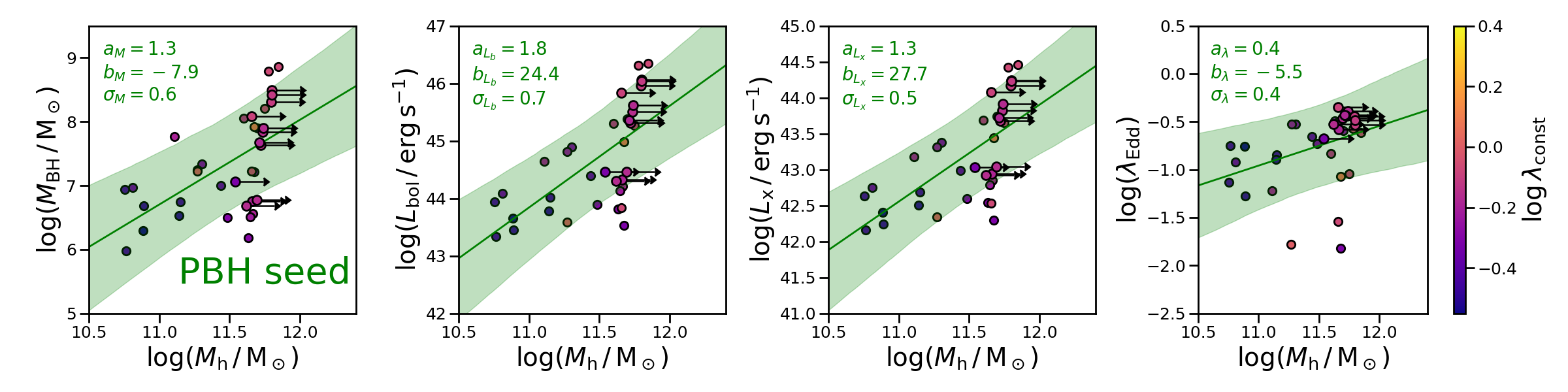}
    \end{subfigure}
    \caption{Scaling relations between halo mass and BH properties at $z=7.5$. The panels and symbols follow Fig. \ref{fig:halo_mass_BH_prop_at_z_6}.}
    \label{fig:halo_mass_BH_prop_at_z_7.5}
\end{figure*}

\begin{figure*}
    \centering
    \hfill
    \begin{subfigure}{\textwidth}
        \includegraphics[width=\linewidth]{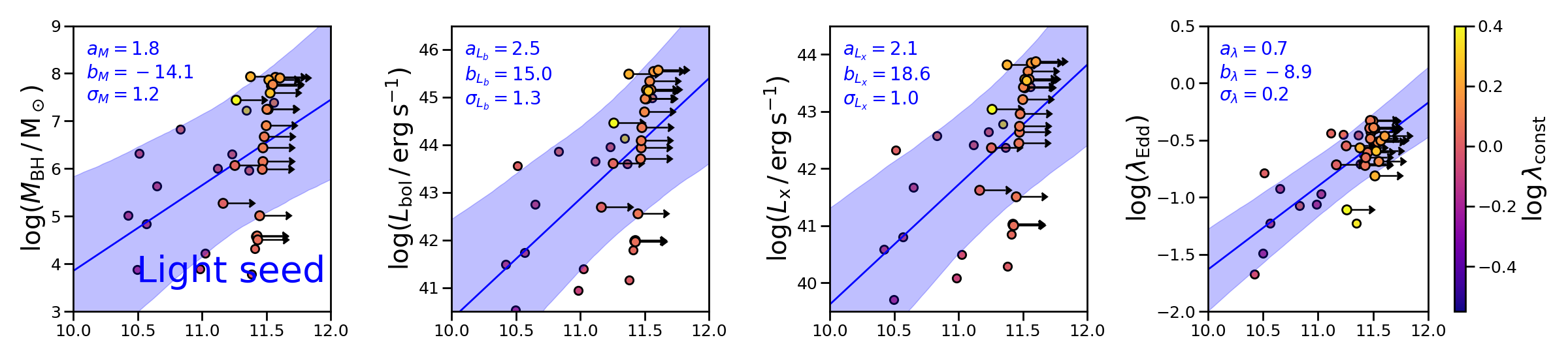}
    \end{subfigure}
    \begin{subfigure}{\textwidth}
        \includegraphics[width=\linewidth]{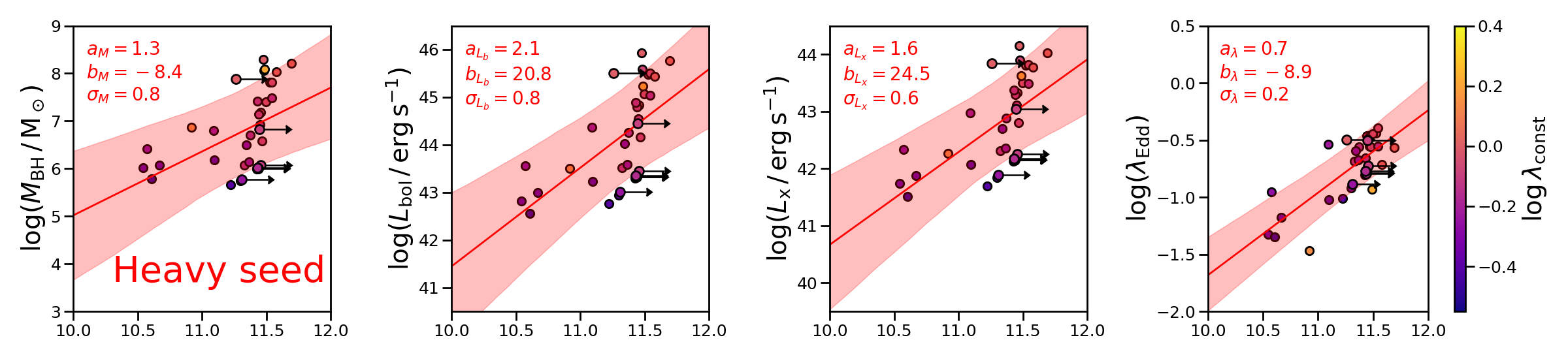}
    \end{subfigure}
    \hfill
    \begin{subfigure}{\textwidth}
        \includegraphics[width=\linewidth]{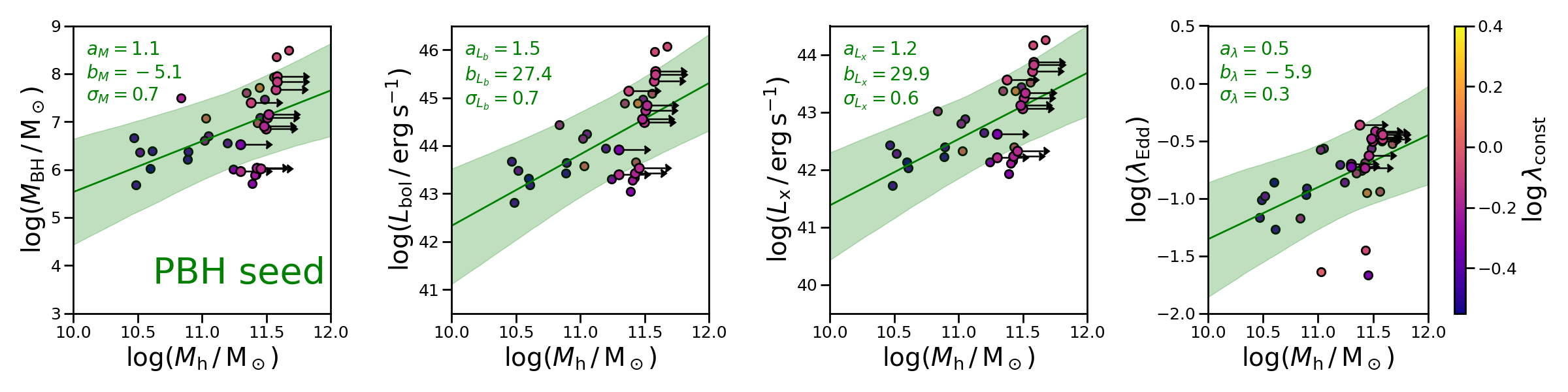}
    \end{subfigure}
    \caption{Scaling relations between halo mass and BH properties at $z=8.5$. The panels and symbols follow Fig. \ref{fig:halo_mass_BH_prop_at_z_6}.}
    \label{fig:halo_mass_BH_prop_at_z_8.5}
\end{figure*}

\begin{figure*}
    \centering
    \hfill
    \begin{subfigure}{\textwidth}
        \includegraphics[width=\linewidth]{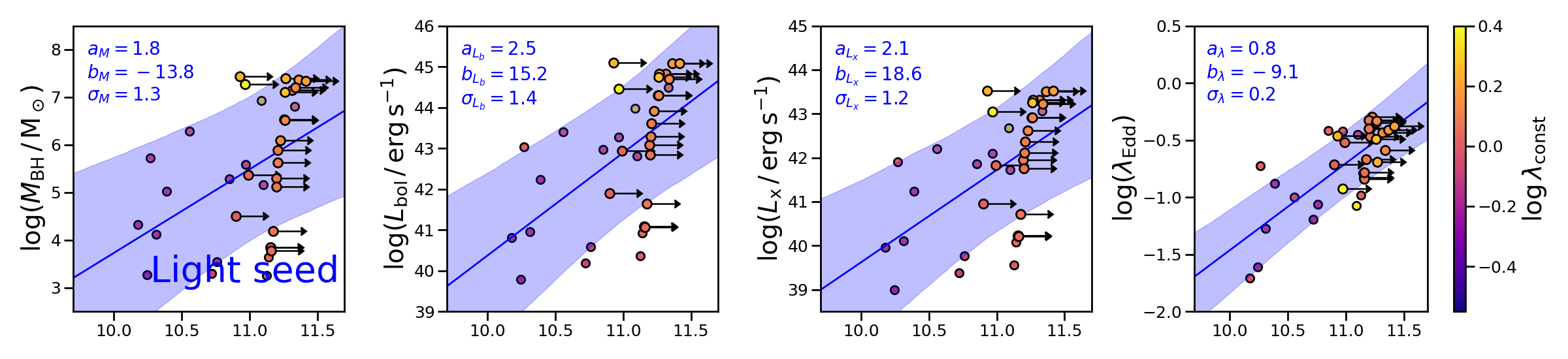}
    \end{subfigure}
    \begin{subfigure}{\textwidth}
        \includegraphics[width=\linewidth]{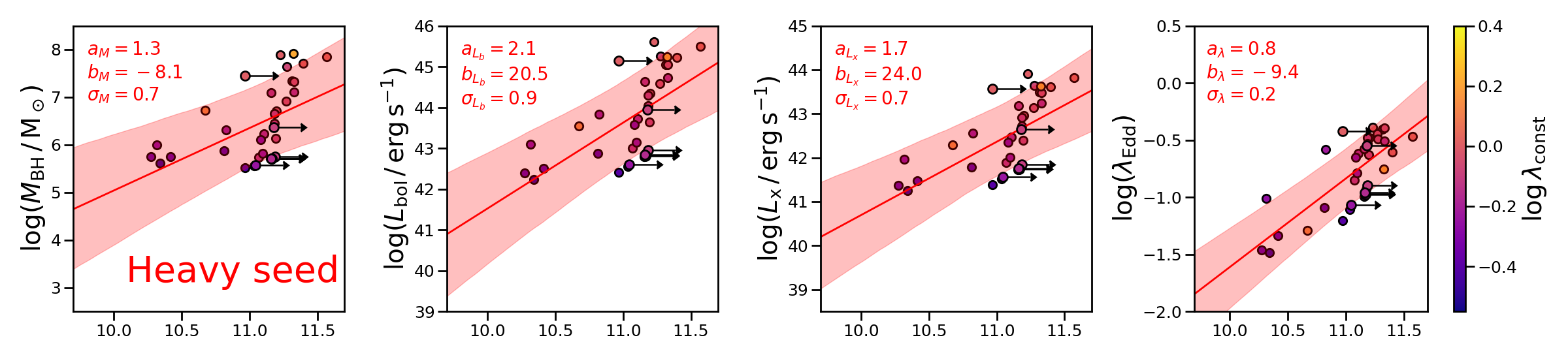}
    \end{subfigure}
    \hfill
    \begin{subfigure}{\textwidth}
        \includegraphics[width=\linewidth]{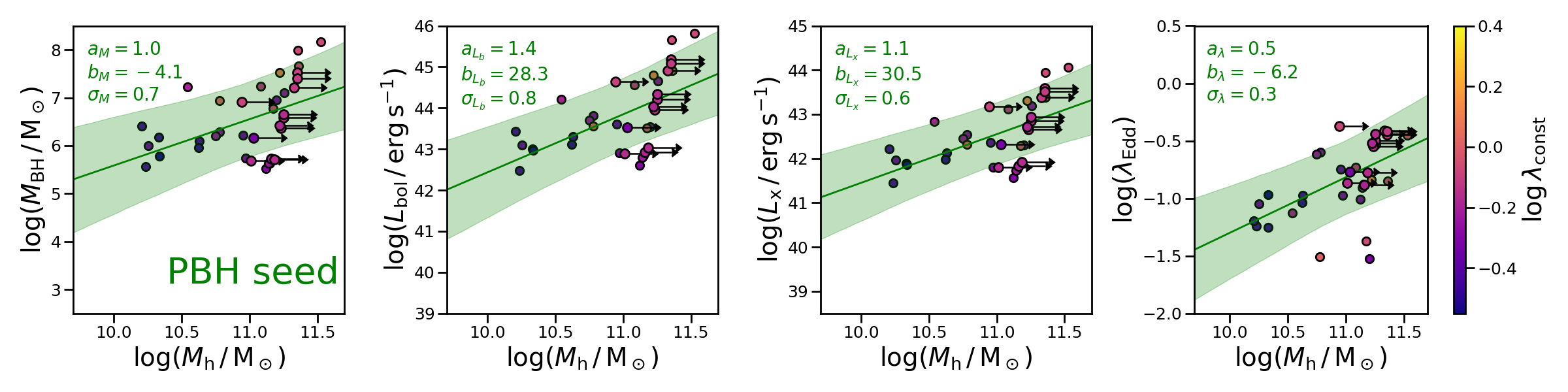}
    \end{subfigure}
    \caption{Scaling relations between halo mass and BH properties at $z=9.5$. The panels and symbols follow Fig. \ref{fig:halo_mass_BH_prop_at_z_6}.}
    \label{fig:halo_mass_BH_prop_at_z_9.5}
\end{figure*}

The scaling relation between $M_{\rm halo}$ and the predicted BH properties for the three seeding scenarios are shown in the Fig. \ref{fig:halo_mass_BH_prop_at_z_6}, \ref{fig:halo_mass_BH_prop_at_z_7.5}, \ref{fig:halo_mass_BH_prop_at_z_8.5} and \ref{fig:halo_mass_BH_prop_at_z_9.5}, at $z=6$, $z=7.5$, $z=8.5$, and $z=9.5$, respectively.

The shaded regions indicate the corresponding $1\sigma$ intervals. Owing to the finite volume of the {\it Shin-Uchuu} simulation, the maximum halo mass is limited to $M_{\rm halo}^{\rm max}=10^{12.5}~\mathrm{M_\odot}$. Therefore, when the strongest Bayesian evidence is obtained for the three most massive simulated haloes, the corresponding points are shown as lower limits, i.e. even more massive haloes, not sampled by the simulation, could provide better Bayesian evidence. By construction, the three seeding models predict very similar scaling relations at $z\sim 6$, while differences become increasingly more pronounced towards higher redshift. In particular, the light-seed model exhibits a substantially larger scatter in the $M_{\rm halo}$--$M_{\rm BH}$ and $M_{\rm halo}$--$L_{\rm bol}$ relations, reflecting the greater sensitivity of low-mass seeds to stochastic accretion and merger histories. In contrast, the heavy- and PBH-seed models produce tighter correlations because their larger initial seed masses reduce the impact of early stochastic growth. These results suggest that the imprint of the seeding mechanism on the scaling relations becomes significant only at $z\gtrsim7$.

%

\end{document}